\documentclass[a4paper,10pt,onecolumn,unpublished,allowtoday,allowfontchangeintitle]{quantumarticle}
\pdfoutput=1
\usepackage[utf8]{inputenc}
\usepackage[english]{babel}
\usepackage[T1]{fontenc}
\usepackage{amsmath}
\usepackage{hyperref}
\usepackage{mathshortcuts}
\usepackage{mathtools}
\usepackage{amsthm}
\usepackage{amsmath}
\usepackage{latexsym}
\usepackage{cleveref}
\usepackage{sidecap}
\usepackage{float}
\usepackage{longtable}
\usepackage{subcaption}

\usepackage{tikz}
\usetikzlibrary{decorations,snakes,decorations.markings,positioning,shadows.blur,calc,knots,shapes.misc}
\usepackage{pgfplots}
\pgfplotsset{compat=newest}
\usepgfplotslibrary{fillbetween}
\usepackage{environ}

\usepackage{tabularx} 
\newcolumntype{C}[1]{>{\let\newline\\\arraybackslash\hspace{0pt}}m{#1}}

\definecolor{LightGray}{RGB}{220,220,220}
\definecolor{myred}{RGB}{255, 19, 0}
\definecolor{myblue}{RGB}{14, 81, 167}
\definecolor{myorange}{RGB}{255, 129, 0}
\definecolor{mygreen}{RGB}{0, 146, 44}

\hypersetup{
	colorlinks,
	linkcolor=myblue,
	citecolor=myblue,
	filecolor=myblue,
	urlcolor=myblue,
	pdftitle={A panoramic model of quantum information in spacetime}
}
\newcommand{\doi}[1]{\href{https://doi.org/#1}{\begingroup\urlstyle{same}\nolinkurl{#1}\endgroup}}

\usepackage[framemethod=TikZ]{mdframed}
\mdfdefinestyle{MyFrame}{%
	linecolor=black,
	outerlinewidth=0.5pt,
	roundcorner=2pt,
	innertopmargin=15pt,
	innerbottommargin=15pt,
	innerrightmargin=15pt,
	innerleftmargin=15pt,
	backgroundcolor=gray!10!white}

\newcommand{\ket}[1]{\lvert #1 \rangle}
\newcommand{\bra}[1]{\langle #1 \rvert}
\newcommand{\ketbra}[2]{\lvert #1 \rangle\langle #2 \rvert}

\newcommand{\PTr}[2]{\mathrm{tr}_{#1}\left(#2\right)}
\renewcommand{\tr}{\mathrm{tr}}
\newcommand{\mixed}[1]{\,{\overline{\mathrm{id}}}_{#1}}
\newcommand{\minrep}[1]{#1_{\mathrm{min}}^{\leftarrow}}

\newcommand{\ext}[1]{\mathrm{ext}_{#1}}
\newcommand{\trext}[1]{\overline{\mathrm{ext}}_{#1}}

\makeatletter
\newcommand{\succprec}{\mathrel{\mathpalette\succ@prec{\succ\prec}}}
\newcommand{\precsucc}{\mathrel{\mathpalette\succ@prec{\prec\succ}}}
\newcommand{\succ@prec}[2]{\succ@@prec#1#2}
\newcommand{\succ@@prec}[3]{%
	\vcenter{\m@th\offinterlineskip
		\sbox\z@{$#1#3$}%
		\hbox{$#1#2$}\kern-0.3\ht\z@\box\z@
	}%
}
\makeatother

\newcommand{\paw}{\ensuremath{\mathbb{W}} }	

\theoremstyle{plain}
\newtheorem{thm}{Theorem}[section]
\newtheorem*{thm*}{Theorem}
\newtheorem{lem}[thm]{Lemma}
\newtheorem*{lem*}{Lemma}

\newtheorem{cor}[thm]{Corollary}
\newtheorem{claim}[thm]{Claim}
\newcommand{\thistheoremname}{}
\newtheorem*{genericthm*}{\thistheoremname}
\newenvironment{namedthm*}[1]
{\renewcommand{\thistheoremname}{#1}%
	\begin{genericthm*}}
	{\end{genericthm*}}

\theoremstyle{definition}
\newtheorem{defn}[thm]{Definition}
\newtheorem*{defn*}{Definition}
\newtheorem{exmp}[thm]{Example}
\newtheorem{rem}[thm]{Remark}
\newtheorem*{notation}{Notation}

\usepackage{tcolorbox}
\usepackage{footnotehyper}
\makesavenoteenv{tcolorbox} 
\definecolor{dandelion}{cmyk}{0,0.29,0.84,0}
\tcbset{
	statement/.style={parbox=false,after=\par},
	defnbox/.style={statement,colback=myblue!5,colframe=myblue},
	thmbox/.style={statement,colback=myorange!5,colframe=myorange},
	lembox/.style={statement,colback=mygreen!5,colframe=mygreen},
	corbox/.style={statement,colback=myred!5,colframe=myred},
}
\AddToHook{env/tcolorbox/after}{\ifvmode\prevdepth=.3\baselineskip\addvspace{\glueexpr 0.5\baselineskip plus 2pt-\parskip\relax}\fi}
\tcolorboxenvironment{defn}{defnbox}
\tcolorboxenvironment{defn*}{defnbox}
\tcolorboxenvironment{thm}{thmbox}
\tcolorboxenvironment{thm*}{thmbox}
\tcolorboxenvironment{lem}{lembox}
\tcolorboxenvironment{lem*}{lembox}
\tcolorboxenvironment{prop}{lembox}
\tcolorboxenvironment{genericthm*}{lembox} 
\tcolorboxenvironment{cor}{corbox}
\usepackage{afterpage}
\usepackage{needspace}

\newcounter{cons}[section]

\newcommand{\consstart}[3]{%
	\refstepcounter{#1}%
	\ifstrempty{#2}%
	{\mdfsetup{%
			frametitle={%
				\tikz[baseline=(current bounding box.east),outer sep=0pt]
				\node[anchor=east,rectangle,fill=myblue!40]
				{\strut Consistency Condition~\csname the#1\endcsname};}}%
	}%
	{\mdfsetup{%
			frametitle={%
				\tikz[baseline=(current bounding box.east),outer sep=0pt]
				\node[anchor=east,rectangle,fill=myblue!40]
				{\strut Consistency Condition~\csname the#1\endcsname:~#2};}}%
	}%
	\mdfsetup{innertopmargin=5pt,linecolor=myblue!40,%
		linewidth=2pt,topline=true,backgroundcolor=myblue!5,%
		frametitleaboveskip=\dimexpr-\ht\strutbox\relax
	}%
	\begin{mdframed}[]\relax%
		\label{#3}}
	
\newenvironment{cons}[2][]{\consstart{cons}{#1}{#2}}{\end{mdframed}}

\newcounter{consprime}              
\newcounter{consdprime}
\newenvironment{highlight}{%
	\mdfsetup{
		innertopmargin=5pt,
		linecolor=myblue!40,
		linewidth=2pt,
		topline=true,
		backgroundcolor=myblue!5
	}%
	\begin{mdframed}%
	}{%
	\end{mdframed}%
}	

\crefname{defn}{Definition}{Definitions}
\Crefname{defn}{Definition}{Definitions}
\crefname{cons}{Consistency Condition}{Consistency Conditions}
\Crefname{cons}{Consistency Condition}{Consistency Conditions}
\crefname{consprime}{Consistency Condition}{Consistency Conditions}
\Crefname{consprime}{Consistency Condition}{Consistency Conditions}
\crefname{consdprime}{Consistency Condition}{Consistency Conditions}
\Crefname{consdprime}{Consistency Condition}{Consistency Conditions}
\crefname{thm}{Theorem}{Theorems}
\Crefname{thm}{Theorem}{Theorems}
\crefname{claim}{Claim}{Claims}
\Crefname{claim}{Claim}{Claims}
\crefname{lem}{Lemma}{Lemmas}
\Crefname{lem}{Lemma}{Lemmas}
\crefname{conj}{Conjecture}{Conjectures}
\Crefname{conj}{Conjecture}{Conjectures}
\crefname{rem}{Remark}{Remarks}
\Crefname{rem}{Remark}{Remarks}
\crefname{notation}{Notation}{Notation}
\Crefname{notation}{Notation}{Notation}
\crefname{prop}{Proposition}{Propositions}
\Crefname{prop}{Proposition}{Propositions}
\crefname{cor}{Corollary}{Corollaries}
\Crefname{cor}{Corollary}{Corollaries}
\crefname{section}{Section}{Sections}
\Crefname{section}{Section}{Sections}
\crefname{equation}{}{}
\Crefname{equation}{}{}
\crefname{figure}{Figure}{Figures}
\Crefname{figure}{Figure}{Figures}
\crefname{appendix}{Appendix}{Appendices}
\Crefname{appendix}{Appendix}{Appendices}
\crefname{table}{Table}{Tables}
\Crefname{table}{Table}{Tables}
\crefname{exmp}{Example}{Examples}
\Crefname{exmp}{Example}{Examples}
\crefname{footnote}{Footnote}{Footnote}
\Crefname{footnote}{Footnote}{Footnote}
\crefname{consistency}{}{}
\Crefname{consistency}{}{}

\labelcrefformat{subequation}{#2(#1)#3}
\labelcrefrangeformat{subequation}{#3(#1)#4 to #5(#2)#6}

\usepackage{chngcntr}
\counterwithin{equation}{section}

\allowdisplaybreaks

\begin{document}

\title{\color{black} \LARGE A panoramic model of quantum information in spacetime}

\author{Renato Renner}
\email{renner@ethz.ch}
\affiliation{Institute for Theoretical Physics, ETH Zürich, 8093 Zürich, Switzerland}
\author{Ramona Wolf}
\email{ramona.wolf@uibk.ac.at}
\affiliation{Institute for Theoretical Physics, Universität Innsbruck, 6020 Innsbruck, Austria}

\clearpage\maketitle
\thispagestyle{empty}

\hypersetup{pdftitle={A panoramic model of quantum information in spacetime}}

\fontfamily{lmr}\selectfont

\begin{abstract}
Standard quantum information theory represents information by quantum states of physical systems. However, for general spacetime regions (such as a system at different times) a joint quantum-state description need not exist, so standard information-theoretic notions cannot be applied directly. We introduce a formalism that assigns quantum information to arbitrary spacetime regions: global quantum information is represented by a single state on a \emph{panorama} Hilbert space, and each region is associated with a subsystem of this space through extraction maps. This reduces information-theoretic questions about such regions to standard quantum-information questions on this global state, while preserving the causal structure of spacetime. In particular, it allows correlations and independence to be defined between regions that admit no joint quantum-state description. As an application, we formulate randomness generation through independence from all information outside the future causal cone of the event that starts the generation process, yielding a mathematically precise notion of randomness that explicitly incorporates spacetime constraints. More broadly, the framework establishes a conceptual and mathematical foundation for analysing cryptographic and information-processing tasks whose security fundamentally depends on spacetime structure.
\end{abstract}

\vspace{3cm}

\begin{figure*}[h!]
	\centering
	\includegraphics[width=0.8\textwidth]{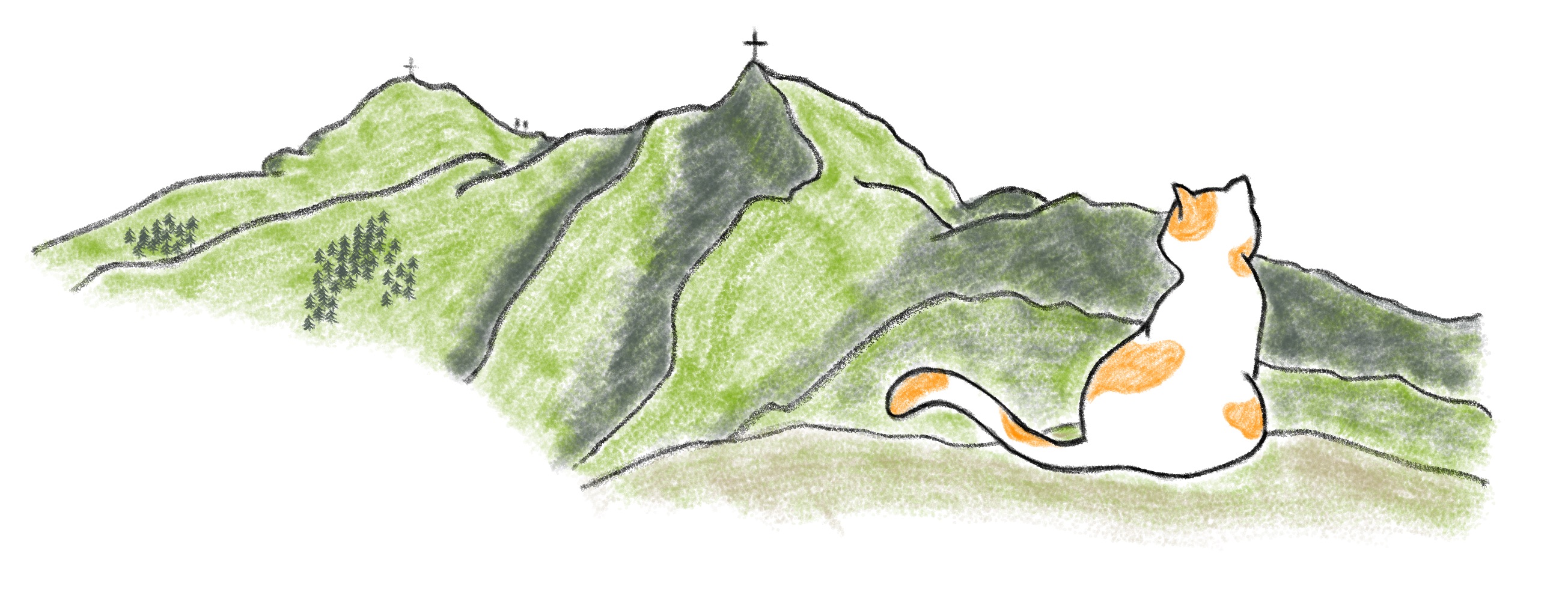}
\end{figure*}

\newpage

\section{Introduction}

\emph{Information is physical.} This principle, coined by Rolf Landauer in 1991 \cite{Landauer1991}, has profound implications for (quantum) information processing tasks if the idea is consistently thought through to the end. At any point in time, physical systems occupy space. Hence, information, being a physical system itself, must also be located in spacetime. At first glance, assigning a spacetime location to information appears straightforward: one may simply identify it with the location of its physical carrier. 
However, this intuition is already too naive in classical scenarios, where protocols such as the one-time pad~\cite{Shannon1949} exhibit a form of information delocalisation. Here, information can be distributed across multiple systems in a way that prevents it from being attributed to any single localised carrier. Indeed, if the key is uniformly random, then neither the ciphertext nor the key alone carries any information about the message; only the two together do.
Nevertheless, for certain applications it remains crucial to determine where information is located in spacetime. In cryptographic settings, for instance, honest parties must ensure that specific information is localised within their laboratories (and inaccessible elsewhere).

Such delocalisation of information is not specific to classical protocols. It also occurs in genuinely quantum situations. 
To illustrate this, consider the example of the three-qutrit error correction code \cite{Cleve1999}. In this code, a single logical qutrit is encoded into three physical qutrits, allowing the encoded qutrit to be recovered from any two of the three. A remarkable feature of this code is that, at the same time, no single qutrit contains any information about the encoded logical state.
Where, then, is the information about the logical state located in spacetime? Since \emph{any} two physical qutrits suffice to reconstruct the state, no single qutrit can be identified as carrying the information. Thus, we cannot pinpoint the spacetime location of the information based on the location of the carriers alone~\cite{Kent2013,Hayden2016,Hayden2019}. This problem also appears in the connection between quantum error correction and the AdS/CFT correspondence \cite{Almheiri2015,Pastawski2015}.

This example illustrates that information can be distributed across multiple physical subsystems in a way that prevents it from being attributed to any individual carrier. In other words, given a piece of information, it may not be possible to assign it to a specific spacetime region.
Conversely, if we start from a given spacetime region, it is not clear how to quantify how much information it contains. 
These observations lead to the central question:

	\begin{center}
		\emph{How can information be meaningfully associated with spacetime regions?}
	\end{center}
Addressing this question requires a framework that relates information-theoretic quantities to spacetime structure. A natural starting point is conventional quantum information theory (QIT) (see, e.g.,~\cite{Nielsen2012, Wilde2013}), where information about a physical system is captured by its quantum state. In particular, the state of a system encodes all information that is operationally accessible about it.
When considering multiple systems, their joint quantum state furthermore characterises how they are correlated. For instance, two systems $A$ and $B$ are independent if their joint state factorises as $\rho_{AB}=\rho_A\otimes\rho_B$. This formalism, however, implicitly assumes that the joint quantum state of the two systems under consideration exists in the first place, an assumption that fails for general spacetime regions. 

This limitation already appears in simple scenarios. For example, consider a qubit observed at two different times $t_1$ and $t_2$, evolving under the identity operation (depicted in \cref{fig:subfig-twotimes}). Individually, the system at each time can be described by a state $\rho_{t_1}$ and $\rho_{t_2}$, respectively. However, there is no valid joint state $\rho_{t_1 t_2}$ in the usual sense that simultaneously describes both instances of the system~\cite{Fitzsimons2015,Horsman2017}. The reason is that the standard quantum-state formalism assigns states to systems that coexist on a common spacelike hypersurface; it does not directly extend to multiple temporal instances of the same system. The problem is even more severe for regions that are neither spacelike nor timelike, i.e., that extend in both space and time. Note, however, that the lack of a joint state is specific to quantum information. Since classical information can be copied, the states of a system at different times can be collected into a joint random variable. The no-cloning theorem~\cite{Wootters1982,Dieks1982} rules this out for quantum information.

\begin{figure}[t]
	\centering
		\begin{subfigure}[b]{0.47\textwidth}
			\centering
		\begin{tikzpicture}[scale=1]
			\begin{scope}[yshift=0.35cm,xshift=-5.5cm,scale=1.25]
			\end{scope}
			\draw[->,>=stealth,thick] (-4.75,0.5) to node[below] {\small space} (-0.6,0.5);
			\draw[->,>=stealth,thick] (-4.75,0.5) to node[above,rotate=90] {\small time} (-4.75,4.5);	
			\begin{knot}
				\strand [thick, draw=myblue, looseness=1] (-3.75,0.5)
				to [out=up, in=down] (-3.5,1.5)
				to [out=up, in=down] (-3,2.5)
				to [out=up, in=down] (-3.3,3.8)
				to [out=up, in=down] (-3.2,4.25);
			\end{knot}
			\node[color=myblue] (B1) at (-3,2.5) {$\bullet$};
			\node[color=myblue] (B2) at (-3.175,3.2) {$\bullet$};
			\node[color=myblue] at (B1)[right] {\small $t_1$};
			\node[color=myblue] at (B2)[right] {\small $t_2$};
		\end{tikzpicture}
	\caption{\label{fig:subfig-twotimes}The world line of a qubit that evolves under the identity (blue). Correlations between the qubit at time $t_1$ and the qubit at time $t_2$ cannot be described in conventional QIT, since the bipartite quantum state $\rho_{t_1t_2}$ does not exist.}
	\end{subfigure}\hfill
	\begin{subfigure}[b]{0.47\textwidth}
	\centering
		\begin{tikzpicture}[scale=1]
			\draw[fill=myorange!10,draw=none] (-3.75,0.5) -- (-2.75,1.5) -- (-4.75,3.5) -- (-4.75,0.5) -- cycle;
			\draw[fill=myorange!10,draw=none] (-1.75,0.5) -- (-2.75,1.5) -- (-0.75,3.5) -- (-0.75,0.5) -- cycle;
			\draw[fill=myorange!10,draw=none] (-3.75,0.5) -- (-2.75,1.5) -- (-1.75,0.5) -- cycle;
			\node[myorange] at (-1.3,1.8) {\footnotesize $E$};
			\draw [thick,myorange] (-2.75,1.5) -- (-0.75,3.5);
			\draw [thick,myorange] (-2.75,1.5) -- (-4.75,3.5);
			\node at (-2.75,1.5) {\color{black!60}$\bullet$};
			\node[black!60] at (-3.05,1.4) {\footnotesize $T$};
			\draw[->,>=stealth,thick] (-4.75,0.5) to node[below] {\small space} (-0.6,0.5);
			\draw[->,>=stealth,thick] (-4.75,0.5) to node[above,rotate=90] {\small time} (-4.75,4.5);	
			\node (A) at (-2.75,2) {\color{myblue}$\bullet$};
			\node at (-2.75,2.35) {\small\color{myblue} $R$};
			\draw[->,>=stealth,thin,black!60] (-0.55,0.95) -- (-2.68,1.44);
			\node[right,align=left,font=\footnotesize,black!60] at (-0.6,0.95) {start of\\generation};
		\end{tikzpicture}
		\caption{\label{fig:subfig-randomspacetime}The generated system $R$ is random if it cannot be predicted from the information in region $E$. Since the joint region $RE$ does not admit a quantum-state description, this condition cannot be expressed directly using conventional QIT.}
	\end{subfigure}%
	\caption{\label{fig:times} \textbf{Limitations of quantum-state descriptions for spacetime regions.} An extended region in spacetime cannot necessarily be described by a quantum state.}
\end{figure}

The relevance of this limitation for information-theoretic tasks can best be seen by considering the application of randomness generation. The ability to produce randomness that is unpredictable to any adversary is a fundamental resource in cryptography and underlies tasks such as secure key generation and the security of encryption schemes. The defining property of randomness is that its value cannot be predicted prior to its creation. In spacetime terms, this corresponds to requiring that the system containing the randomness, denoted $R$, be uniformly distributed and independent of all systems outside the future causal cone of the event that starts its generation~\cite{Colbeck2012,Frauchiger2013,Kulikov2026}, called the \emph{trigger event} $T$ (see \cref{fig:subfig-randomspacetime}). Let $E$ denote the region outside this future causal cone. If a joint quantum state $\rho_{RE}$ existed, independence would simply mean that it factorises as
	\begin{equation}
		\rho_{RE}=\rho_R\otimes\rho_E.
	\end{equation}
However, as discussed above, such a joint state does not exist in general, since the region $E$ need not admit a quantum-state description. Consequently, conventional QIT does not directly provide the tools required to formulate randomness.
These considerations indicate that a more general framework is needed, one that captures both the spacetime structure of physical systems and the information associated with them, while remaining compatible with the principles of quantum theory.

Several approaches address temporal correlations in quantum theory, but there is no standard way of handling them. They include generalisations of quantum states to systems at different times~\cite{Fitzsimons2015,Leifer2013,Fullwood2022,Cotler2018,Aharonov2009,Lie2024,Diaz2026}, information measures for systems at different times~\cite{Glorioso2024,Cotler2018,Wu2025,Fullwood2025,Fullwood2026}, and operational descriptions of multi-time and multi-party experiments~\cite{Chiribella2009,Oreshkov2012,Hardy2007,Oeckl2019,Allen2017,Pollock2018}. We compare representative examples of these approaches to our framework in \cref{sec:otherapproaches}.

One might wonder whether quantum field theory (QFT) already provides the tools needed to address this problem. After all, QFT naturally associates observables with spacetime regions and thereby incorporates spacetime structure at a fundamental level. However, the type of information it describes does not directly capture quantum information in the operational sense relevant for information-theoretic tasks.
In QFT, physical predictions are typically formulated in terms of expectation values and correlation functions of observables. While these quantities capture certain statistical aspects of measurement outcomes, they do not, in general, provide robust access to the full quantum information contained in a system. In particular, there exist tasks---such as information locking---where systems that appear nearly uncorrelated at the level of observable correlations may nevertheless contain significant amounts of information that can be revealed given suitable side information \cite{DiVincenzo2004,Hayden2004b}; see also \cite{Hausmann2026} for the related observation that correlation functions do not provide a robust representation of a quantum state. This phenomenon has direct implications for cryptography: security notions based solely on observable correlations can be misleading, as they may fail to capture information that is hidden at the level of observable correlations but can become available when additional side information is provided~\cite{Koenig2007}.

Moreover, the analysis of quantum information protocols requires an explicit description of how information is processed, including inputs and outputs of measurements as well as intermediate systems. Standard formulations of QFT are not designed to provide such an operational perspective. They do not natively describe the flow of quantum information between agents or the transformation of systems through well-defined input-output relations. This limitation has been recognised within QFT, and has led to approaches that incorporate measurements into the formalism~\cite{Fewster2020,Fewster2023,PoloGomez2022};
see \cite{Sorkin1993,Bostelmann2021} for the causality problems that such approaches must address. However, these approaches still treat the choices made by agents as part of the setup rather than as inputs. The formalism most closely related to ours is \emph{algebraic} quantum field theory, with which our framework shares a number of structural features. Within quantum information theory, the closest relative is the framework of causal boxes~\cite{Portmann2017}, which also assigns positions in spacetime to information-carrying systems and is closed under composition, and which has been used to analyse the composability of relativistic cryptographic protocols~\cite{Vilasini2019}. Causal boxes describe systems through their input-output behaviour, whereas our framework describes the information that is available in spacetime regions. We discuss the relation to algebraic quantum field theory in \cref{sec:aqft} and the relation to causal boxes in \cref{sec:otherapproaches}.

We have thus seen that neither quantum information theory nor quantum field theory, in their standard formulations, provides a satisfactory framework for assigning information-theoretic meaning to spacetime regions. Existing approaches to temporal correlations address only parts of the problem, as we discuss in \cref{sec:otherapproaches}. What is required is an approach that combines an operational notion of quantum information with an explicit spacetime structure.

In this work, we develop such a framework. The key idea is to separate the abstract quantum information describing a physical scenario from its localisation in spacetime, and to relate the two by specifying, for each spacetime region, which part of the global information is accessible from it. Crucially, this allows us to analyse information-theoretic properties of spacetime regions by studying their corresponding subsystems within a single global quantum state (called the ``panorama state'').
In this way, correlations and independence between general spacetime regions are not defined directly at the level of the regions themselves, but via the correlations between their associated representations in the panorama state. This makes it possible to apply the standard tools of quantum information theory even in situations where no joint quantum-state description of the regions exists. In particular, it enables a rigorous formulation of information-theoretic tasks, such as randomness generation, in a way that explicitly incorporates spacetime constraints.

The paper is organised as follows: In \cref{sec:overview}, we present an overview of the central ideas and tools of our approach, also introducing the application of randomness generation. In \cref{sec:preliminaries}, we provide some mathematical preliminaries before introducing the technical details of the formalism in \cref{sec:framework}, where we also discuss a number of examples. In \cref{sec:randomness} we apply the formalism to the problem of randomness generation, giving a rigorous definition and showing that it can be achieved by a simple protocol. We conclude in \cref{sec:outlook} with a discussion of our findings, including the relation to algebraic quantum field theory and to other approaches to information in spacetime, as well as open questions and future directions.

\section{Overview of the formalism}
 \label{sec:overview}

The framework rests on the observation that every physical system has two inseparable aspects: its location in spacetime and the information available about it. In this section, we outline the central concepts and components of the framework, discuss illustrative examples, and demonstrate how it can be applied to problems that previously lacked a suitable formal language. For more details on the notation and formal definitions, we refer the reader to \cref{tab:notation}.

\subsection{Spacetime, information, and connections}

\begin{figure}[t]
	\centering
	\begin{tikzpicture}[scale=0.95]
		\draw[draw=none, fill=black!7] (-2.85,-1.045) -- (-0.35,1.455) -- (1.275,1.675) -- (3.995,-1.045) -- cycle;
		\draw[draw=none, fill=black!7] (-2.85,2.925) -- (-0.35,0.425) -- (0.825,0.46) -- (3.29,2.925) -- cycle;
		\draw[thick,black!80] (-0.35,0.425) -- (-2.85,2.925);
		\draw[thick,black!80] (0.825,0.46) -- (3.29,2.925);
		\draw[thick,black!80] (-0.35,1.455) -- (-2.85,-1.045);
		\draw[thick,black!80] (1.275,1.675) -- (3.995,-1.045);
		\node[black!80] at (-0.8,2.6) {\small future causal cone};
		\node[black!80] at (2.05,-0.7) {\small past causal cone};
		\begin{knot}
			\strand [thick, myorange, fill=myorange!10, looseness=1] (0,0.3)
			to [out=right, in=down] (1,0.8)
			to [out=up, in=down] (1.4,1.4)
			to [out=up, in=right] (1,1.8)
			to [out=left, in=right] (-0.2,1.5)
			to [out=left, in=up] (-0.5,0.75)
			to [out=down, in=left] (0,0.3);
		\end{knot}
		\node[myorange] at (0.25,0.95) {\small $A$};
		\begin{knot}
			\strand [thick, myblue, fill=myblue!10, looseness=1]
			(-0.8,-0.1) 
			to [out=left,in=right] (-1.2,-0.5)
			to [out=left,in=up] (-1.4,-0.8)
			to [out=down, in=left] (-0.6,-0.7)
			to [out=right, in=down] (-0.1,-0.3)
			to [out=up, in=right] (-0.8,-0.1);
		\end{knot}
		\node[color=myblue] at (-0.65,-0.4) {\small $B$};
		\begin{knot}
			\strand [thick, mygreen, fill=mygreen!10, looseness=1] 
			(3.5,0.6)
			to[out=right, in=down] (3.9,0.9)
			to[out=up, in=right] (2.8,1.4)
			to[out=left, in=up] (2.5,1.1)
			to[out=down, in=left] (3.5,0.6);
		\end{knot}
		\node[color=mygreen] at (3.2,1) {\small $C$};
		\begin{knot}
			\strand [thick, myred, looseness=1]
			(-2.85,1.5)
			to[out=right, in=left] (-1,2.1)
			to[out=right, in=left] (0,2)
			to[out=right, in=left] (1.2,2.3)
			to[out=right, in=left] (3.75,2);
		\end{knot}
		\node[color=myred] at (-2.6,1.8) {\small $\Sigma$};
	\end{tikzpicture}
	\caption{\label{fig:spacetimeregions}\textbf{Different types of spacetime regions and their relations.} $B$ lies in the past causal cone of $A$ and can therefore, in principle, influence spacetime points in $A$. Region $C$ lies outside both the past and future causal cones of $A$; consequently, $A$ and $C$ are spacelike separated. $\Sigma$ is a time slice, for which a well-defined quantum state always exists.}
\end{figure}
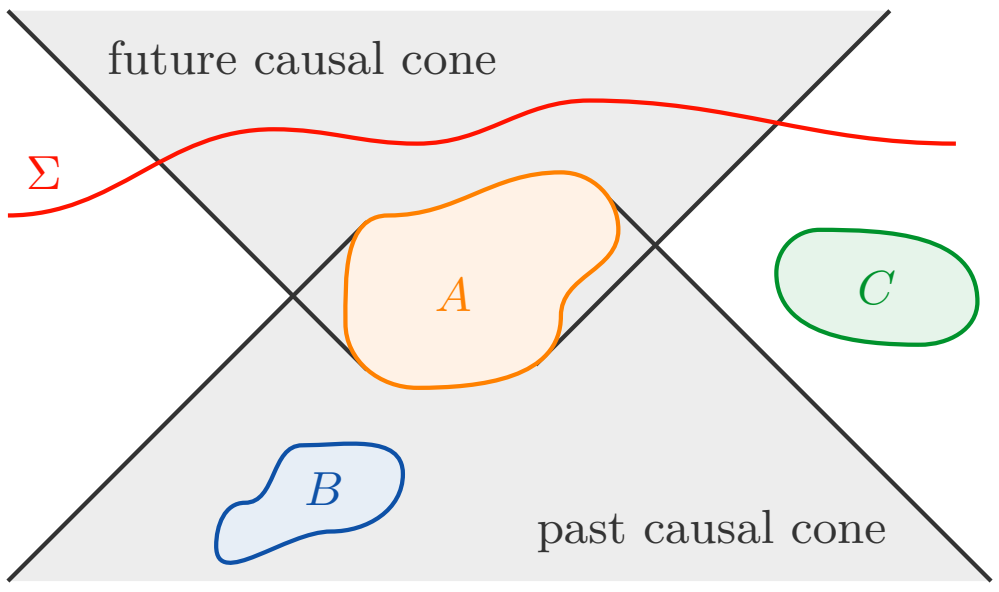

To incorporate both aspects, the framework is composed of two principal components: 
	\begin{enumerate}
		\item The spacetime, which is represented by a partially ordered set of spacetime points $\mathcal{T}$~\cite{Vilasini2022,Vilasini2024a,Markopoulou2000,Hawkins2003}, where the partial order models the causal order. It allows us to define regions in spacetime as subsets of $\mathcal{T}$, and relate different regions according to their spacetime location, see \cref{fig:spacetimeregions}.
		\item A Hilbert space that captures all possible states of the world, referred to as the panorama space $\mathcal{H}_P$, together with a distinguished state $\rho_P\in\mathcal{B}(\mathcal{H}_P)$ that represents our knowledge about all systems in spacetime. 
	\end{enumerate}

Central to the framework is the connection between these components, which allows us to take into account both aspects at the same time. This connection is implemented via \emph{extraction maps}, defined as completely positive trace-preserving (CPTP) maps from the panorama space $\mathcal{H}_P$ to the degrees of freedom associated with a specified spacetime region. For a spacetime region $A\subseteq\mathcal{T}$, the corresponding map is denoted $\ext{P\to AP}$.  Importantly, the maps have $\mathcal{H}_P$ both in their domain and codomain. This property is essential for compositional consistency: To extract the information associated with two spacetime regions $A$ and $B$, one applies the map
	\begin{equation}
		\ext{P\to ABP}=\ext{P\to BP}\circ\ext{P\to AP}.
	\end{equation}
A set of consistency conditions (described in \cref{subsec:relation}) ensures that these maps, as well as their compositions, are well-defined for all spacetime regions to which a quantum state may be assigned.

The action of an extraction map on $\mathcal{H}_P$ itself is non-trivial. Since the map extracts the information associated with region $A$, and since quantum information cannot in general be copied, the extracted information must be replaced within $\mathcal{H}_P$. The replacement must not introduce new information to the panorama space, which is why we impose that it is unital on the panorama space:
	\begin{equation}
		\label{eq:overview-unital}
		\tr_A\circ\ext{P\to AP}(\mathrm{id}_P)=\mathrm{id}_P.
	\end{equation}

Not all spacetime regions can be assigned a well-defined quantum state. We have already seen an example of this in the introduction (see \cref{fig:times}).
To illustrate what is required for a region to have a well-defined state, we now turn to an example involving incompatible measurements. Consider a particle at some location in spacetime, and suppose we are interested in both its position and momentum.\footnote{Since the formalism of \cref{sec:framework} is finite-dimensional, position and momentum are to be understood here as discretised observables, which approximate the continuous ones arbitrarily well if the dimension is large enough.} One approach is to first measure its position at time $t_1$ and store the result in a classical register $X_{t_1}$, described by the map $\ext{P\to X_{t_1}P}$, and then its momentum at a later time $t_2$, writing into $M_{t_2}$ via $\ext{P\to M_{t_2}P}$. The resulting state is
	\begin{equation}
		\rho_{X_{t_1}M_{t_2}}=\tr_P\circ\ext{P\to M_{t_2}P}\circ \ext{P\to X_{t_1}P}(\rho_P).
	\end{equation}
Alternatively, we could reverse the order of the measurements, obtaining
	\begin{equation}
		\tilde{\rho}_{M_{t_1}X_{t_2}}=\tr_P\circ\ext{P\to X_{t_2}P}\circ \ext{P\to M_{t_1}P}(\rho_P).
	\end{equation}
Because position and momentum measurements do not commute, the two resulting states $\rho_{X_{t_1}M_{t_2}}$ and $\tilde{\rho}_{M_{t_1}X_{t_2}}$ generally differ. In these expressions, the extraction maps play the role of the measurements themselves. The order in which extraction maps are applied, however, does not represent a temporal order, as these maps merely retrieve the information that is available in a region. A joint state of two regions is therefore well-defined only if their extraction maps commute. Regions for which an extraction map exists, and to which a quantum state can thus be assigned, are called \emph{admissible regions}.

The order of the measurements must therefore be encoded in the panorama state and the extraction maps. Suppose that the position is measured first. To model this, it is convenient to factor the relevant part of the panorama space as $S\otimes S'$, where $S$ is the space of the particle after the measurement and $S'$ another isomorphic space. The Stinespring dilation of any channel, and hence also of the position measurement, is an isometry and thus preserves all information. We may therefore represent the panorama state as the output of such a dilation, where $S'$ contains the outcome of the position measurement. The extraction maps are then defined differently from above: $\ext{P\to X_{t_1}P}$ simply reads out $S'$, whereas $\ext{P\to M_{t_2}P}$ applies the momentum measurement to $S$. These maps act on different registers and hence commute, so the joint region $X_{t_1}M_{t_2}$ is admissible. Its state is the state $\rho_{X_{t_1}M_{t_2}}$ computed above, because the dilation leaves the outcome of the position measurement in $S'$ and the post-measurement state in $S$. 

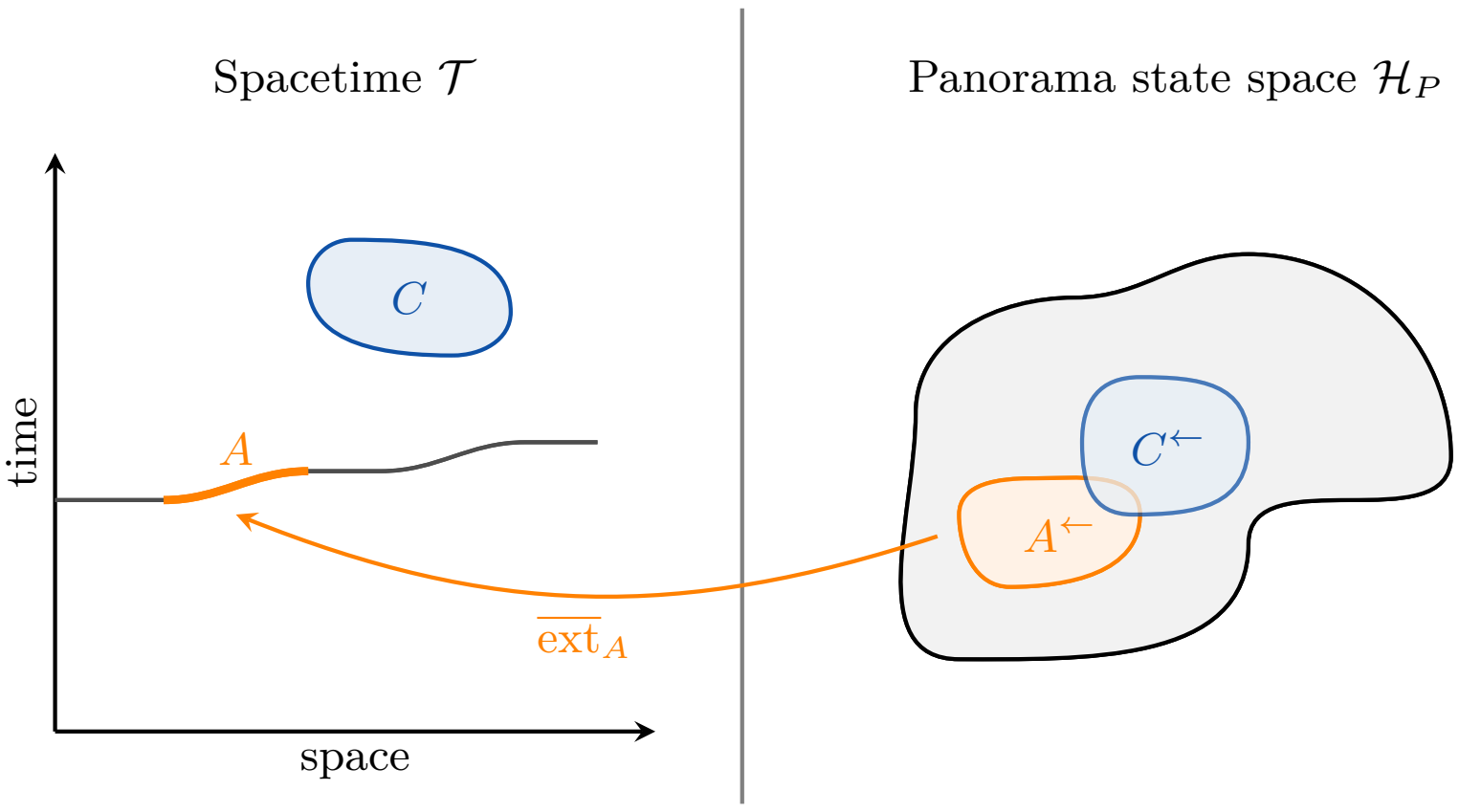
\begin{figure}[t]
	\centering
	\begin{tikzpicture}
		\draw[gray,thick] (0,5.5) -- (0,0);
		\node at (-2.75,5) {\small Spacetime $\mathcal{T}$};
		\draw[->,>=stealth,thick] (-4.75,0.5) to node[below] {\small space} (-0.6,0.5);
		\draw[->,>=stealth,thick] (-4.75,0.5) to node[above,rotate=90] {\small time} (-4.75,4.5);
		\begin{knot}
			\strand [thick,draw=black!70,looseness=1] (-4.75,2.1)
			to[out=right,in=left] (-4,2.1)
			to[out=right,in=left] (-3,2.3)
			to[out=right,in=left] (-2.5,2.3)
			to[out=right,in=left] (-1.5,2.5)
			to[out=right,in=left] (-1,2.5);
		\end{knot}
		\begin{knot}
			\strand [ultra thick,draw=myorange,looseness=1] (-4,2.1)
			to[out=right,in=left] node[above,color=myorange] {\small $A$} (-3,2.3);
		\end{knot}
		\begin{scope}[xshift=-5.5cm,yshift=2.5cm]
			\begin{knot}
				\strand [thick, myblue, fill=myblue!10, looseness=1] 
				(3.5,0.6)
				to[out=right, in=down] (3.9,0.9)
				to[out=up, in=right] (2.8,1.4)
				to[out=left, in=up] (2.5,1.1)
				to[out=down, in=left] (3.5,0.6);
			\end{knot}
			\node[color=myblue] at (3.2,1) {\small $C$};
		\end{scope}
		\node at (3,5) {\small Panorama state space $\mathcal{H}_P$};
		\begin{knot}
			\strand [thick, draw=black, fill=black!5, looseness=1] (1.5,1)
			to [out=right, in=down] (3.5,1.8)
			to [out=up, in=down] (4.9,2.4)
			to [out=up, in=right] (3.5,3.8)
			to [out=left, in=right] (2.3,3.5)
			to [out=left, in=up] (1.2,2.7)
			to [out=down, in=left] (1.5,1);
		\end{knot}
		\begin{knot}
			\strand [thick, draw=myorange, fill=myorange!10, looseness=1] (1.85,1.5)
			to [out=right, in=down] (2.75,2)
			to [out=up, in=right] (2,2.25)
			to [out=left, in=up] (1.5,2)
			to [out=down, in=left] (1.85,1.5);
		\end{knot}
		\node[color=myorange] at (2.2,1.85) {\small $A^\leftarrow$};
		\begin{scope}[xshift=0.75cm,yshift=0.5cm]
			\begin{knot}
				\strand [thick, draw=myblue, fill=myblue!10, looseness=1.2, opacity=0.5] (1.95,1.5)
				to [out=right, in=down] (2.75,2)
				to [out=up, in=right] (2,2.45)
				to [out=left, in=up] (1.6,2)
				to [out=down, in=left] (1.95,1.5);
			\end{knot}
			\node[color=myblue] at (2.2,1.95) {\small $C^\leftarrow$};
		\end{scope}
		\draw[->,>=stealth,thick,color=myorange] (1.35,1.85) to[bend left=20] node[below] {\small $\overline{\mathrm{ext}}_{A}$} (-3.5,2);
	\end{tikzpicture}
	\caption{\label{fig:overview-representations}\textbf{Extraction maps and representations.} For a subsystem $A$ of a time slice, a well-defined quantum state always exists, and hence so does the corresponding extraction map. For more general spacetime regions this need not be the case. For example, if $C$ is a region that does not admit a quantum-state description, then there is no extraction map $\trext{C}$. Nevertheless, the representations $A^\leftarrow$ and $C^\leftarrow$ exist for both regions. In general, these representations may overlap, so the Hilbert space need not factorise into the two subsystems.}
\end{figure}
	
\subsection{Representations}

There are scenarios where only the information in a spacetime region $A$ is relevant, and the panorama space itself is no longer needed after this information has been extracted. For this purpose, we define the map
	\begin{equation}
		\overline{\mathrm{ext}}_A\coloneqq\tr_P\circ\ext{P\to AP}.
	\end{equation}
Typically, the information about a spacetime region $A$ is contained only in a subsystem of $\mathcal{H}_P$. We denote this subsystem by $A^\leftarrow$, i.e., $\mathcal{H}_P=A^\leftarrow\otimes (A^\leftarrow)^c$, where $(A^\leftarrow)^c$ is the complementary system of $A^\leftarrow$. To extract the information about $A$, one only needs access to $A^\leftarrow$, not the whole space $\mathcal{H}_P$. Therefore, the extraction map can be written as
	\begin{equation}
		\trext{A}=\mathcal{M}_{A^\leftarrow\to  A}\circ\tr_{(A^\leftarrow)^c}
	\end{equation}
for some CPTP map $\mathcal{M}_{A^\leftarrow\to A}$, illustrating that only the representation $A^\leftarrow$ contains information about the spacetime region $A$. We say that the map $\tr_P\circ\ext{P\to AP}$ is independent of the subsystem $(A^\leftarrow)^c$ and call $A^\leftarrow$ the \emph{representation} of $A$.

Even though extraction maps are only defined for admissible regions, \emph{every} spacetime region $A$ has a corresponding representation, even if it cannot be assigned a well-defined quantum state (like the qubit at two different times in \cref{fig:times}), see \cref{fig:overview-representations}. In this case, the representation is defined as a subsystem of $\mathcal{H}_P$ such that for all extraction maps that map to admissible regions $D$ within $A$, i.e., $D\subseteq A$, $\trext{D}$ is independent of $(A^\leftarrow)^c$. In other words, the information for all admissible regions within $A$ is contained in $A^\leftarrow$.
Having representations for \emph{all} spacetime regions is a powerful feature of this framework. Each representation admits a well-defined quantum state, which allows correlations between systems to be analysed in the standard language of quantum information on the panorama space $\mathcal{H}_P$---an analysis that may be impossible at the level of spacetime regions. In summary, the panorama space captures the global information about the physical world, while extraction maps specify the information associated with individual spacetime regions.

\begin{figure}
	\centering
	\begin{tikzpicture}
		\draw[gray,thick] (0,5.5) -- (0,0);
		\node at (-2.75,5) {\small Spacetime $\mathcal{T}$};
		\draw[->,>=stealth,thick] (-4.75,0.5) to node[below] {\small space} (-0.6,0.5);
		\draw[->,>=stealth,thick] (-4.75,0.5) to node[above,rotate=90] {\small time} (-4.75,4.5);
		\draw[fill=LightGray, draw=black] (-3.5,2) rectangle (-2,3);
		\node at (-2.75,2.5) {\small $\mathcal{U}$};
		\draw[fill=myorange!15,draw=none, rounded corners] (-3.35,1.05) rectangle (-2.1,1.45);
		\draw[fill=myorange!15,draw=none, rounded corners] (-3.35,3.55) rectangle (-2.1,3.95);
		\node (A) at (-3.125,1.25) {\small $A$};
		\node (B) at (-2.375,1.25) {\small $B$};
		\draw[->,>=stealth] (A) -- (-3.125,2);
		\draw[->,>=stealth] (B) -- (-2.375,2);
		\node (Ap) at (-3.125,3.75) {\small $A'$};
		\node (Bp) at (-2.375,3.75) {\small $B'$};
		\draw[->,>=stealth] (-3.125,3) -- (Ap);
		\draw[->,>=stealth] (-2.375,3) -- (Bp);
		\node at (3,5) {\small Panorama state space $\mathcal{H}_P$};
		\begin{knot}
			\strand [thick, draw=black, fill=black!5, looseness=1] (1.5,1)
			to [out=right, in=down] (3.5,1.8)
			to [out=up, in=down] (4.9,2.4)
			to [out=up, in=right] (3.5,3.8)
			to [out=left, in=right] (2.3,3.5)
			to [out=left, in=up] (1.2,2.7)
			to [out=down, in=left] (1.5,1);
		\end{knot}
		\begin{knot}
			\strand [thick, draw=myorange, fill=myorange!10, looseness=1] (2,1.75)
			to [out=right, in=down] (3.25,2.25)
			to [out=up, in=right] (2.75,2.75)
			to [out=left, in=up] (1.5,2)
			to [out=down, in=left] (2,1.75);
		\end{knot}
		\draw[thick, dashed, draw=myorange] (2.375,2.725) -- (2.375,1.75);
		\node[color=black!70!white] at (2.05,2.2) {\small $A^\leftarrow$};
		\node[color=black!70!white] at (2.8,2.2) {\small $B^\leftarrow$};
		\node[color=myorange] at (3.25,3) {\footnotesize $(AB)^\leftarrow\!\!=\!(A'B')^\leftarrow$};
		\draw[->,>=stealth,thick,color=myorange] (1.35,1.85) to[bend left=20] node[below, pos=0.7] {\small $\overline{\mathrm{ext}}_{AB}$} (-2,1.25);
		\draw[->,>=stealth,thick,color=myorange] (1.55,2.5) to[bend right=20] node[above, pos=0.7] {\small $\overline{\mathrm{ext}}_{A'B'}$} (-2,3.75);
	\end{tikzpicture}
	\caption{\label{fig:example-unitary} \textbf{Two-qubit unitary.} Because unitaries preserve information, all information about the output systems $A'B'$ is already contained in the input systems $AB$. Therefore, the representation of the input systems $(AB)^\leftarrow$ is also a representation of the output systems. For consistency, the extraction maps have to fulfil $\trext{A'B'}=\mathcal{U}\circ\trext{AB}$.}
\end{figure}
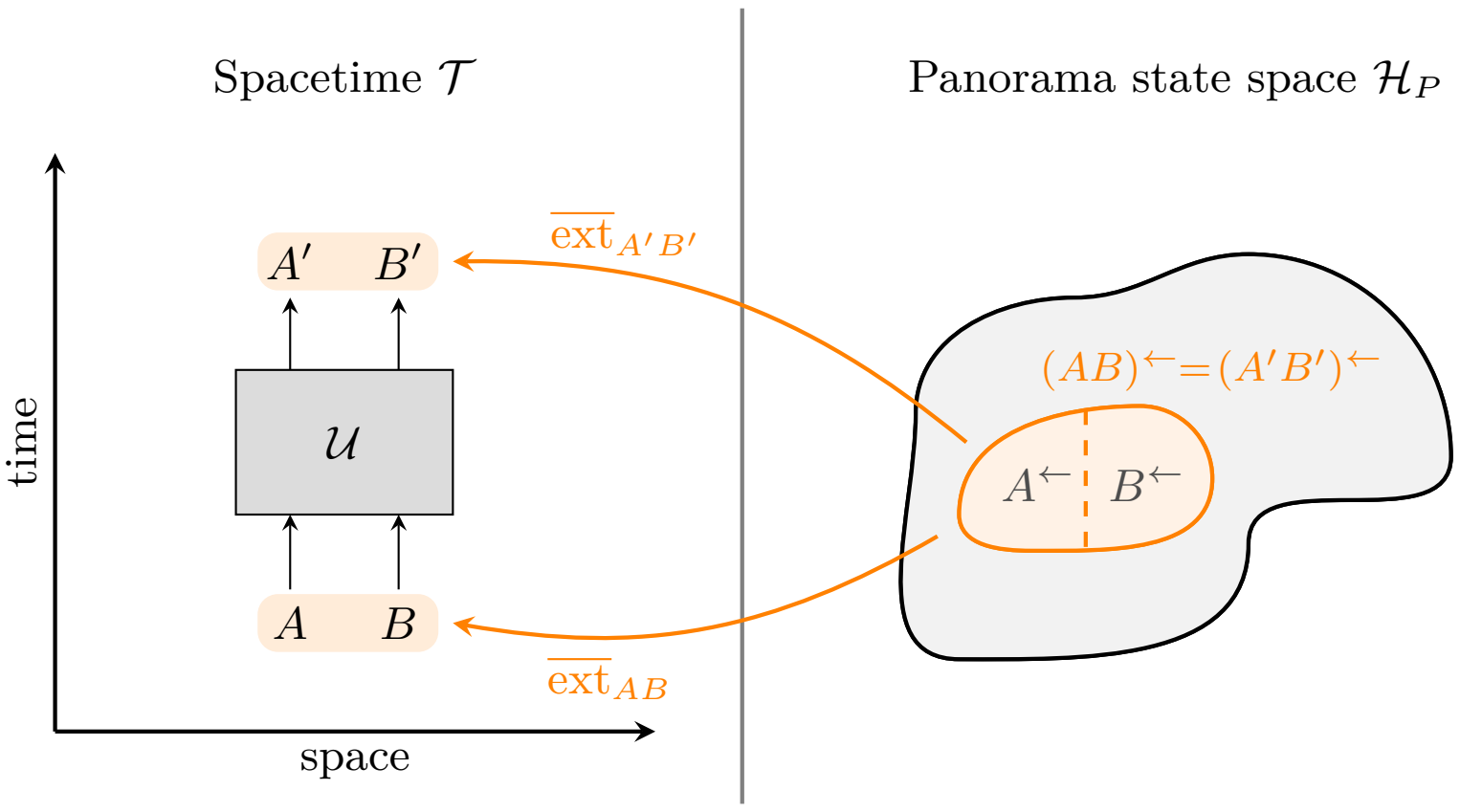

What are the limitations of describing joint quantum systems? To explore this, consider a unitary map $\mathcal{U}$ with two input systems, $A$ and $B$, and two output systems, $A'$ and $B'$, as illustrated in \cref{fig:example-unitary}. For simplicity, let all these systems be single qubits. For example, suppose $A$ and $B$ are in the states $\rho_A=\ketbra{+}{+}_A$ and $\rho_B=\ketbra{0}{0}_B$, respectively. To encode the information about the input qubits in the panorama space, we choose $A^\leftarrow\cong A$ and $B^\leftarrow\cong B$, and store the corresponding quantum states directly. Assume for simplicity that $\mathcal{H}_P=A^\leftarrow B^\leftarrow$, i.e., there are no systems in $\mathcal{H}_P$ other than the two representations. Then the panorama state is of the form
	\begin{equation}
		\rho_P=\rho_{A^\leftarrow B^\leftarrow}= \ketbra{+}{+}_{A^\leftarrow}\otimes\ketbra{0}{0}_{B^\leftarrow}.
	\end{equation}
The extraction maps then transfer this information to the physical systems $A$ and $B$. To satisfy the unitality condition~\cref{eq:overview-unital}, the extracted information is replaced by the maximally mixed state in the panorama space, yielding
	\begin{equation}
		\ext{P\to ABP}=(\mathcal{I}_{A^\leftarrow\to A}\otimes \pi_{A^\leftarrow})\otimes(\mathcal{I}_{B^\leftarrow\to B}\otimes\pi_{B^\leftarrow}),
	\end{equation}
where $\pi_{A^\leftarrow}$ is the map that prepares the maximally mixed state on system $A^\leftarrow$.
Since unitary dynamics preserves information, the information associated with the output systems $A'$ and $B'$ is fully determined by the input systems $AB$ and the unitary map. Accordingly, we may represent the output systems using the same state in the panorama space as the inputs, i.e., $(A'B')^\leftarrow=(AB)^\leftarrow$. This choice also takes into account the fact that, in general, one cannot access the information of both input and output systems simultaneously, for instance, when the unitary is the identity. For consistency, the extraction map for the output systems needs to fulfil
	\begin{equation}
		\trext{A'B'}=\mathcal{U}\circ\trext{AB}.
	\end{equation}
Note, however, that it is usually not possible to identify individual output representations with their corresponding inputs, such as $A'^\leftarrow=A^\leftarrow$. For instance, if the unitary $\mathcal{U}$ is a $\mathsf{CNOT}$ gate, determining the state of the output qubit $A'$ generally requires access to both $A^\leftarrow $ and $B^\leftarrow$, although the smallest representation of $A'$ is only a qubit subsystem of $(AB)^\leftarrow$, which coincides with neither $A^\leftarrow$ nor $B^\leftarrow$. As another example, when $\mathcal{U}$ is the $\mathsf{SWAP}$ operation, which exchanges the two qubits $A$ and $B$, then $A^\leftarrow$ is a representation of $B'$, while $B^\leftarrow$ is a representation of $A'$.
This example is further discussed in \cref{ex:twoqubitunitary} after introducing all the necessary technical elements of the framework.

\subsection{Application: Randomness generation}

\begin{figure}[t]
	\centering
	\begin{tikzpicture}[scale=1]
		\draw[gray,thick] (0,5.5) -- (0,0);
		\node at (-2.75,5) {\small Spacetime $\mathcal{T}$};
		\draw[fill=myorange!10,draw=none] (-3.75,0.5) -- (-2.75,1.5) -- (-4.75,3.5) -- (-4.75,0.5) -- cycle;
		\draw[fill=myorange!10,draw=none] (-1.75,0.5) -- (-2.75,1.5) -- (-0.75,3.5) -- (-0.75,0.5) -- cycle;
		\draw[fill=myorange!10,draw=none] (-3.75,0.5) -- (-2.75,1.5) -- (-1.75,0.5) -- cycle;
		\node[myorange] at (-1.3,1.8) {\footnotesize $E$};
		\draw[->,>=stealth,thin,black!60] (-2.1,1.15) -- (-2.68,1.44);
		\node[align=left,font=\scriptsize,black!60] at (-1.45,0.95) {start of\\generation};
		\draw [thick,myorange] (-2.75,1.5) -- (-0.75,3.5);
		\draw [thick,myorange] (-2.75,1.5) -- (-4.75,3.5);
		\node at (-2.75,1.5) {\color{black!60}$\bullet$};
		\node[black!60] at (-3.05,1.4) {\footnotesize $T$};
		\draw[->,>=stealth,thick] (-4.75,0.5) to node[below] {\small space} (-0.6,0.5);
		\draw[->,>=stealth,thick] (-4.75,0.5) to node[above,rotate=90] {\small time} (-4.75,4.5);
		\begin{knot}
			\strand [thick, draw=mygreen, looseness=1] (-4.745,2)
			to [out=right, in=left] (-3.75,2.2)
			to [out=right, in=left] (-2.75,2)
			to [out=right, in=left] (-1.9,1.9)
			to [out=right, in=left] (-0.75,2.05);
		\end{knot}
		\node[color=mygreen] at (-0.5,2.05) {\small $\Sigma$};
		\node (A) at (-2.75,2) {\color{myblue}$\bullet$};
		\node at (-2.75,2.35) {\small\color{myblue} $R$};
		\node at (3,5) {\small Panorama state space $\mathcal{H}_P$};
		\begin{knot}
			\strand [thick, draw=black, fill=black!5, looseness=1] (1.5,1)
			to [out=right, in=down] (3.5,1.8)
			to [out=up, in=down] (4.9,2.4)
			to [out=up, in=right] (3.5,3.8)
			to [out=left, in=right] (2.3,3.5)
			to [out=left, in=up] (1.2,2.7)
			to [out=down, in=left] (1.5,1);
		\end{knot}
		\begin{knot}
			\strand [thick, draw=myorange, fill=myorange!10, looseness=1] (1.85,1.5)
			to [out=right, in=down] (2.75,2)
			to [out=up, in=right] (2,2.25)
			to [out=left, in=up] (1.5,2)
			to [out=down, in=left] (1.85,1.5);
		\end{knot}
		\node[color=myorange] at (2.2,1.85) {\small $E^\leftarrow$};
		\begin{scope}[xshift=1.25cm,yshift=0.9cm]
			\begin{knot}
				\strand [thick, draw=myblue, fill=myblue!10, looseness=0.9] (1.95,1.5)
				to [out=right, in=down] (2.75,2)
				to [out=up, in=right] (2,2.45)
				to [out=left, in=up] (1.6,2)
				to [out=down, in=left] (1.95,1.5);
			\end{knot}
			\node[color=myblue] at (2.2,1.95) {\small $R^\leftarrow$};
		\end{scope}
		\draw[->,>=stealth,thick,color=myblue] (2.7,2.9) to[bend right=20] node[above, pos=0.58] {\small $\overline{\mathrm{ext}}_{R}$} (-2.5,2.05);
	\end{tikzpicture}
	\caption{\label{fig:overview-randomness}\textbf{Randomness.} The generated system $R$ is random if it cannot be predicted from the information in region $E$. General spacetime regions do not admit a description by a quantum state, hence this condition cannot be expressed directly using quantum states of spacetime regions. Instead, it can be formulated in the panorama space as $\rho_{R^\leftarrow E^\leftarrow}=\rho_{R^\leftarrow}\otimes\rho_{E^\leftarrow}$. In the conventional quantum state picture, one restricts the region $E$ to its intersection with the time slice $\Sigma$. Then it is possible to write the joint quantum state as $\rho_{RE|_{\Sigma}}$, which is, however, not sufficient to capture the unpredictability of $R$.}
\end{figure}
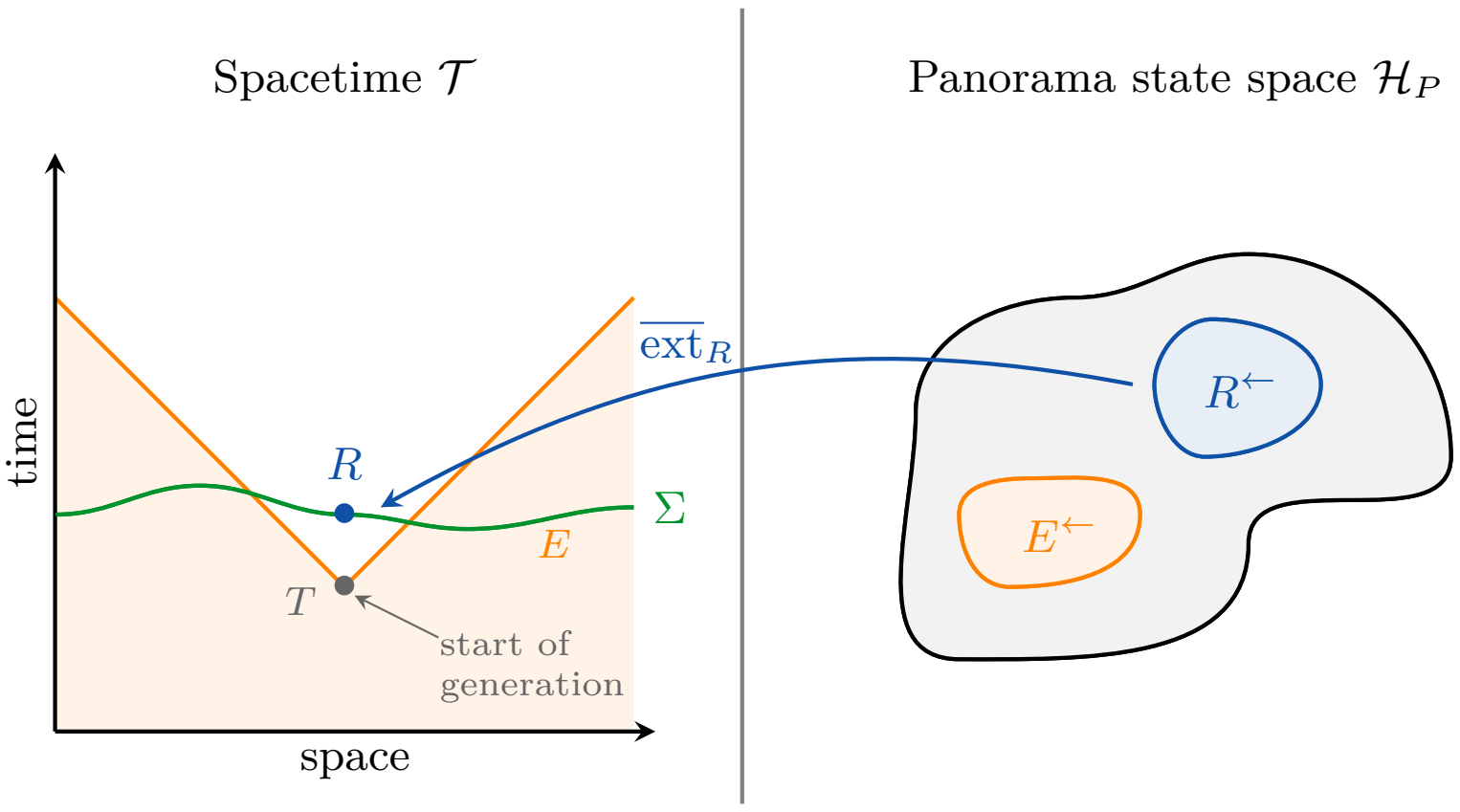

Representations allow us to discuss correlations between arbitrary spacetime regions, including regions that do not admit a well-defined quantum state. This is achieved by studying their representations in the panorama space: Consider two regions $A$ and $B$ in spacetime $\mathcal{T}$. In conventional QIT, where the joint system $AB$ admits a quantum-state description, the two systems are said to be independent if the state factorises, i.e.,
	\begin{equation}
		\label{eq:overview-independentspacetime}
		\rho_{AB}=\rho_A\otimes\rho_B.
	\end{equation}
Since a joint quantum state $\rho_{AB}$ does not exist in general, we define independence at the level of representations. Specifically, we say that $A$ and $B$ are independent if there exist representations $A^\leftarrow$ and $B^\leftarrow$ such that
	\begin{equation}
		\rho_{A^\leftarrow B^\leftarrow}=\rho_{A^\leftarrow}\otimes\rho_{B^\leftarrow}.
	\end{equation}
Note that this is only possible if the representations $A^\leftarrow$ and $B^\leftarrow$ do not overlap. Any overlap would imply shared information, which rules out independence in this sense. If a joint state $\rho_{AB}$ exists, independence implies that it factorises (\cref{lem:consistency}), but the converse does not hold in general.

This general notion of independence now allows us to treat problems that previously lacked an appropriate formal language. As an illustration, consider the concept of \emph{randomness}. Intuitively, a system is random if its outcomes are unpredictable. The challenge is to capture this intuition in a mathematically rigorous way. In the spacetime picture, this requirement translates into the condition that the system containing the randomness, denoted $R$, must be independent of all spacetime points outside the future causal cone of the event that starts its generation. Let $E$ denote the region outside of this future causal cone, as shown in~\cref{fig:overview-randomness}. If it were possible to assign a quantum state to the joint system $RE$, this requirement could be expressed as 
	\begin{equation}
		\rho_{RE}=\rho_R\otimes\rho_E,
	\end{equation}
ensuring that the system $E$ is completely independent of the randomness $R$ (analogous to \cref{eq:overview-independentspacetime}). In general, however, the region $E$ does not admit a quantum-state description, as explained above. Instead, we can analyse the structure of the corresponding representations for $R$ and $E$. On the level of the panorama space, we say that $R$ is random if there exist representations $R^\leftarrow$ and $E^\leftarrow$ such that
	\begin{equation}
		\rho_{R^\leftarrow E^\leftarrow}=\rho_{R^\leftarrow}\otimes\rho_{E^\leftarrow}.
	\end{equation}
In addition, randomness requires that the local spacetime state of $R$ itself is maximally mixed,
	\begin{equation}
		\rho_R=\overline{\mathrm{id}}_R,
	\end{equation}
which guarantees that all outcomes occur with equal probability.
In \cref{sec:randomness}, we show that this definition is fulfilled by the output of a simple protocol using the $\mathsf{CNOT}$ gate.

\subsection{More structures}

In principle, the framework admits the generalisation of standard concepts of quantum information theory to the panorama space. Several such generalisations will be discussed in the later sections, including quantum channels and distance measures. A central challenge in constructing these extensions is that there are often multiple inequivalent ways to generalise a given concept, all of which reduce to the standard formulation in the regimes covered by conventional quantum information theory. However, not all such generalisations allow for a consistent use within the framework or capture the required properties. We discuss some of the resulting difficulties, in particular with the definition of entropy measures, in \cref{sec:outlook}.

\section{Mathematical preliminaries}
\label{sec:preliminaries}

First, we introduce some mathematical structures and results that will be used to build the framework. Over the next sections, a lot of notation will be introduced, which is summarised in \cref{tab:notation}.

\afterpage{\clearpage
\renewcommand{\arraystretch}{1.2}
\begin{longtable}[t]{|c||c||p{7cm}||c|}
	\hline
	\textbf{Symbol} & \textbf{Variants} & \textbf{Description} & \\\hline\hline
	$\mathcal{H}_A$ & $A$ & Hilbert space of a quantum system $A$ & \\
	$\mathcal{H}_{A^c}$ & $A^c$ & Complementary subsystem to $\mathcal{H}_{A}$ & \cref{def:comp}\\
	$\mathcal{H}_A\cong\mathcal{H}_B$ &  & $\mathcal{H}_A$ is isomorphic to $\mathcal{H}_B$ & \\
	$\mathcal{B}(\mathcal{H})$ & & Set of bounded linear operators on $\mathcal{H}$ & \\
	$\mathcal{M}_{A\to B}$ & & Completely positive map from $\mathcal{B}(\mathcal{H}_A)$ to $\mathcal{B}(\mathcal{H}_B)$ & \\
	$\mathcal{I}_A$ & & Identity map on $\mathcal{B}(\mathcal{H}_A)$ & \\
	$\pi_A$ & & Preparation map $\mathbb{C}\to\mathcal{B}(\mathcal{H}_A)$ outputting the maximally mixed state $\mixed{A}$; the subscript denotes the \emph{output} system & \\
	${\mathrm{id}}_A\in\mathcal{B}(\mathcal{H}_A)$ & & Identity operator on $A$ &\\
	$\overline{\mathrm{id}}_A\in\mathcal{B}(\mathcal{H}_A)$ & & Maximally mixed state on $A$ &\\
	$\Omega_{AB}\in\mathcal{B}(\mathcal{H}_{AB})$ & & Maximally entangled state on $AB$ & \\
	\hline
	\hline
	$\mathcal{T}$ & & Spacetime & \cref{def:spacetime}\\
	$\prec$ & & Partial order on $\mathcal{T}$ & \\
	$\mathcal{P}(\mathcal{T})$ & & Power set of $\mathcal{T}$ & \\
	$A\subseteq\mathcal{T}$ & $A\in\mathcal{P}(\mathcal{T})$ & Spacetime region & \cref{def:powerset} \\
	$\Sigma\subseteq\mathcal{T}$ & & Spacelike region & \cref{def:spacelike} \\
	$\Xi$ & & Set of spacelike regions $\Sigma$ & \\
	$\mathrm{Cone}(A)$ & & Causal cone of $A$ & \cref{def:cone}\\
	$A^+$ & & Future causal cone of $A$ & \cref{def:cone}\\
	$A^-$ & & Past causal cone of $A$ & \cref{def:cone}\\
	\hline
	\hline
	$\mathcal{H}_P$ & $P$ & Panorama state space &   \\
	$\rho_P\in\mathcal{B}(\mathcal{H}_P)$ & & Panorama state & \\
	\paw & & World model: $(\mathcal{T},\mathcal{H}_P,\rho_P,\{\ext{D}\}_{D\in\Delta})$ & \cref{def:paw} \\
	$\ext{P\to DP}$ & $\ext{D}$ & Extraction map &   \\
	$\overline{\mathrm{ext}}_{P\to D}$ & $\overline{\mathrm{ext}}_{D}$ & $=\mathrm{tr}_P\circ\ext{P\to DP}$ &\\
	$\Delta$ & & Set of admissible regions & \cref{def:admissible}\\
	$\Delta_A$ & & Set of admissible regions for a spacetime region $A\subseteq\mathcal{T}$ & \cref{def:admissibleset}\\
	$A^\leftarrow$  & & Representation of spacetime region $A$ in $\mathcal{H}_P$ & \cref{def:rep}\\
	$A^\leftarrow_\mathrm{min}$ & & Minimal representation of $A$ & \cref{def:minimalrep}\\
	\hline
	\hline
	$D(\rho,\sigma)$ & & Trace distance $\tfrac{1}{2}\|\rho-\sigma\|_1$ & \\
	$d(\paw_1,\paw_2)$ & & Distance between world models & \cref{def:distworld} \\
	$\mathcal{B}^\varepsilon_{\mathfrak{U}}(\paw)$ & & $\varepsilon$-ball of worlds around $\paw$ agreeing on a set of admissible regions $\mathfrak{U}$ & \cref{def:epsilonball} \\
	\hline
	\hline
	$\mathfrak{C}_{A\to B|F}$ & & Channel specification from $A$ to $B$ with untouched $F$ & \cref{def:channelspecI} \\
	$\mathcal{J}$, $\mathcal{J}^{-1}$ & & Choi--Jamio{\l}kowski isomorphism and its inverse & \cref{rem:CJ} \\\hline
	\caption{\label{tab:notation}\textbf{Overview of notation and definitions.}}
\end{longtable}
\clearpage}

\begin{defn}[Complementary subsystem]
	\label{def:comp}
	Let $\mathcal{H}_A$ be a subsystem of a Hilbert space $\mathcal{H}$. Then the complementary subsystem to $\mathcal{H}_A$, denoted $\mathcal{H}_{A^c}$, is a subsystem such that $\mathcal{H}=\mathcal{H}_A\otimes\mathcal{H}_{A^c}$. It is determined by $\mathcal{H}_A$ together with the chosen factorisation of $\mathcal{H}$, and we write $A^c$ for it whenever the factorisation is clear from the context.
\end{defn}

\begin{rem}
	\label{rem:subsystem}
	Throughout, a subsystem $X$ of a Hilbert space $\mathcal{H}$ is identified with the algebra $\mathcal{B}(X)\otimes\mathrm{id}_{X^c}$ of operators acting on it alone (see \cite{Knill2000,Zanardi2001,Zanardi2004} for this algebraic notion of a subsystem). Accordingly, two	factorisations $\mathcal{H}=X\otimes X^c=Y\otimes Y^c$ describe the same subsystem, written	$X=Y$, if these algebras coincide. This is stronger than $X\cong Y$, which only asserts that the two spaces are isomorphic and says nothing about how they are embedded in $\mathcal{H}$.
\end{rem}

\begin{notation}
	We write $\mathcal{M}_{A\to B}$ to indicate that the completely positive (CP) map $\mathcal{M}$ goes from $\mathcal{H}_A$ to $\mathcal{H}_B$.
\end{notation}

\begin{notation}
	We denote the identity map on $\mathcal{H}_{A}$ by $\mathcal{I}_A$.
\end{notation}

\begin{defn}[Independence of input to CP map]
	A CP map $\mathcal{M}_{AB\to C}$ from $AB$ to $C$ is independent of $A$ if there exists a CP map $\mathcal{M}'_{B\to C}$ such that 
	\begin{equation}
		\mathcal{M}_{AB\to C}=\mathcal{M}'_{B\to C}\circ \mathrm{tr}_A.
	\end{equation}
\end{defn}

\begin{defn}[Unital map]
	A CP map $\mathcal{M}_{A\to A}$ is called unital if it preserves the identity:
	\begin{equation}
		\mathcal{M}_{A\to A}(\mathrm{id}_A)=\mathrm{id}_A.
	\end{equation}
\end{defn}

\Needspace{18\baselineskip}
For the convenience of the reader, we also state here Theorem~3.1 of~\cite{Renner2026}, since this will be used in later proofs. 

\begin{thm}[Theorem~3.1 of~\cite{Renner2026}]
	\label{thm:RW}
	Let $\mathcal{M}:P\to A\otimes P$ and $\mathcal{N}:P\to B$ be CP maps, where $P=I\otimes K\otimes J$ is finite-dimensional, such that
	\begin{itemize}
		\item[(i)] $\mathrm{tr}_A\circ\mathcal{N}\circ\mathcal{M}=\mathcal{N}$,\vspace{-7pt}
		\item[(ii)] $\mathrm{tr}_A\circ\mathcal{M}$ is unital and trace non-increasing,\vspace{-7pt}
		\item[(iii)] $\mathrm{tr}_P\circ\mathcal{M}$ is independent of $J$ and $\mathcal{N}$ is independent of $I$.
	\end{itemize}
	Then there exists a completely positive, trace-preserving (CPTP) map $\mathcal{D}:K\to K\otimes K$ (``doubling map'') such that
	\begin{equation}
		\mathcal{N}\circ\mathcal{M}=\left(\overline{\mathcal{M}}\otimes\overline{\mathcal{N}}\right)\circ\mathcal{D},
	\end{equation}
	where $\mathcal{D}$ is extended by the identity on $I$ and $J$, and $\overline{\mathcal{M}}:I\otimes K\to A$ and $\overline{\mathcal{N}}:K\otimes J\to B$ are CP maps defined by $\overline{\mathcal{M}}\circ\mathrm{tr}_J=\mathrm{tr}_P\circ\mathcal{M}$ and $\overline{\mathcal{N}}\circ\mathrm{tr}_I=\mathcal{N}$.
\end{thm}

Additionally, the following lemma will be useful in later proofs, but is not specific to the structures we introduce in subsequent sections. The proof can be found in \cref{app:proof-prelimlemma}.

\begin{lem}
	\label{lem:cat}
	Let $\mathcal{M}_{RS\to R'}$ be a CPTP map such that, for a state $\sigma_S$ with full support on $S$, 
	\begin{equation}
		\label{eq:Munitarycond}
		\mathcal{M}_{RS\to R'}(\Omega_{\tilde{R}R}\otimes\sigma_S)=\Omega_{\tilde{R}R'}.
	\end{equation}
	Then there exists a unitary map $\mathcal{U}_{R\to R'}$ such that 
	\begin{equation}
		\mathcal{M}_{RS\to R'}=\mathcal{U}_{R\to R'}\circ\tr_S.
	\end{equation}
\end{lem}

\section{The framework: Modelling quantum information in spacetime}
\label{sec:framework}

The goal of our framework is to unite aspects of quantum information theory and quantum field theory: On the one hand, we want to be able to model actions of agents and operations on quantum systems, which quantum information theory allows us to do. On the other hand, we would like to be able to put agents and operations at positions in spacetime, and give meaning to their spacetime position. To achieve this goal, we build an object that combines spacetime $\mathcal{T}$ (which we also refer to as the geometric space) with an abstract (information-theoretic) Hilbert space $\mathcal{H}_P$. While the geometric space allows us to give information an interpretation as a region in spacetime, the abstract Hilbert space enables us to define a quantum state $\rho_P\in\mathcal{B}(\mathcal{H}_P)$ representing \emph{all the information about the whole spacetime}. We will call the abstract Hilbert space the \emph{panorama state space} and states on it \emph{panorama states}. This abstract object naturally has to encapsulate that there are limitations to what we can know simultaneously about different regions in spacetime. This requires us to connect subsystems of $\mathcal{H}_P$ to regions in spacetime. The maps between the panorama state space and the geometric spacetime are at the heart of our framework, and many structures are built on them. The central object in our construction is the \emph{world model} (the ingredients of this definition will be explained in more detail below):

\begin{defn}[World model]
	\label{def:paw}
	A world model \paw is given by the tuple 
	\begin{equation}
		\paw=(\mathcal{T},\mathcal{H}_P,\rho_P,\{\ext{P\to DP}\}_{D\in\Delta}).
	\end{equation}
	Here, $\mathcal{T}$ is a spacetime, $\mathcal{H}_P$ is a Hilbert space (the panorama state space), $\rho_P\in\mathcal{B}(\mathcal{H}_P)$ is the panorama state, and $\{\ext{P\to DP}\}_{D\in\Delta}$ is a family of extraction maps. These maps are CPTP maps that are unital on $P$, i.e.,
	\begin{equation}
		\label{eq:extunital}
		\mathrm{tr}_D\circ\mathrm{ext}_{P\to D P}\left(\mathrm{id}_P\right)=\mathrm{id}_P.
	\end{equation}
	All systems are finite-dimensional.\footnote{This has a consequence when $\mathcal{T}$ is infinite, for instance a	continuum. If $\Sigma$ is an infinite spacelike region, then $\Sigma$ itself is admissible by \cref{con:0}, so $\mathcal{H}_\Sigma$ is finite-dimensional. By \cref{con:3}, every finite subset $S\subseteq\Sigma$ is admissible as well, and applying \cref{rem:subregionfactor} repeatedly shows that $\mathcal{H}_S=\bigotimes_{t\in S}\mathcal{H}_t$ is a tensor factor of $\mathcal{H}_\Sigma$. Hence only finitely many points of $\Sigma$ can carry a system of dimension greater than one. This is consistent with the interpretation of the panorama space as describing the information available about the world rather than its physical degrees of freedom: in any concrete protocol, only finitely many spacetime points carry information that is tracked.}
\end{defn}

\begin{rem}
	The unitality condition \cref{eq:extunital} ensures that the maps correctly extract information from the panorama state. Intuitively, it can be understood as follows: When an extraction map $\ext{P\to DP}$ maps information from $P$ to $D$, it has to change the relevant subsystem of $P$ accordingly (since the information about $D$ generally cannot exist both in $D$ and in $P$, unless it is classical). The unitality condition now guarantees that in case $P$ did not contain any information about $D$ in the first place (i.e., it was in a maximally mixed state) the extraction map does not add any information to $P$ in the extraction process.
\end{rem}

In the following, we discuss each of the elements of the world model in more detail.

\subsection{Spacetime}

We begin by introducing the notion of spacetime and regions in spacetime. 

\begin{defn}[Spacetime]
	\label{def:spacetime}
	A spacetime $\mathcal{T}$ is a partially ordered set of spacetime points with order relation denoted by $\prec$. Its elements are called \emph{spacetime points}. The partial order models the causal order of spacetime points.
\end{defn}

\begin{defn}[Spacetime region]
	\label{def:powerset}
	A spacetime region $A\subseteq\mathcal{T}$ is a subset of $\mathcal{T}$. The set of all spacetime regions is the power set of $\mathcal{T}$, denoted $\mathcal{P}(\mathcal{T})$. Since spacetime regions are sets in the usual set-theoretic way, the usual operations on sets are also defined for spacetime regions.
\end{defn}

\begin{defn}[Spacelike region]
	\label{def:spacelike}
	A spacelike region $\Sigma$ (informally also called a time slice) is a subset of $\mathcal{T}$ such that for all spacetime points $t,t'\in\Sigma$, $t\prec t'$ implies $t=t'$. We denote the set of all spacelike regions by~$\Xi$.
\end{defn}

\begin{defn}[Causal cone]
	\label{def:cone}
	The causal cone of a spacetime region $A\subseteq\mathcal{T}$ is defined as
	\begin{equation}
		\mathrm{Cone}(A)=\left\{t\in\mathcal{T}:\exists\,a\in A\ \text{s.t.}\ t\prec a\  \mathrm{or}\ a\prec t\right\}.
	\end{equation}
	Furthermore, the future and past causal cones are defined as
	\begin{align}
		A^+&=\left\{t\in\mathcal{T}:\exists\,a\in A\ \text{s.t.}\ a\prec t\right\}\\
		A^-&=\left\{t\in\mathcal{T}:\exists\,a\in A\ \text{s.t.}\ t\prec a\right\},
	\end{align}
	respectively. 
\end{defn}

\begin{rem}
	\label{rem:coneinclusion}
	Note that always $A\subseteq\mathrm{Cone}(A)$, $A\subseteq A^+$, and $A\subseteq A^-$, since for every $t\in A$, $t\prec t$. If we want to exclude the spacetime region itself explicitly from the cone, we write $A^+\setminus A$, for example.
\end{rem}

\begin{defn}[Spacelike separated regions]
	\label{def:spacelikesep}
	Two spacetime regions $A,B\subseteq\mathcal{T}$ are called spacelike separated if there is no pair $a\in A$, $b\in B$, such that $a\prec b$ or $b\prec a$.
\end{defn}

\subsection{Relation between spacetime and panorama space}
\label{subsec:relation}

\begin{notation}
	We often abbreviate $\mathrm{ext}_{P\to D P}$ by $\mathrm{ext}_D$ if it is clear from the context that the map extracts information from the system $P$. Also, we typically do not write identities; for example, $\mathrm{ext}_B\circ\mathrm{ext}_A$ stands for $\left(\mathcal{I}_A\otimes\mathrm{ext}_B\right)\circ\mathrm{ext}_A$. We say that two extraction maps $\ext{A}$ and $\ext{B}$ commute if $\ext{B}\circ\ext{A}=\ext{A}\circ\ext{B}$ (up to the order of the output systems).
\end{notation}

\begin{notation}
	We often write $\overline{\mathrm{ext}}_D$ for $\mathrm{tr}_P\circ\ext{D}$.
\end{notation}

\begin{defn}[Admissible regions]
	\label{def:admissible}
	A spacetime region $D\subseteq\mathcal{T}$ is called admissible if and only if there exists a map $\ext{D}$. The set of all admissible regions is denoted $\Delta$. 
\end{defn}

\begin{defn}
	\label{def:admissibleset}
	For a general spacetime region $A\subseteq\mathcal{T}$, the set of admissible regions contained in $A$ is defined as 
		\begin{equation}
			\Delta_A\coloneqq\{A_i\in\Delta : A_i\subseteq A\}.
		\end{equation}
\end{defn}

\begin{defn}[Representation]
	\label{def:rep}
	A representation $A^\leftarrow$ of $A\subseteq\mathcal{T}$ is a subsystem of $P$ such that $\overline{\mathrm{ext}}_{D}$ is independent of $(A^\leftarrow)^c$ for all $D\in\Delta_A$. Note that $A^\leftarrow$ always exists, since we can always choose $A^\leftarrow=P$, with trivial complement. 
\end{defn}

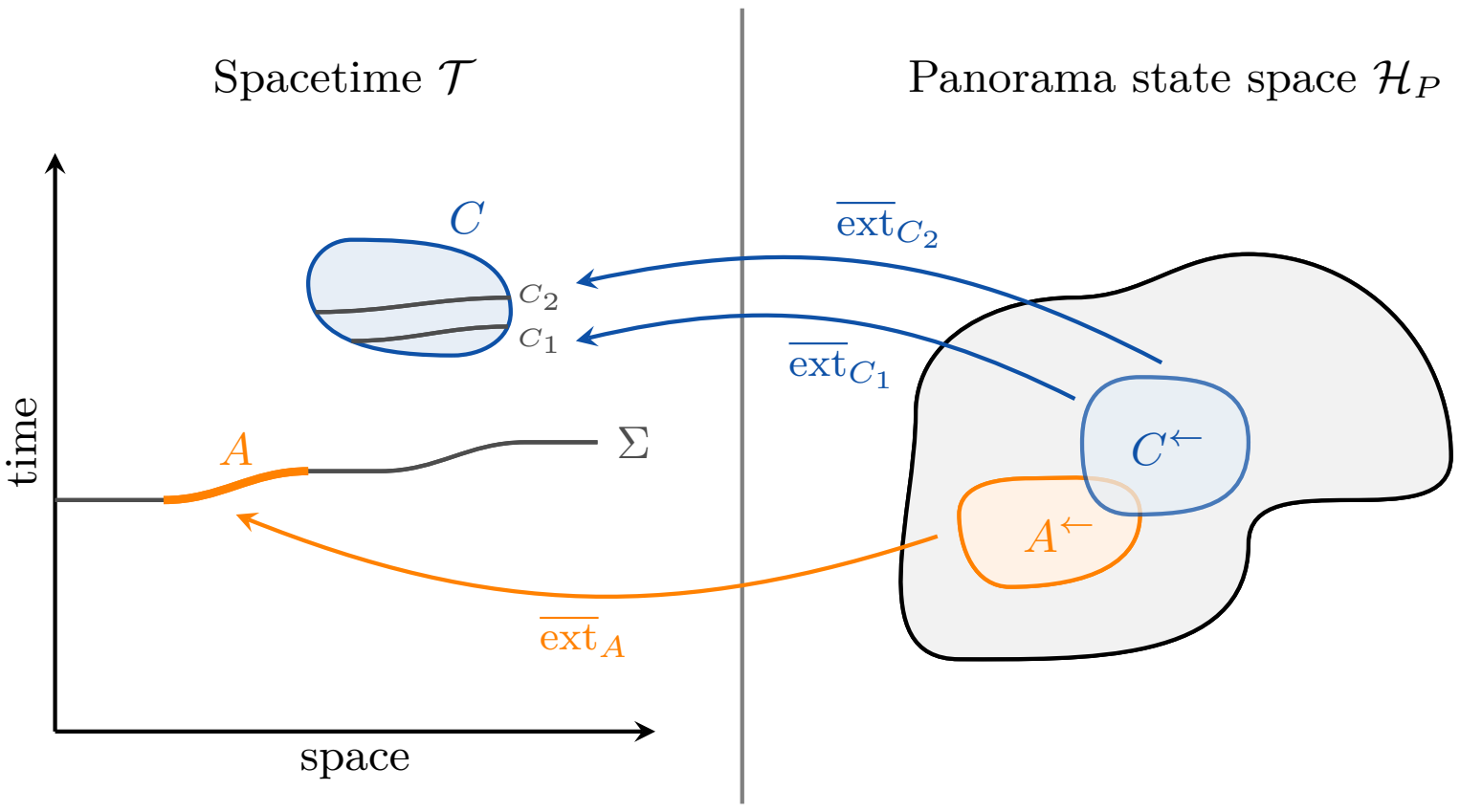
\begin{figure}
	\centering
	\begin{tikzpicture}
		\draw[gray,thick] (0,5.5) -- (0,0);
		\node at (-2.75,5) {\small Spacetime $\mathcal{T}$};
		\draw[->,>=stealth,thick] (-4.75,0.5) to node[below] {\small space} (-0.6,0.5);
		\draw[->,>=stealth,thick] (-4.75,0.5) to node[above,rotate=90] {\small time} (-4.75,4.5);
		\begin{knot}
			\strand [thick,draw=black!70,looseness=1] (-4.75,2.1)
			to[out=right,in=left] (-4,2.1)
			to[out=right,in=left] (-3,2.3)
			to[out=right,in=left] (-2.5,2.3)
			to[out=right,in=left] (-1.5,2.5)
			to[out=right,in=left] (-1,2.5);
		\end{knot}
		\node[black!70] at (-0.75,2.5) {\small $\Sigma$};
		\begin{knot}
			\strand [ultra thick,draw=myorange,looseness=1] (-4,2.1)
			to[out=right,in=left] node[above,color=myorange] {\small $A$} (-3,2.3);
		\end{knot}
		\begin{scope}[xshift=-5.5cm,yshift=2.5cm]
			\begin{knot}
				\strand [thick, myblue, fill=myblue!10, looseness=1] 
				(3.5,0.6)
				to[out=right, in=down] (3.9,0.9)
				to[out=up, in=right] (2.8,1.4)
				to[out=left, in=up] (2.5,1.1)
				to[out=down, in=left] (3.5,0.6);
			\end{knot}
			\begin{knot}
				\strand [thick,draw=black!70,looseness=1] (2.8,0.7)
				to[out=right,in=left] (3.88,0.8);
			\end{knot}
			\begin{knot}
				\strand [thick,draw=black!70,looseness=1] (2.55,0.9)
				to[out=right,in=left] (3.9,1);
			\end{knot}
			\node[color=black!70] at (4.1,0.7) {\tiny $C_1$};
			\node[color=black!70] at (4.1,1) {\tiny $C_2$};
			\node[color=myblue] at (3.6,1.55) {\small $C$};
		\end{scope}
		\node at (3,5) {\small Panorama state space $\mathcal{H}_P$};
		\begin{knot}
			\strand [thick, draw=black, fill=black!5, looseness=1] (1.5,1)
			to [out=right, in=down] (3.5,1.8)
			to [out=up, in=down] (4.9,2.4)
			to [out=up, in=right] (3.5,3.8)
			to [out=left, in=right] (2.3,3.5)
			to [out=left, in=up] (1.2,2.7)
			to [out=down, in=left] (1.5,1);
		\end{knot}
		\begin{knot}
			\strand [thick, draw=myorange, fill=myorange!10, looseness=1] (1.85,1.5)
			to [out=right, in=down] (2.75,2)
			to [out=up, in=right] (2,2.25)
			to [out=left, in=up] (1.5,2)
			to [out=down, in=left] (1.85,1.5);
		\end{knot}
		\node[color=myorange] at (2.2,1.85) {\small $A^\leftarrow$};
		\begin{scope}[xshift=0.75cm,yshift=0.5cm]
			\begin{knot}
				\strand [thick, draw=myblue, fill=myblue!10, looseness=1.2, opacity=0.5] (1.95,1.5)
				to [out=right, in=down] (2.75,2)
				to [out=up, in=right] (2,2.45)
				to [out=left, in=up] (1.6,2)
				to [out=down, in=left] (1.95,1.5);
			\end{knot}
			\node[color=myblue] at (2.2,1.95) {\small $C^\leftarrow$};
		\end{scope}
		\draw[->,>=stealth,thick,color=myorange] (1.35,1.85) to[bend left=20] node[below] {\footnotesize $\overline{\mathrm{ext}}_{A}$} (-3.5,2);
		\draw[->,>=stealth,thick,color=myblue] (2.9,3.05) to[bend right=20] node[above,pos=0.475] {\footnotesize $\overline{\mathrm{ext}}_{C_2}$} (-1.15,3.6);
		\draw[->,>=stealth,thick,color=myblue] (2.3,2.8) to[bend right=20] node[below,pos=0.475] {\footnotesize $\overline{\mathrm{ext}}_{C_1}$} (-1.15,3.2);
	\end{tikzpicture}	
	\caption{\label{fig:reps}\textbf{Representations of spacetime regions.} The region $A$ lies on a time slice $\Sigma$ and is admissible, so the extraction map $\trext{A}$ exists and is independent of $(A^\leftarrow)^c$. The region $C$ is extended in space and time and admits no quantum-state description, but its admissible subregions $C_1$ and $C_2$ do, and their extraction maps are independent of $(C^\leftarrow)^c$. Since $A$ lies in the past causal cone of $C$ and can therefore influence it, information about $A$ may also be accessible from $C$; accordingly, the two representations are drawn as overlapping.}
\end{figure}

Representations are the central notion connecting the two components of a world model. A representation $A^\leftarrow$ of a region $A$ is a subsystem of the panorama space with the property that \emph{anything we need to know about $A$} when answering a question is already contained in $A^\leftarrow$. Whatever can be extracted from any admissible subregion $D\in\Delta_A$ is already determined by $A^\leftarrow$ and does not depend on what the rest of the panorama space contains. This is illustrated in \cref{fig:reps} for a region $C$ that is extended in space and time and that we assume not to be admissible. The map $\trext{C}$ itself does not exist, but the admissible subregions $C_1$ and $C_2$ have extraction maps, and both are determined by the single subsystem $C^\leftarrow$.

Crucially, the requirement is imposed for all regions in $\Delta_A$ rather than for $A$ alone, which is what allows regions outside $\Delta$ to have representations at all. In \cref{fig:reps}, $C^\leftarrow$ collects the information accessible from anywhere within $C$, even though no quantum state can be assigned to $C$ itself. This is what makes it possible to speak of correlations between arbitrary spacetime regions, as we do in \cref{def:independent}. Furthermore, representations are not unique, and they can, in general, overlap. In \cref{fig:reps}, $A^\leftarrow$ and $C^\leftarrow$ share a subsystem, reflecting the fact that $A$ lies in the past causal cone of $C$ and hence that information about $A$ is also accessible from within $C$. The panorama space therefore need not factorise into the representations of two given regions. When it does, the regions are called IT-disjoint (\cref{def:ITdisjoint}), and this is the situation in which independence can be defined.

\begin{lem}
	\label{lem:repclosed}
	Representations are closed under enlargement: Let $A\subseteq \mathcal{T}$, and let $A^\leftarrow$ be a representation of $A$. Let $S$ be any subsystem of $(A^\leftarrow)^c$, so that
		\begin{equation}
			\mathcal{H}_P= A^\leftarrow\otimes \underbrace{S\otimes T}_{= (A^\leftarrow)^c}.
		\end{equation}
	Then $A^\leftarrow\otimes S$ is also a representation of $A$.
\end{lem}

\begin{proof}
		Let $D\in\Delta_A$. Since $A^\leftarrow$ is a representation of $A$, the map $\trext{D}$ is independent of $(A^\leftarrow)^c$, i.e., there exists a CP map
		$\mathcal{M}_{A^\leftarrow\to D}$ such that
		\begin{equation}
			\label{eq:repenlarge1}
			\trext{D}=\mathcal{M}_{A^\leftarrow\to D}\circ\tr_{(A^\leftarrow)^c}.
		\end{equation}
		Because $(A^\leftarrow)^c=S\otimes T$ and partial traces over distinct tensor factors commute, $\tr_{(A^\leftarrow)^c}=\tr_S\circ\tr_T$. Setting
		$\mathcal{M}'_{A^\leftarrow S\to D}\coloneqq\mathcal{M}_{A^\leftarrow\to D}\circ\tr_S$, which is CP as a composition of CP maps, and using
		$(A^\leftarrow\otimes S)^c=T$, we obtain
		\begin{equation}
			\mathcal{M}'_{A^\leftarrow S\to D}\circ\tr_{(A^\leftarrow S)^c}
			=\mathcal{M}_{A^\leftarrow\to D}\circ\tr_S\circ\tr_T
			=\mathcal{M}_{A^\leftarrow\to D}\circ\tr_{(A^\leftarrow)^c}
			=\trext{D},
		\end{equation}
		where the last step is \cref{eq:repenlarge1}. Hence, $\trext{D}$ is independent of $(A^\leftarrow\otimes S)^c$. Since $D\in\Delta_A$ was arbitrary, $A^\leftarrow\otimes S$ is a representation of $A$.
\end{proof}
	
\begin{lem}
	\label{lem:repshrink}
	Let $A^\leftarrow$ be a representation of $A\subseteq\mathcal{T}$ and let $A'\subseteq A$. Then $A^\leftarrow$ is also a representation of $A'$.
\end{lem}

\begin{proof}
	Since $A'\subseteq A$, we have $\Delta_{A'}\subseteq\Delta_{A}$. By assumption $\trext{D}$ is independent of $(A^\leftarrow)^c$ for all $D\in\Delta_{A}$, hence
	in particular for all $D\in\Delta_{A'}$.
\end{proof}

\begin{defn}[Minimal representation]
	\label{def:minimalrep}
	A representation $\minrep{A}$ of $A\subseteq\mathcal{T}$ is called minimal if for every representation $A^\leftarrow$ of $A$, there exists a subsystem $A^\leftarrow_{\mathrm{Rest}}$ such that $A^\leftarrow=\minrep{A}\otimes A^\leftarrow_{\mathrm{Rest}}$ as subsystems of $\mathcal{H}_P$.
\end{defn}

\begin{rem}
	A minimal representation need not exist.\footnote{For example, let $\trext{A}$ read out the parity $Z\otimes Z$ of two qubits classically. The subsystems with operator algebras $\langle X\otimes\mathrm{id},\,Z\otimes Z\rangle$ and $\langle\mathrm{id}\otimes X,\,Z\otimes Z\rangle$ are tensor factors of $\mathcal{H}_P$ and both are representations of $A$, since each contains $Z\otimes Z$, but they share no tensor factor that is a representation: their common part is spanned by $\mathrm{id}$ and $Z\otimes Z$, which is not a factor. See \cite{Beny2007,BlumeKohout2010} for an algebraic description of the information preserved by a channel.} \Cref{lem:unitaryext} below gives a sufficient condition for its existence.
\end{rem}

\begin{lem}
	Let $A\subseteq\mathcal{T}$. If $\minrep{A}$ exists, it is unique, i.e., any two minimal representations of $A$ are the same subsystem of $\mathcal{H}_P$. 
\end{lem}
\begin{proof}
	Let $\minrep{A}$ and $\tilde{A}^\leftarrow_\mathrm{min}$ be two minimal representations of $A$. By the definition of a minimal representation for $\minrep{A}$, it holds that
	\begin{equation}
		\label{eq:minA}
		\tilde{A}^\leftarrow_\mathrm{min}=\minrep{A}\otimes\tilde{A}^\leftarrow_\mathrm{Rest}.
	\end{equation}
	The same argument works for $\tilde{A}^\leftarrow_\mathrm{min}$ (since it is also minimal), i.e., 
	\begin{equation}
		\label{eq:minAtilde}
		\minrep{A}= \tilde{A}^\leftarrow_\mathrm{min}\otimes A^\leftarrow_\mathrm{Rest}.
	\end{equation}
	Inserting \cref{eq:minA} into \cref{eq:minAtilde} yields
	\begin{equation}
		\minrep{A}=\minrep{A}\otimes\tilde{A}^\leftarrow_\mathrm{Rest}\otimes A^\leftarrow_\mathrm{Rest}.
	\end{equation}
	Comparing dimensions, this equation can only hold if $\tilde{A}^\leftarrow_\mathrm{Rest}$ and $A^\leftarrow_\mathrm{Rest}$ are trivial (i.e., one-dimensional), hence
	\begin{equation}
		\minrep{A}= \tilde{A}^\leftarrow_\mathrm{min}
	\end{equation}
	as subsystems of $\mathcal{H}_P$.
\end{proof}

\begin{defn}[IT-disjoint]
	\label{def:ITdisjoint}
	Two spacetime regions $A,B\subseteq\mathcal{T}$ are called information-theoretically disjoint (IT-disjoint) if and only if there exist representations $A^\leftarrow$ and $B^\leftarrow$ of $A$ and $B$, respectively, such that $\mathcal{H}_P=A^\leftarrow\otimes B^\leftarrow\otimes \mathcal{H}_\mathrm{Rest}$. 
\end{defn}

\begin{defn}
	[Independence of spacetime regions]
	\label{def:independent} Let $\rho_P$ be the panorama state given by a world model $\mathbb{W}$. Let
	$A\subseteq\mathcal{T}$ and $B\subseteq\mathcal{T}$ be such that $A\cap B=\emptyset$. We say that $A$ and $B$ are independent if and only if there exist representations $A^\leftarrow$ and $B^\leftarrow$ of $A$ and $B$, respectively, with $\mathcal{H}_P=A^\leftarrow\otimes B^\leftarrow\otimes\mathcal{H}_{\mathrm{Rest}}$ such that $\rho_{A^\leftarrow B^\leftarrow}=\PTr{(A^\leftarrow B^\leftarrow)^c}{\rho_P}=\rho_{A^\leftarrow}\otimes \rho_{B^\leftarrow}$.
\end{defn}

\begin{rem}
	From \cref{def:independent} it in particular follows that independent spacetime regions are IT-disjoint. 
\end{rem}

\begin{lem}
	\label{lem:minrepdisjoint}
	If $A,B\subseteq\mathcal{T}$ are IT-disjoint and $\minrep{A}$ and $\minrep{B}$ exist, then there is a subsystem $\mathcal{H}_{\mathrm{Rest}}$ of $\mathcal{H}_P$ such that
	\begin{equation}
		\mathcal{H}_P=\minrep{A}\otimes\minrep{B}\otimes\mathcal{H}_{\mathrm{Rest}}.
	\end{equation}
\end{lem}
\begin{proof}
	Because $A$ and $B$ are IT-disjoint, there exist representations $A^\leftarrow$ and $B^\leftarrow$ such that $\mathcal{H}_P=A^\leftarrow\otimes B^\leftarrow\otimes\mathcal{H}_{\mathrm{Rest}}$. Additionally, by \cref{def:minimalrep}, $A^\leftarrow=\minrep{A}\otimes A^\leftarrow_{\mathrm{Rest}}$ and $B^\leftarrow=\minrep{B}\otimes B^\leftarrow_{\mathrm{Rest}}$ as subsystems of $\mathcal{H}_P$. Refining the first factorisation by the latter two yields
	\begin{align}
		\mathcal{H}_P&=\minrep{A}\otimes A^\leftarrow_{\mathrm{Rest}}\otimes \minrep{B}\otimes B^\leftarrow_{\mathrm{Rest}}\otimes\mathcal{H}_{\mathrm{Rest}}\\
		&=\minrep{A}\otimes\minrep{B}\otimes\tilde{\mathcal{H}}_{\mathrm{Rest}},
	\end{align}
	where $\tilde{\mathcal{H}}_{\mathrm{Rest}}\coloneqq A^\leftarrow_{\mathrm{Rest}}\otimes B^\leftarrow_{\mathrm{Rest}}\otimes\mathcal{H}_{\mathrm{Rest}}$. These are identities of subsystems, since the five factors are mutually commuting tensor factors of $\mathcal{H}_P$.
\end{proof}

\subsection*{Consistency conditions}

There are three consistency conditions that have to be fulfilled by \paw to ensure that the panorama state correctly reflects the information about the world, and that the way it is mapped to the spacetime regions does not create any inconsistencies:

\begin{cons}{con:3}
	If $A\in\Delta$ and $C\subseteq A$, then $C\in\Delta$. 
\end{cons}

\begin{cons}{con:0}
	If $A\subseteq\mathcal{T}$ is spacelike (i.e., $A\in\Xi)$, then $A\in\Delta$.
\end{cons}
 
\begin{cons}{con:1}
For $A,B\in\Delta$ with $A\cap B=\emptyset$, the region $A\cup B$ is admissible if and only if $\ext{A}$ and $\ext{B}$ commute, and in this case 
	\begin{equation}
		\ext{A\cup B}=\ext{B}\circ\ext{A}=\ext{A}\circ\ext{B}.
	\end{equation}
	Moreover, for every $A\in\Delta$ there is a finite subset $A_0\subseteq A$ such that $\ext{A}=\ext{A_0}$.
\end{cons}

\begin{highlight}
	From now on, we work in a fixed world model \paw that fulfils~\cref{con:3,con:0,con:1}, unless noted otherwise.
\end{highlight}

We will see examples of such world models in \cref{sec:exmp}.

\begin{thm}
	\label{thm:excon4}
	Let $A,B\subseteq\mathcal{T}$ be spacelike separated. Then for all pairs of admissible regions $A_i\in \Delta_A$, $B_j\in \Delta_B$, the maps $\ext{A_i}$ and $\ext{B_j}$ commute.
\end{thm}

\begin{proof}
	By \cref{con:1}, there are finite regions $A_{i,0}\subseteq A_i$ and $B_{j,0}\subseteq B_j$ with 
		\begin{equation}
			\label{eq:proofextmaps}
			\ext{A_i}=\ext{A_{i,0}},\hspace{20pt}\ext{B_j}=\ext{B_{j,0}}.
		\end{equation}
	Then by \cref{con:3} and repeated use of \cref{con:1}, the maps $\ext{A_{i,0}}$ and $\ext{B_{j,0}}$ are compositions of the extraction maps for single points $a\in A_{i,0}$ and $b\in B_{j,0}$, respectively. For every pair $(a,b)$, the region $\{a,b\}\subseteq\mathcal{T}$ is spacelike (because $A$ and $B$ are spacelike separated) and therefore, by \cref{con:0}, admissible. Hence, $\ext{a}$ and $\ext{b}$ commute for every pair $a\in A_{i,0}$, $b\in B_{j,0}$. Consequently, $\ext{A_{i,0}}$ and $\ext{B_{j,0}}$ commute and, because of \cref{eq:proofextmaps}, also $\ext{A_i}$ and $\ext{B_j}$ commute.
\end{proof}

\begin{rem}
	\label{rem:con4content}
	Since every admissible region belongs to the set of its own admissible subregions, \cref{thm:excon4} in particular implies that the extraction maps of two admissible, spacelike separated regions commute.
\end{rem}

\begin{rem}
	\label{rem:timesymmetry}
	\Cref{con:3,con:0,con:1} are invariant under reversing the order $\prec$: they only refer to whether two spacetime points are causally related, not to which of them is the earlier one. The same is true for the notions of representation, IT-disjointness and independence. Up to this point, the framework thus does not distinguish between past and future. This distinction will only enter later, through additional assumptions that refer to future or past causal cones: the choice of the untouched region of a channel specification (see \cref{rem:QITchannel}) and, in \cref{sec:randomness}, the trigger event (\cref{def:randomness}) and the state preparation device (\cref{def:stateprep}).
\end{rem}

\begin{rem}
	\label{rem:emptyadmissible}
	From \cref{con:3} it follows that the empty region is admissible: Since $\emptyset\subseteq A$ for any $A\in\Delta$, we directly get that $\emptyset\in\Delta$. Its extraction map is taken to be the identity, $\ext{\emptyset}=\mathcal{I}_P$. This is the natural choice compatible with \cref{con:1}, which requires $\ext{\emptyset}\circ\ext{A}=\ext{A}\circ\ext{\emptyset}=\ext{A}$ for all $A\in\Delta$.
\end{rem}

\begin{rem}
	\label{rem:subregionfactor}
	\Cref{con:3,con:1} together imply that the extraction map of an admissible region is determined by the extraction maps of its parts. Indeed, let $A\in\Delta$ and $C\subseteq A$. By \cref{con:3}, both $C$ and $A\setminus C$ are admissible, and since their union $A$ is admissible, \cref{con:1} implies that $\ext{C}$ and $\ext{A\setminus C}$ commute and that
	\begin{equation}
		\ext{A}=\ext{A\setminus C}\circ\ext{C},\qquad \mathcal{H}_A=\mathcal{H}_C\otimes\mathcal{H}_{A\setminus C}.
	\end{equation}
	Additionally, from the above it follows that
	\begin{equation}
		\trext{C}=\tr_{A\setminus C}\circ\trext{A}
	\end{equation}
	by tracing out $P$ and $A\setminus C$.
\end{rem}

\begin{lem} 
	\label{lem:jointrep}
	Let $R^\leftarrow$ be a representation of both $A\subseteq\mathcal{T}$ and $B\subseteq\mathcal{T}$. Then $R^\leftarrow$ is also a representation of $A\cup B$.
\end{lem}
	\begin{proof}
		 Let $D\in\Delta_{A\cup B}$ and set $D_A\coloneqq D\cap A\in\Delta_A$ and $D_B\coloneqq D\setminus A\in\Delta_B$, which are admissible due to \cref{con:3}. Note also that they are disjoint and $D_A\cup D_B=D\in\Delta$. By \cref{con:1}, $\ext{D_A}$ and $\ext{D_B}$ commute and $\ext{D}=\ext{D_B}\circ\ext{D_A}$, hence $\trext{D}=\mathcal{N}\circ\mathcal{M}$ with $\mathcal{M}\coloneqq\ext{D_A}$ and $\mathcal{N}\coloneqq\trext{D_B}$. We apply \cref{thm:RW} with $I$ trivial, $K\coloneqq R^\leftarrow$ and $J\coloneqq(R^\leftarrow)^c$, so that $P=K\otimes J$, and systems $A$ and $B$ taken to be $D_A$ and $D_B$. Condition (i) holds because, using the commutation and the trace-preservation of $\tr_{D_A}\circ\ext{D_A}$, $\tr_{D_A}\circ\mathcal{N}\circ\mathcal{M}=\tr_P\circ\tr_{D_A}\circ\ext{D_A}\circ\ext{D_B}=\tr_P\circ\ext{D_B}=\mathcal{N}$. Condition (ii) holds due to the unitality of extraction maps \cref{eq:extunital} and because $\tr_{D_A}\circ\ext{D_A}$ is trace-preserving, hence trace non-increasing. Condition (iii) holds because $\tr_P\circ\mathcal{M}=\trext{D_A}$ is independent of $J$ (as $R^\leftarrow$ is a representation of $A$) and independence of $\mathcal{N}$ from the trivial system $I$ is trivial. \Cref{thm:RW} thus yields a CPTP map $\mathcal{D}_{K\to KK}$ with $\mathcal{N}\circ\mathcal{M}=(\overline{\mathcal{M}}\otimes\overline{\mathcal{N}})\circ\mathcal{D}_{K\to KK}$, where $\overline{\mathcal{M}}_{K\to D_A}$ is defined by $\overline{\mathcal{M}}\circ\tr_J=\trext{D_A}$ and $\overline{\mathcal{N}}=\mathcal{N}$ (since $I$ is trivial). Finally, $\mathcal{N}=\trext{D_B}$ is independent of $J$ as well (as $R^\leftarrow$ is a representation of $B$), i.e., $\mathcal{N}=\mathcal{N}'_{K\to D_B}\circ\tr_J$. Altogether,
	\begin{equation}
		\trext{D}=(\overline{\mathcal{M}}\otimes\mathcal{N}')\circ\mathcal{D}_{K\to KK}\circ\tr_{J},
	\end{equation}
	which is independent of $J=(R^\leftarrow)^c$. Since $D\in\Delta_{A\cup B}$ was arbitrary, $R^\leftarrow$ is a representation of $A\cup B$.
\end{proof}

\begin{lem}
	\label{cor:corofcon5}
	Let $\ext{A}$ and $\ext{B}$ be such that $\trext{A}$ and $\trext{B}$ are independent of $(A^\leftarrow)^c$ and $(B^\leftarrow)^c$ (i.e., $A^\leftarrow/B^\leftarrow$ is a representation of $A/B$), respectively, and $\mathcal{H}_P=A^\leftarrow\otimes B^\leftarrow\otimes\mathcal{H}_{\mathrm{Rest}}$. Then $(AB)^\leftarrow=A^\leftarrow\otimes B^\leftarrow$ is a representation of $AB$.
\end{lem}

\begin{proof}
	Apply \cref{lem:repclosed} with $S=B^\leftarrow$, $T=\mathcal{H}_{\mathrm{Rest}}$,	and again with the roles of $A^\leftarrow$ and $B^\leftarrow$ exchanged: Since $A^\leftarrow$ is a representation of $A$, $A^\leftarrow\otimes B^\leftarrow$ is also a representation of $A$. Analogously, $A^\leftarrow\otimes B^\leftarrow$ is a representation of $B$. According to \cref{lem:jointrep}, $A^\leftarrow\otimes B^\leftarrow$ is then also a representation of the joint region $AB$.
\end{proof}

\begin{figure}[t]
	\centering
	\begin{tikzpicture}[scale=1.5]
		\draw[fill=LightGray] (0,-0.25) rectangle (0.75,0.75);
		\node at (0.375,0.25) {$\mathrm{ext}_A$};
		\draw[fill=LightGray] (1.5,-0.75) rectangle (2.25,0.25);
		\node at (1.875,-0.25) {$\mathrm{ext}_B$};
		\node at (-0.95,0.25) {\small $\rho_P$};
		\draw (-0.75,0.25) to node[above] {\small $P$} (0,0.25);
		\draw (0.75,0) to node[above] {\small $P$} (1.5,0);
		\draw (2.25,0) to node[above] {\small $B$} (3,0);
		\draw (0.75,0.5) to node[above] {\small $A$} (3,0.5);
		\draw (2.25,-0.5) to node[above] {\small $P$} (3,-0.5);
		\draw[thick] (3,-0.6) -- (3,-0.4);
		\draw[thick] (3.05,-0.56) -- (3.05,-0.44);
		\draw[decoration={snake,segment length=2mm, amplitude=.7mm},decorate,thick,color=myorange] (1.35,0) -- (1.35,0.5);
		\draw[decoration={snake,segment length=2mm, amplitude=.7mm},decorate,thick,color=myorange] (2.4,0) -- (2.4,0.5);
		\node at (3.15,0.25) {\Huge$\}$};
		\node at (3.55,0.25) {\small $\rho_{AB}$};
	\end{tikzpicture}
	\caption{\label{fig:consistency}\textbf{Extraction of an entangled state.} After applying $\mathrm{ext}_A$ to $\rho_P$, the entanglement is present between $A$ and $P$ (depicted by the wiggly orange line). Hence, in order for $\mathrm{ext}_B$ to extract the entanglement between $A$ and $B$ correctly, it has to depend non-trivially on its input $P$.}
\end{figure}
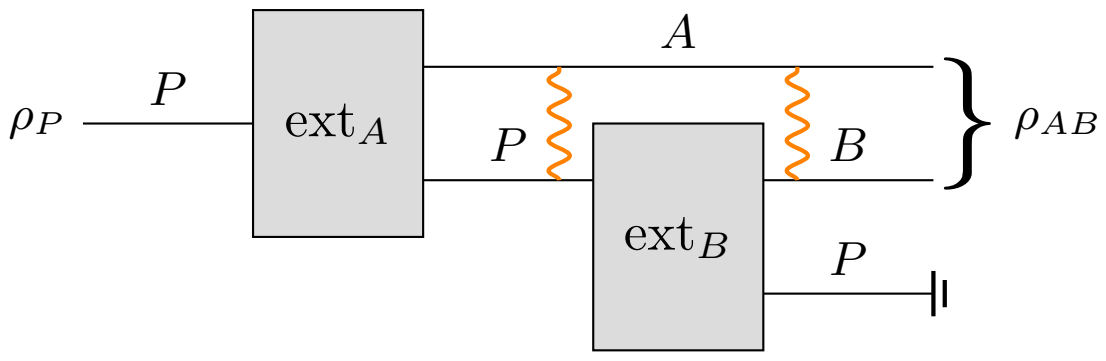

\begin{rem}
	It is important that the maps $\mathrm{ext}_D$ depend non-trivially on their input $P$. To illustrate this, consider a scenario where $A$ and $B$ are disjoint subsets of a spacelike region $\Sigma$ and $\rho_{AB}=\overline{\mathrm{ext}}_{A B}(\rho_P)$ is maximally entangled. The circuit diagram in \cref{fig:consistency} illustrates that this entanglement can only be generated if $\mathrm{ext}_B$ depends non-trivially on its input $P$. 
\end{rem}

\subsection*{IT-disjointness and independence in the world model}

\begin{lem}
	\label{lem:ABinDelta}
	Let $A,B\in\Delta$ be spacelike separated. Then $A\cup B\in\Delta$.
\end{lem}
\begin{proof}
	Since $A$ and $B$ are admissible and spacelike separated, \cref{thm:excon4} implies that $\ext{A}$ and $\ext{B}$ commute (see \cref{rem:con4content}), and since $A\cap B=\emptyset$, \cref{con:1} yields $A\cup B\in\Delta$.
\end{proof}
	
\begin{defn}[Unitary representation]
	\label{def:unitaryrep}
	Let $A\in\Delta$. A subsystem $A^\leftarrow$ of $P$ is called a unitary representation of $A$ if there exists a unitary map $\mathcal{U}_{A^\leftarrow\to A}$ such that
	\begin{equation}
		\trext{A}=\mathcal{U}_{A^\leftarrow\to A}\circ\tr_{(A^\leftarrow)^c}.
	\end{equation}
	A unitary representation is in particular a representation of $A$: for every $A_i\in\Delta_A$, \cref{rem:subregionfactor} gives $\trext{A_i}=\tr_{A\setminus A_i}\circ\mathcal{U}_{A^\leftarrow\to A}\circ\tr_{(A^\leftarrow)^c}$, which is independent of $(A^\leftarrow)^c$.
\end{defn}

	\begin{lem}
		\label{lem:unitarydisjoint}
		Let $A\in\Delta$ have a unitary representation $A^\leftarrow$, and let $B\subseteq\mathcal{T}$ with $A\cap B=\emptyset$ be such that $\ext{A}$ commutes with $\ext{B_j}$ for all $B_j\in\Delta_B$. Then $(A^\leftarrow)^c$ is a representation of $B$ and, in particular, $A$ and $B$ are IT-disjoint.
	\end{lem}

\begin{proof}
	Set $M\coloneqq A^\leftarrow$. Since $M$ is a unitary representation of $A$, the map $\trext{A}$ has the form
		\begin{equation}
			\trext{A}=\mathcal{U}_{M\to A}\circ\tr_{M^c}
		\end{equation}
	for a unitary map $\mathcal{U}_{M\to A}$. Let $\tilde{P}=\tilde{M}\otimes \tilde{M}^c$ be a copy of $P$ and let $\Gamma_{AP\tilde{P}}\coloneqq\ext{A}(\Omega_{P\tilde{P}})$ be the Choi--Jamio\l kowski (C.-J.) state of $\ext{A}$, where $\Omega_{P\tilde{P}}=\Omega_{M\tilde{M}}\otimes\Omega_{M^c\tilde{M}^c}$. Its marginal state on $A\tilde{P}$ is then
		\begin{equation}
			\trext{A}(\Omega_{P\tilde{P}})=\mathcal{U}_{M\to A}(\Omega_{M\tilde{M}})\otimes\mixed{\tilde{M}^c},
		\end{equation}
	whose marginal on $A\tilde{M}$ is pure since it is the output of a unitary map applied to a pure state. A state with a pure marginal factorises across the corresponding cut, so 
		\begin{equation}
			\Gamma_{AP\tilde{P}}=\mathcal{U}_{M\to A}(\Omega_{M\tilde{M}})\otimes\Gamma_{P\tilde{M}^c}
		\end{equation}
	with $\tr_P(\Gamma_{P\tilde{M}^c})=\mixed{\tilde{M}^c}$. Since the C.-J. isomorphism maps tensor products of maps to tensor products of states,\footnote{By \cref{rem:CJ}, $\mathcal{J}(\mathcal{M}\otimes\mathcal{N})=(\mathcal{M}\otimes\mathcal{N}\otimes\mathcal{I})(\Omega_{M\tilde{M}}\otimes\Omega_{M^c\tilde{M}^c})=\mathcal{J}(\mathcal{M})\otimes\mathcal{J}(\mathcal{N})$. Hence $\mathcal{J}(\ext{A})=\mathcal{J}(\mathcal{U}_{M\to A})\otimes\Gamma_{P\tilde{M}^c}=\mathcal{J}(\mathcal{U}_{M\to A}\otimes\mathcal{N}_{M^c\to P})$, and since $\mathcal{J}$ is injective, $\ext{A}=\mathcal{U}_{M\to A}\otimes\mathcal{N}_{M^c\to P}$.} this means that the extraction map has the form
		\begin{equation}
			\label{eq:extAfactor}
			\ext{A}=\mathcal{U}_{M\to A}\otimes\mathcal{N}_{M^c\to P},
		\end{equation}
	where $\mathcal{N}_{M^c\to P}$ is the CPTP map whose C.-J. state is $\Gamma_{P\tilde{M}^c}$.
	
	Now let $B_j\in\Delta_B$ and $X_M\otimes X_{M^c}\in\mathcal{B}(P)$. Since $A\cap B=\emptyset$, the output systems $A$ and $B_j$ of $\ext{A}$ and $\ext{B_j}$ are distinct. Using \cref{eq:extAfactor} and the fact that $\ext{B_j}$ acts on $P$ only, we get that
		\begin{equation}
			\label{eq:extABone}
			\tr_{AP}\circ\ext{B_j}\circ\ext{A}(X_M\otimes X_{M^c})=\tr(X_M)\,\trext{B_j}\big(\mathcal{N}_{M^c\to P}(X_{M^c})\big).
		\end{equation}
	On the other hand, because $\ext{A}$ is trace-preserving it holds that $\tr_{AP}\circ\ext{A}=\tr_P$, hence
		\begin{equation}
			\label{eq:extABtwo}
			\tr_{AP}\circ\ext{A}\circ\ext{B_j}(X_M\otimes X_{M^c})=\trext{B_j}(X_M\otimes X_{M^c}).
		\end{equation}
	By assumption, $\ext{A}$ and $\ext{B_j}$ commute, therefore the right hand sides of \cref{eq:extABone} and \cref{eq:extABtwo} are equal:
		\begin{equation}
			\trext{B_j}(X_M\otimes X_{M^c})=\tr(X_M)\,\trext{B_j}(\mathcal{N}_{M^c\to P}(X_{M^c})).
		\end{equation}
	By linearity it follows that 
		\begin{equation}
			\trext{B_j}=(\trext{B_j}\circ\mathcal{N}_{M^c\to P})\circ\tr_{M},
		\end{equation}
	thus $\trext{B_j}$ is independent of $M=A^\leftarrow$, and consequently $(A^\leftarrow)^c$ is a representation of $B_j$. Since this holds for all $B_j\in\Delta_B$, $(A^\leftarrow)^c$ is a representation of $B$ and $A$ and $B$ are IT-disjoint with representations $A^\leftarrow$ and $(A^\leftarrow)^c$, respectively.
\end{proof}

\begin{rem}
	\label{rem:con4IT}
	\Cref{thm:excon4} does not imply that spacelike separated regions are IT-disjoint in general. \Cref{lem:unitarydisjoint} shows that IT-disjointness follows whenever one of the two regions is admissible and has a unitary representation. By \cref{lem:fullsupport,lem:unitaryext} below, this is the case for every region that can serve as the input of a channel specification. This requirement cannot be dropped: in \cref{ex:classicalinfo}, two spacelike separated regions read out the same classical register and are therefore not IT-disjoint. \Cref{app:cond4} gives a minimal version of this example, as well as a second example in which IT-disjointness fails even though every pair of admissible subregions is IT-disjoint.
\end{rem}

\begin{lem}
	\label{lem:tensorextmaps}
	If $A,B,A\cup B\in\Delta$ with $A\cap B=\emptyset$ and $A,B$ are IT-disjoint, then there exist representations $A^\leftarrow$, $B^\leftarrow$ and CPTP maps $\mathcal{M}_{A^\leftarrow\to A}$ and $\mathcal{M}_{B^\leftarrow\to B}$ such that
	\begin{equation}
		\label{eq:tensorextmaps}
		\overline{\mathrm{ext}}_{A\cup B}=\left(\mathcal{M}_{A^\leftarrow\to A}\otimes \mathcal{M}_{B^\leftarrow\to B}\right)\circ\mathrm{tr}_{(A^\leftarrow B^\leftarrow)^c}.
	\end{equation}
\end{lem}

\begin{proof}
	We aim to apply \cref{thm:RW} to this setting. To this end, we first notice that because $A$ and $B$ are IT-disjoint, there exist representations $A^\leftarrow$, $B^\leftarrow$ such that $\mathcal{H}_P=A^\leftarrow\otimes B^\leftarrow\otimes(A^\leftarrow B^\leftarrow)^c$. We set $\mathcal{M}\coloneqq\ext{A}$, $\mathcal{N}\coloneqq\mathrm{tr}_P\circ\ext{B}$, $I\coloneqq A^\leftarrow$, $J\coloneqq B^\leftarrow (A^\leftarrow B^\leftarrow)^c=(A^\leftarrow)^c$ (notice that this implies that the system $K$ is trivial) and show that all conditions in \cref{thm:RW} are fulfilled for this choice:
	\begin{itemize}
		\item[(i)] First, we need to show that $\tr_A\circ\mathcal{N}\circ\mathcal{M}=\mathcal{N}$, where we use that since $A\cup B\in\Delta$, $\ext{A}$ and $\ext{B}$ commute:
		\begin{align}
			\tr_A\circ\mathcal{N}\circ\mathcal{M}&=\tr_A\circ\tr_P\circ\ext{B}\circ\ext{A}\\
			&=\tr_P\circ\tr_A\circ\ext{A}\circ\ext{B}\\
			&=\tr_P\circ\ext{B}\\
			&=\mathcal{N}.
		\end{align}
		\item[(ii)] $\mathcal{M}=\ext{A}$ is a CPTP map and $\tr_A\circ\ext{A}$ is unital by construction.
		\item[(iii)] Lastly, we have to show that $\tr_P\circ\ext{A}$ and $\tr_P\circ\ext{B}$ are independent of $J$ and $I$, respectively: Because $A^\leftarrow$ is a representation of $A$, we know that there exists a map $\mathcal{M}_{A^\leftarrow\to A}$ such that
		\begin{align}
			\label{eq:detMA}
			\tr_P\circ\ext{A}=\mathcal{M}_{A^\leftarrow\to A}\circ\tr_{(A^\leftarrow)^c},
		\end{align}
		hence $\tr_P\circ\ext{A}$ is independent of $J=(A^\leftarrow)^c$. Similarly, because $B^\leftarrow$ is a representation of $B$, we know that there exists a map $\mathcal{M}_{B^\leftarrow\to B}$ such that
		\begin{align}
			\tr_P\circ\ext{B}&=\mathcal{M}_{B^\leftarrow\to B}\circ\tr_{(B^\leftarrow)^c}\\
			&=\mathcal{M}_{B^\leftarrow\to B}\circ\tr_{(A^\leftarrow B^\leftarrow)^c}\circ\tr_{A^\leftarrow},\label{eq:detMB}
		\end{align}
		hence $\tr_P\circ\ext{B}$ is independent of $I=A^\leftarrow$.
	\end{itemize}
	Applying \cref{thm:RW} then yields that there exists a CPTP map $\mathcal{D}_{K\to KK}$ such that
	\begin{equation}
		\overline{\mathrm{ext}}_{A\cup B}=\mathcal{N}\circ\mathcal{M}=\left(\overline{\mathcal{M}}\otimes\overline{\mathcal{N}}\right)\circ\mathcal{D}_{K\to KK}.
	\end{equation}
	Since the system $K$ is trivial by construction, the map $\mathcal{D}_{K\to KK}$ is also trivial. The maps $\overline{\mathcal{M}}$ and $\overline{\mathcal{N}}$ are determined by the equations $\overline{\mathcal{M}}\circ\mathrm{tr}_{(A^\leftarrow)^c}=\mathrm{tr}_P\circ\ext{A}$ and $\overline{\mathcal{N}}\circ\mathrm{tr}_{A^\leftarrow}=\tr_P\circ\ext{B}$. Comparing these to \cref{eq:detMA} and \cref{eq:detMB} yields $\overline{\mathcal{M}}=\mathcal{M}_{A^\leftarrow\to A}$ and $\overline{\mathcal{N}}=\mathcal{M}_{B^\leftarrow\to B}\circ\tr_{(A^\leftarrow B^\leftarrow)^c}$. Thus,
	\begin{equation}
		\overline{\mathrm{ext}}_{A\cup B}=\left(\mathcal{M}_{A^\leftarrow\to A}\otimes\mathcal{M}_{B^\leftarrow\to B}\right)\circ\tr_{(A^\leftarrow B^\leftarrow)^c}.
	\end{equation}
	The maps $\mathcal{M}_{A^\leftarrow\to A}$ and $\mathcal{M}_{B^\leftarrow\to B}$ are trace-preserving, since $\tr\,\mathcal{M}_{A^\leftarrow\to A}(\sigma)=\tr\,\trext{A}(\sigma\otimes\tau)=1$ for all states $\sigma$ on $A^\leftarrow$ and $\tau$ on $(A^\leftarrow)^c$, and analogously for $B$.
\end{proof}

\begin{rem}
	\label{rem:tensorextmaps}
	In fact, even for any \emph{given} pair of representations $A^\leftarrow$, $B^\leftarrow$ for which $\mathcal{H}_P=A^\leftarrow\otimes B^\leftarrow\otimes\mathcal{H}_\mathrm{Rest}$ we can find maps $\mathcal{M}_{A^\leftarrow\to A}$ and $\mathcal{M}_{B^\leftarrow\to B}$ such that \cref{eq:tensorextmaps} holds (given that $A,B,A\cup B\in\Delta$). This is clear because the construction in the proof of \cref{lem:tensorextmaps} works for any such pair of representations.
\end{rem}

\begin{thm}
	\label{lem:consistency}
	Let $A,B,A\cup B\in\Delta$ and let $\rho_P$ be such that $A$ and $B$ are independent. Then $\rho_{AB}=\trext{AB}(\rho_P)=\rho_A\otimes \rho_B$. 
\end{thm}

\begin{proof}
	Since $A$ and $B$ are independent, there exist representations $A^\leftarrow$ and $B^\leftarrow$ such that $\rho_{A^\leftarrow B^\leftarrow}=\rho_{A^\leftarrow}\otimes\rho_{B^\leftarrow}$. This directly implies that $A$ and $B$ are IT-disjoint, since $\mathcal{H}_P=A^\leftarrow\otimes B^\leftarrow\otimes\mathcal{H}_\mathrm{Rest}$.
	From \cref{lem:tensorextmaps} and \cref{rem:tensorextmaps} it follows that there exist CPTP maps $\mathcal{M}_{A^\leftarrow\to A}$ and $\mathcal{M}_{B^\leftarrow\to B}$ such that
	\begin{equation}
		\overline{\mathrm{ext}}_{AB}=\left(\mathcal{M}_{A^\leftarrow\to A}\otimes \mathcal{M}_{B^\leftarrow\to B}\right)\circ\mathrm{tr}_{(A^\leftarrow B^\leftarrow)^c}.
	\end{equation}
	Putting everything together, we find that
	\begin{align}
		\rho_{AB}&=\overline{\mathrm{ext}}_{AB}(\rho_P)\\
		&=\left(\mathcal{M}_{A^\leftarrow\to A}\otimes \mathcal{M}_{B^\leftarrow\to B}\right)\circ\mathrm{tr}_{(A^\leftarrow B^\leftarrow)^c}(\rho_P)\\
		&=\left(\mathcal{M}_{A^\leftarrow\to A}\otimes \mathcal{M}_{B^\leftarrow\to B}\right)(\rho_{A^\leftarrow B^\leftarrow})\\
		&=\left(\mathcal{M}_{A^\leftarrow\to A}\otimes \mathcal{M}_{B^\leftarrow\to B}\right)(\rho_{A^\leftarrow}\otimes \rho_{B^\leftarrow})\\
		&=\mathcal{M}_{A^\leftarrow\to A}(\rho_{A^\leftarrow})\otimes \mathcal{M}_{B^\leftarrow\to B}(\rho_{B^\leftarrow})\\
		&=\rho_A\otimes\rho_B
	\end{align}
	with $\rho_A\coloneqq\mathcal{M}_{A^\leftarrow\to A}(\rho_{A^\leftarrow})$ and $\rho_B\coloneqq\mathcal{M}_{B^\leftarrow\to B}(\rho_{B^\leftarrow})$.
\end{proof}

The converse of \cref{lem:consistency} does not hold. For example, take the world model of Appendix~\ref{sec:counterex1} with the panorama state $\rho_P=\ketbra{0}{0}$ in place of $\ketbra{+}{+}$. Then the state $\rho_{ab}=\ketbra{00}{00}$ factorises, but $a$ and $b$ are not IT-disjoint and hence not independent. The converse can also fail for IT-disjoint regions. For example, every representation of a region whose extraction map reads a register in one basis only also contains coherences of that register, and independence refers to their state as well. The converse does hold if both $A$ and $B$ have unitary representations.

\subsection{Channels}

Channels are a central object in quantum information theory, in particular when describing quantum information processing protocols. The definition of channels in our framework is based on the Choi--Jamio\l kowski (C.-J.) isomorphism. Typically, we prove that a channel has a certain property or is of a certain form by showing that the corresponding C.-J. state has a specific form. Some basic definitions and results we use here are summarised in \cref{app:CJ}.

\begin{defn}[Untouched spacetime region]
	Let $A\subseteq\mathcal{T}$ be a spacetime region and $\rho_P\in\mathcal{B}(\mathcal{H}_P)$ fixed. A state $\tilde{\rho}_{PR}$ for an ancilla system $R$ is said to leave $A$ untouched if there exists a representation $A^\leftarrow$ such that
	\begin{equation}
		\tilde{\rho}_{A^\leftarrow R}=\rho_{A^\leftarrow}\otimes\tilde{\rho}_R,
	\end{equation}
	where $\rho_{A^\leftarrow}=\tr_{(A^\leftarrow)^c}\rho_P$. 
\end{defn}

\begin{defn}[Control system]
	\label{def:controlsystem}
	Let $A\in\Delta$. A state $\tilde{\rho}_{PR}$ is said to control $A$ if 
	\begin{equation}
		\overline{\mathrm{ext}}_{A}(\tilde{\rho}_{PR})=\Omega_{AR},
	\end{equation}
	where $\Omega_{AR}$ is the maximally entangled state on $A\otimes R$, where $R$ is an ancilla system that is isomorphic to $A$. 
\end{defn}

\begin{figure}[t]
	\centering
	\begin{tikzpicture}[scale=1.2]
		\begin{scope}[xshift=-1.25cm,yshift=1.75cm,scale=0.85]
			\begin{knot}
				\strand [thick, myorange, fill=myorange!10, looseness=1]
				(-0.8,-0.1) 
				to [out=left,in=right] (-1.2,-0.5)
				to [out=left,in=up] (-1.4,-0.8)
				to [out=down, in=left] (-0.6,-0.7)
				to [out=right, in=down] (-0.1,-0.3)
				to [out=up, in=right] (-0.8,-0.1);
			\end{knot}
			\node[color=myorange] at (-0.65,-0.4) {\small $F$};
		\end{scope}
		\draw[->,>=stealth,thick] (-4.75,0.5) to node[below] {\small space} (-0.6,0.5);
		\draw[->,>=stealth,thick] (-4.75,0.5) to node[above,rotate=90] {\small time} (-4.75,4.5);	
		\node (A) at (-2.75,2) {$\bullet$};
		\node at (A)[below] {\small $A$};
		\node (B) at (-2.75,4) {$\bullet$};
		\node at (B)[above] {\small $B$};
		\draw[->,>=stealth,thick,myblue] (A) to node[above,rotate=90] {\small $\mathfrak{C}_{A\to B|F}$} (B);
	\end{tikzpicture}
	\hspace{20pt}
	\begin{tikzpicture}[scale=1.2]
		\draw[fill=myorange!10,draw=none] (-4.25,0.5) -- (-0.75,0.5) -- (-0.75,4) -- (-2.75,2) -- (-4.75,4) -- (-4.75,0.5) -- cycle;
		\node[myorange] at (-1.5,1.75) {\small $\left(A^+\right)^c$};
		\draw [thick,gray] (-2.75,2) -- (-0.75,4);
		\draw [thick,gray] (-2.75,2) -- (-4.75,4);
		\draw[->,>=stealth,thick] (-4.75,0.5) to node[below] {\small space} (-0.6,0.5);
		\draw[->,>=stealth,thick] (-4.75,0.5) to node[above,rotate=90] {\small time} (-4.75,4.5);	
		\node (A) at (-2.75,2) {$\bullet$};
		\node at (A)[below] {\small $A$};
		\node (B) at (-2.75,4) {$\bullet$};
		\node at (B)[above] {\small $B$};
		\draw[->,>=stealth,thick,myblue] (A) to node[above,rotate=90] {\small $\mathfrak{C}_{A\to B|F}$} (B);
	\end{tikzpicture}
	\caption{\label{fig:channelspec}\textbf{Channel specifications.} Left: A channel from a spacetime point $A$ to a spacetime point $B$ that leaves the spacetime region $F$ untouched. Here, $F\subseteq\mathcal{T}$ can be an arbitrary region. Right: The special case where the spacetime region $F$ that is left untouched is the complement of the future causal cone of $A$, $\left(A^+\right)^c$.}
\end{figure}
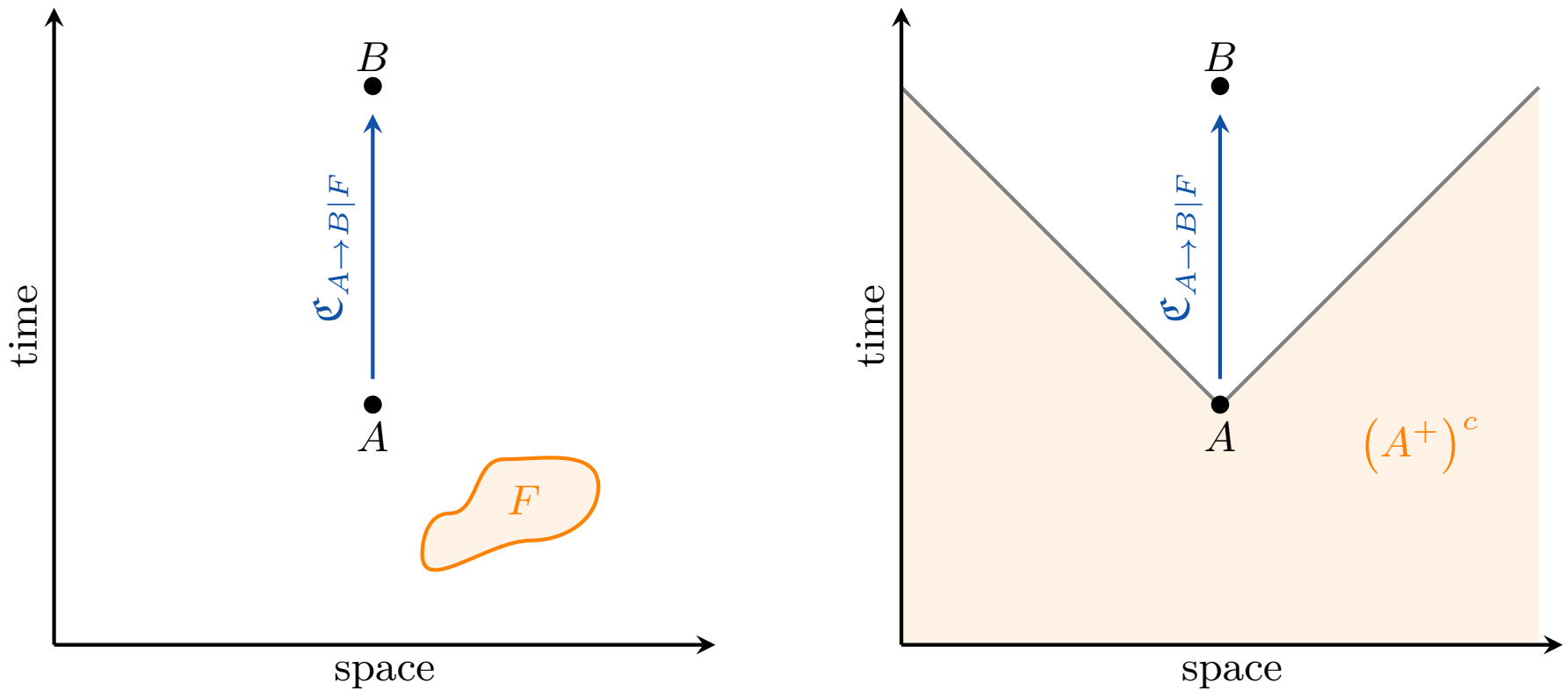

\begin{defn}[Channel specification]
	\label{def:channelspecI}
	Let $A,B\in\Delta$ and $F\subseteq\mathcal{T}$. 
	The channel specification from $A$ to $B$ with untouched $F$ is defined as the set of CPTP maps 
	\begin{align}
		\begin{split}
			\label{eq:channelspecI}
			\mathfrak{C}_{A\to B|F}\coloneqq\big\{\mathcal{J}^{-1}\big(&\overline{\mathrm{ext}}_B(\tilde{\rho}_{PR})\big)(\,\cdot\,):\ \tilde{\rho}_{PR}\text{ leaves $F$ untouched and controls $A$, and}\\ &\tilde{\rho}_{(AB)^\leftarrow}\text{ has }
			\text{full rank for some representation $(AB)^\leftarrow$ of $A\cup B$}\big\},
		\end{split}
	\end{align}
	where $\mathcal{J}^{-1}(\rho)(\,\cdot\,)$ denotes the map that corresponds to the state $\rho$ under the inverse of the C.-J. isomorphism $\mathcal{J}$. This construction is illustrated in \cref{fig:channelspec}.
\end{defn}

The full-rank condition ensures that the state $\tilde{\rho}_{PR}$ probes the extraction maps of $A$ and $B$ on all inputs they depend on. It imposes no restriction on systems that are irrelevant for both $A$ and $B$. In particular, an untouched region may be in a pure state, as long as $A\cup B$ has a representation contained in $(F^\leftarrow)^c$. The following lemma shows that every map in a channel specification can also be obtained from a state that has full support on all of $P$, although this state does not necessarily leave $F$ untouched.

\begin{lem}
	\label{lem:fullsupport}
	Let $\mathcal{M}_{A\to B}\in\mathfrak{C}_{A\to B|F}$. Then there exists a state $\tilde{\rho}'_{PR}$ that controls $A$, has full support on $P$, and satisfies $\mathcal{M}_{A\to B}=\mathcal{J}^{-1}\big(\trext{B}(\tilde{\rho}'_{PR})\big)$. In particular, $\mathfrak{C}_{A\to B|F}\subseteq\mathfrak{C}_{A\to B|\emptyset}$.
\end{lem}

\begin{proof}
	Let $\tilde{\rho}_{PR}$ be a state as in \cref{def:channelspecI} that yields $\mathcal{M}_{A\to B}$, and let $K$ be a representation of $A\cup B$ such that $\tilde{\rho}_K$ has full rank. Set $\tilde{\rho}'_{PR}\coloneqq\tilde{\rho}_{KR}\otimes\mixed{K^c}$, whose marginal on $P$ has full support. By \cref{lem:repshrink}, $K$ is a representation of both $A$ and $B$, so $\trext{A}$ and $\trext{B}$ are independent of $K^c$. Since $\tilde{\rho}'_{KR}=\tilde{\rho}_{KR}$, it follows that $\trext{A}(\tilde{\rho}'_{PR})=\trext{A}(\tilde{\rho}_{PR})=\Omega_{AR}$ and $\trext{B}(\tilde{\rho}'_{PR})=\trext{B}(\tilde{\rho}_{PR})$. The last claim follows because $P$ is a representation of $A\cup B$ and every state leaves the empty region untouched.
\end{proof}

\begin{rem}
	If the conditions on the state $\tilde{\rho}_{PR}$ in \cref{eq:channelspecI} contradict each other, the set $\mathfrak{C}_{A\to B|F}$ is empty. This is the case, for example, if the untouched region $F$ overlaps with the input system $A$, since this acts as the control system: if $t\in F\cap A$, then $\{t\}\in\Delta$ by \cref{con:3}, and by \cref{con:1}, $\trext{t}=\tr_{A\setminus t}\circ\trext{A}$, so control of $A$ gives $\trext{t}(\tilde{\rho}_{PR})=\Omega_{tR_t}\otimes\mixed{R_{A\setminus t}}$, which is correlated with $R$. On the other hand, the condition ``$F$ untouched'' together with the independence of $\trext{t}$ from $(F^\leftarrow)^c$ forces $\trext{t}(\tilde{\rho}_{PR})=\mathcal{M}_{F^\leftarrow\to t}(\rho_{F^\leftarrow})\otimes\tilde{\rho}_R$ to be a product with $R$, yielding a contradiction unless $t$ carries a trivial system. An overlap of $F$ with the output system $B$, by contrast, does not necessarily lead to contradictions: For example, if the output of the channel does not (or only partially) depend on the input, $B$ (or part of it) can be untouched. 
	
	The set is also empty if there is a subsystem $S$ of $P$ that is contained in every representation of $F$ and in every representation of $A\cup B$, and for which $\rho_S$ does not have full rank: ``$F$ untouched'' then implies $\tilde{\rho}_S=\rho_S$, whereas $\tilde{\rho}_S$ would have to have full rank as a marginal of $\tilde{\rho}_{(AB)^\leftarrow}$. This can happen, for example, if the channel uses an ancilla that is located in $F$ and has been prepared in a pure state. To treat this kind of channel, the ancilla can be included as part of the input of the channel, as we do for the target qubit of the CNOT gate in \cref{sec:randomness}. In contrast, systems in $F$ that are irrelevant for $A$ and $B$ may be in an arbitrary state.
\end{rem}

\begin{rem}
	\label{rem:QITchannel}
	A typical example of a channel specification is a quantum channel in the conventional QIT framework. Here, one assumes that an arbitrary input can be provided without affecting anything else in the world, except for the region influenced by the channel, i.e., its future causal cone. In the language of \cref{def:channelspecI}, a channel has an additional variable, the \emph{untouched region $F$}. A channel in the conventional QIT framework then corresponds to choosing $F$ as the complement of the future causal cone of $A$, namely, $F=\left(A^+\right)^c$ (see the right-hand side of \cref{fig:channelspec}). This presupposes that all other systems on which the output depends, such as sources of noise, are located in $F$, so that their state is the one given by the panorama state $\rho_P$ (cf.\ \cref{fig:untouchedregion}). With this choice, nothing is signalled out of the future causal cone: for every admissible region $B\subseteq F$, each map in $\mathfrak{C}_{A\to B|F}$ is constant with output $\trext{B}(\rho_P)$, because $F$ is left untouched.

	Describing such channels within a framework that explicitly incorporates spacetime structure, such as the one developed in this work, therefore highlights the somewhat artificial nature of these assumptions. In practice, one cannot alter the input to a quantum channel without simultaneously affecting other regions in its past causal cone, since the input state is itself determined by its past world line. This issue becomes particularly relevant when composing channels, as the assumptions associated with the individual channels may be incompatible. 
	One must therefore carefully determine which assumptions are actually required for the resulting composite channel, an aspect that is suppressed by the abstract nature of the conventional QIT framework.
	
	In our framework, this incompatibility takes a precise form: if $F$ contains an admissible region from which $A$ is obtained by a unitary channel, then $\mathfrak{C}_{A\to B|F}$ is empty for every $B$ (unless $A$ is trivial), because $A$ cannot be controlled while this region remains untouched (see \cref{cor:unitaryspec}). For $F=(A^+)^c$, this applies, for instance, to the second of two identity channels that are applied in sequence.
\end{rem}

\begin{rem}
	\label{rem:puris}
	In the following proofs, we often choose a purifying system $R$ for a state $\rho_A$ of a given system $A$. Unless stated otherwise, the purifying system is always assumed to be minimal, meaning that its dimension equals the rank of the purified state: $\dim R=\mathrm{rank}\,\rho_A$. In particular, $R\cong A$ whenever $\rho_A$ has full support.
\end{rem}

The first property of channel specifications to verify is that they respect the causal structure~\cite{Beckman2001,Eggeling2002}: a channel cannot carry information from a region to a disjoint one whose extraction map commutes with it.

\begin{thm}
	\label{thm:nosignalling}
	Let $A,B,C\in\Delta$ be admissible regions with $A\cap B=\emptyset$, $B\cap C=\emptyset$, and $A\cup B\in\Delta$, and suppose that $\ext{B}$ and $\ext{C}$ commute, as is the case by \cref{thm:excon4} whenever $B$ and $C$ are spacelike separated. Then any channel specification $\mathfrak{C}_{AB\to C|F}$ is independent of $B$, i.e., for all $\mathcal{M}_{AB\to C}\in\mathfrak{C}_{AB\to C|F}$, there exists a CPTP map $\mathcal{M}'_{A\to C}$ such that
	\begin{equation}
		\mathcal{M}_{AB\to C}=\mathcal{M}'_{A\to C}\circ\mathrm{tr}_B.
	\end{equation}
\end{thm}

\begin{proof}
	First, note that the statement is trivial whenever $\mathfrak{C}_{AB\to C|F}=\emptyset$. Hence, in the following we assume that $\mathfrak{C}_{AB\to C|F}\neq\emptyset$. 
	
	From the definition of $\mathfrak{C}_{AB\to C|F}$, we know that a map $\mathcal{M}_{AB\to C}\in\mathfrak{C}_{AB\to C|F}$ is given by
	\begin{equation}
		\mathcal{M}_{AB\to C}=\mathcal{J}^{-1}(\overline{\mathrm{ext}}_C(\tilde{\rho}_{PR})),
	\end{equation}
	where $R$ is a system isomorphic to $AB$, and $\tilde{\rho}_{PR}$ is a state that controls $AB$ (the other conditions in \cref{def:channelspecI} will not be needed in this proof), i.e.,
	\begin{equation}
		\overline{\mathrm{ext}}_{AB}(\tilde{\rho}_{PR})=\Omega_{ABR},
	\end{equation}
	where $\Omega_{ABR}$ is the maximally entangled state between $AB$ and $R$. Since $\Omega_{ABR}$ and $\Omega_{A\tilde{A}}\otimes\Omega_{B\tilde{B}}$, with $\tilde{A}\cong A$ and $\tilde{B}\cong B$, are purifications of the same state $\mixed{A}\otimes\mixed{B}$, and are therefore related by a unitary between the purifying systems, we can factorise $R$ as $\tilde{A}\otimes\tilde{B}$ such that
	\begin{equation}
		\Omega_{ABR}=\Omega_{A\tilde{A}}\otimes\Omega_{B\tilde{B}}.
	\end{equation}

	Since $B\subseteq A\cup B\in\Delta$, \cref{rem:subregionfactor} gives $\trext{B}=\tr_A\circ\trext{AB}$, and hence
	\begin{equation}
		\label{eq:controlB}
		\trext{B}(\tilde{\rho}_{P\tilde{A}\tilde{B}})=\tr_A\big(\Omega_{A\tilde{A}}\otimes\Omega_{B\tilde{B}}\big)=\mixed{\tilde{A}}\otimes\Omega_{B\tilde{B}}.
	\end{equation}
	Furthermore, $\ext{B}$ and $\ext{C}$ commute by assumption, and their output systems $B$ and $C$ are distinct because $B\cap C=\emptyset$. Consider the state
	\begin{equation}
		\omega_{BCP\tilde{A}\tilde{B}}\coloneqq\ext{C}\circ\ext{B}(\tilde{\rho}_{P\tilde{A}\tilde{B}})=\ext{B}\circ\ext{C}(\tilde{\rho}_{P\tilde{A}\tilde{B}}).
	\end{equation}
	Since $\tr_C\circ\ext{C}$ and $\tr_B\circ\ext{B}$ are trace-preserving maps on $P$, we have $\tr_{CP}\circ\ext{C}\circ\ext{B}=\tr_P\circ\ext{B}=\trext{B}$ and, likewise, $\tr_{BP}\circ\ext{B}\circ\ext{C}=\trext{C}$. Applying these identities to the two expressions for $\omega$ and using \cref{eq:controlB} yields
	\begin{equation}
		\omega_{B\tilde{A}\tilde{B}}=\mixed{\tilde{A}}\otimes\Omega_{B\tilde{B}}
		\qquad\text{and}\qquad
		\omega_{C\tilde{A}\tilde{B}}=\trext{C}(\tilde{\rho}_{P\tilde{A}\tilde{B}})=\tau_{C\tilde{A}\tilde{B}},
	\end{equation}
	where $\tau_{C\tilde{A}\tilde{B}}$ denotes the C.-J. state of $\mathcal{M}_{AB\to C}$. The marginal $\omega_{B\tilde{B}}=\Omega_{B\tilde{B}}$ is pure, so $\omega_{BCP\tilde{A}\tilde{B}}=\Omega_{B\tilde{B}}\otimes\omega_{CP\tilde{A}}$, and therefore
	\begin{equation}
		\label{eq:CJproduct}
		\tau_{C\tilde{A}\tilde{B}}=\omega_{C\tilde{A}}\otimes\mixed{\tilde{B}}.
	\end{equation}
	According to \cref{lem:CJtensorform}, a C.-J. state of the form \cref{eq:CJproduct} corresponds to a map of the form
	\begin{equation}
		\mathcal{M}_{AB\to C}=\mathcal{M}'_{A\to C}\circ\tr_B,
	\end{equation}
	  where $\mathcal{M}'_{A\to C}$ is the map whose C.-J. state is $\omega_{C\tilde{A}}$. It is CPTP, since $\omega_{C\tilde{A}}\ge0$ and $\omega_{\tilde{A}}=\tilde{\rho}_{\tilde{A}}=\mixed{\tilde{A}}$.
\end{proof}

\begin{lem}
	\label{lem:unitaryext}
	If $\tilde{\rho}_{PR}$ controls $A\in\Delta$ and has full support on $P$, then there exists a minimal representation $\minrep{A}$ of $A$ that is unitary, i.e., there exists a unitary map $\mathcal{U}_{\minrep{A}\to A}$ such that 
	\begin{equation}
		\overline{\mathrm{ext}}_{A}=\mathcal{U}_{\minrep{A}\to A}\circ\tr_{(\minrep{A})^c}.
	\end{equation}
\end{lem}

\begin{proof}
	The proof of this statement consists of two parts: First, we construct a representation $\minrep{A}$ of $A$, i.e., we show that there exists a CPTP map $\mathcal{U}_{\minrep{A}\to A}$ such that $\overline{\mathrm{ext}}_{A}=\mathcal{U}_{\minrep{A}\to A}\circ\tr_{(\minrep{A})^c}$. Here, we also show that this map is unitary. Second, we show that $\minrep{A}$ is a minimal representation.
	\vspace{10pt}
	
	\textbf{Part I.} First, we construct a representation $\minrep{A}$ of $A$. Recall that since $\tilde{\rho}_{PR}$ controls $A$, it holds that
	\begin{equation}
		\label{eq:controlA}
		\trext{A}(\tilde{\rho}_{PR})=\Omega_{AR}.
	\end{equation}
	Using the data-processing inequality, it follows that
	\begin{equation}
		H(R|P)_{\tilde{\rho}}\le H(R|A)_{\trext{A}(\tilde{\rho})}=H(R|A)_\Omega=-\log\dim R.
	\end{equation}
	Furthermore, from basic properties of the von Neumann entropy we get that
	\begin{equation}
		\label{eq:RPlowerbound}
		H(R|P)_{\tilde{\rho}}\ge -H(R)_{\tilde{\rho}}=-H(R)_\Omega=-\log\dim R.
	\end{equation}
	Thus, 
	\begin{equation}
		\label{eq:entRP}
		H(R|P)_{\tilde{\rho}}=-\log\dim R.
	\end{equation}
	
	Let now $\tilde{\rho}_{PRE}$ be a purification of $\tilde{\rho}_{PR}$. With the result in \cref{eq:entRP} we find that
	\begin{align}
		\label{eq:mutinfoRE0}
		I(R:E)_{\tilde{\rho}}=H(R)_{\tilde{\rho}}-H(R|E)_{\tilde{\rho}}
		=H(R)_{\tilde{\rho}}+H(R|P)_{\tilde{\rho}}
		=0,
	\end{align}
	and hence
	\begin{equation}
		\tilde{\rho}_{RE}=\tilde{\rho}_R\otimes\tilde{\rho}_E.
	\end{equation}
	
	This state can be purified to a state
	\begin{equation}
		\label{eq:pureRE}
		\tilde{\rho}'_{\bar{A}\bar{E}RE}=\Omega_{\bar{A}R}\otimes\tilde{\rho}'_{\bar{E}E}
	\end{equation}
	with $\bar{A}\cong R$ and $\bar{E}$ a minimal purifying system of $\tilde{\rho}_E$, i.e., $\dim\bar{E}=\mathrm{rank}\,\tilde{\rho}_E$ (if $E$ is itself chosen as a minimal purifying system of $\tilde{\rho}_{PR}$, as in \cref{rem:puris}, then $\bar{E}\cong E$).
	The marginal $\tilde{\rho}'_{\bar{A}\bar{E}}=\mixed{\bar{A}}\otimes\tilde{\rho}'_{\bar{E}}$ has full rank, so $\bar{A}\bar{E}$ is a minimal purifying system of $\tilde{\rho}_{RE}$. Since $\tilde{\rho}_{PRE}$ is another purification of the same state $\tilde{\rho}_{RE}$, there exists an isometry $\mathcal{V}_{\bar{A}\bar{E}\to P}$ such that
	\begin{equation}
		\tilde{\rho}_{PRE}=\mathcal{V}_{\bar{A}\bar{E}\to P}(\tilde{\rho}'_{\bar{A}\bar{E}RE}).
	\end{equation}
	We now use that $\tilde{\rho}_P$ has full support. Comparing dimensions,
	\begin{equation}
		\label{eq:dimVunitary}
		\dim(\bar{A}\bar{E})=\dim R\cdot\mathrm{rank}\,\tilde{\rho}_E=\mathrm{rank}(\tilde{\rho}_R\otimes\tilde{\rho}_E)=\mathrm{rank}\,\tilde{\rho}_{RE}=\mathrm{rank}\,\tilde{\rho}_P=\dim P,
	\end{equation}
	where we used $\tilde{\rho}_R=\mixed{R}$, that $\tilde{\rho}_{RE}$ and $\tilde{\rho}_P$ are marginals of the same pure state $\tilde{\rho}_{PRE}$, and, in the last step, full support. Hence, $\mathcal{V}_{\bar{A}\bar{E}\to P}$ is a unitary. 
	
	We now define the subsystems $\minrep{A}$ and $(\minrep{A})^c$ of $P$ as the images of $\bar{A}$ and $\bar{E}$ under this unitary, i.e., we transport the tensor product structure of $\bar{A}\otimes \bar{E}$ to $P$ via $\mathcal{V}_{\bar{A}\bar{E}\to P}$. With respect to the resulting factorisation $\mathcal{H}_P=\minrep{A}\otimes(\minrep{A})^c$, the unitary decomposes by construction as
	\begin{equation}
		\mathcal{V}_{\bar{A}\bar{E}\to\minrep{A}(\minrep{A})^c}=\mathcal{V}_{\bar{A}\to\minrep{A}}\otimes\mathcal{V}_{\bar{E}\to(\minrep{A})^c},
	\end{equation}
	where $\mathcal{V}_{\bar{A}\to\minrep{A}}$ and $\mathcal{V}_{\bar{E}\to(\minrep{A})^c}$ are unitaries. In particular, $\bar{A}$ is isomorphic to $\minrep{A}$. Inserting \cref{eq:pureRE} then yields 
	\begin{align}
		\tilde{\rho}_{PRE}&=\tilde{\rho}_{\minrep{A}(\minrep{A})^cRE}\\
		&=\left(\mathcal{V}_{\bar{A}\to\minrep{A}}\otimes\mathcal{V}_{\bar{E}\to(\minrep{A})^c}\right)(\Omega_{\bar{A}R}\otimes\tilde{\rho}'_{\bar{E}E})\\
		&=\Omega_{\minrep{A}R}\otimes\tilde{\rho}_{(\minrep{A})^cE}.\label{eq:pureminimal}
	\end{align}
	Tracing out $E$ and using \cref{eq:controlA}, it directly follows that 
	\begin{equation}
		\trext{A}(\tilde{\rho}_{PR})=\trext{A}(\Omega_{\minrep{A}R}\otimes\tilde{\rho}_{(\minrep{A})^c})=\Omega_{AR}.
	\end{equation}
	Since $\tilde{\rho}_{(\minrep{A})^c}$ is a marginal of $\tilde{\rho}_P$, which has full support, it has full support on $(\minrep{A})^c$. Thus, according to \cref{lem:cat} (applied with $S=(\minrep{A})^c$ and $\sigma_S=\tilde{\rho}_{(\minrep{A})^c}$), there exists a unitary map $\mathcal{U}_{\minrep{A}\to A}$ such that
	\begin{equation}
		\trext{A}=\mathcal{U}_{\minrep{A}\to A}\circ\tr_{(\minrep{A})^c},
	\end{equation}
	hence $\overline{\mathrm{ext}}_A$ is independent of $(\minrep{A})^c$. For an arbitrary
	$D\in\Delta$ with $D\subseteq A$, \cref{rem:subregionfactor} gives $\trext{D}=\tr_{A\setminus D}\circ\trext{A}$, so that
	\begin{equation}
		\trext{D}=\left(\tr_{A\setminus D}\circ\mathcal{U}_{\minrep{A}\to A}\right)
		\circ\tr_{(\minrep{A})^c}
	\end{equation}
	is independent of $(\minrep{A})^c$ as well. Hence $\minrep{A}$ is a representation of $A$, and by construction it is a unitary representation in the sense of \cref{def:unitaryrep}. 
	\vspace{10pt}

	\textbf{Part II.} Next, we need to show that $\minrep{A}$ is a \emph{minimal} representation of $A$. Consider any representation $A^\leftarrow$ of $A$.
	Since $A^\leftarrow$ is a representation of $A$ and $A\in\Delta$, \cref{def:rep} applied with $D=A$ yields a CP map $\mathcal{M}_{A^\leftarrow\to A}$ with	$\trext{A}=\mathcal{M}_{A^\leftarrow\to A}\circ\tr_{(A^\leftarrow)^c}$. Data processing on the conditioning system therefore gives
		\begin{equation}
			H(R|A^\leftarrow)_{\tilde{\rho}}\le H(R|A)_\Omega=-\log\dim R,
		\end{equation}
	and since the lower bound \cref{eq:RPlowerbound} holds analogously with $A^\leftarrow$ in place of $P$, i.e., $H(R|A^\leftarrow)_{\tilde{\rho}}\ge-H(R)_{\tilde{\rho}}=-\log\dim R$, we obtain
		\begin{equation}
			H(R|A^\leftarrow)_{\tilde{\rho}}=-\log\dim R.
		\end{equation}
	By duality on the purification $\tilde{\rho}_{PRE}=\tilde{\rho}_{A^\leftarrow(A^\leftarrow)^cRE}$, we get
		\begin{equation}
			H(R|(A^\leftarrow)^cE)_{\tilde{\rho}}=-H(R|A^\leftarrow)_{\tilde{\rho}}=H(R)_{\tilde{\rho}},
		\end{equation}
	hence $I(R:(A^\leftarrow)^cE)_{\tilde{\rho}}=0$ and therefore $\tilde{\rho}_{(A^\leftarrow)^c RE}=\tilde{\rho}_{R}\otimes\tilde{\rho}_{(A^\leftarrow)^cE}$.
	
	Let now $\tilde{\rho}''_{(A^\leftarrow)^cEG}$ be a purification of $\tilde{\rho}_{(A^\leftarrow)^cE}$, where $G$ is chosen such that it minimally purifies $\tilde{\rho}_{(A^\leftarrow)^cE}$. Then the state
	\begin{equation}
		\label{eq:anotherpurification}
		\tilde{\rho}''_{\bar{A}R(A^\leftarrow)^cEG}\coloneqq \Omega_{\bar{A}R}\otimes\tilde{\rho}''_{(A^\leftarrow)^cEG}
	\end{equation}
	is a purification of $\tilde{\rho}_{R(A^\leftarrow)^c E}$, as is $\tilde{\rho}_{RA^\leftarrow(A^\leftarrow)^cE}$. Hence, there exists an isometry $\mathcal{W}_{\bar{A}G\to A^\leftarrow}$ such that
	\begin{equation}
		\mathcal{W}_{\bar{A}G\to A^\leftarrow}(\tilde{\rho}''_{\bar{A}R(A^\leftarrow)^cEG})=\tilde{\rho}_{RA^\leftarrow(A^\leftarrow)^cE}=\tilde{\rho}_{RPE}.
	\end{equation}
	Inserting \cref{eq:pureminimal} and \cref{eq:anotherpurification} into this expression we get
	\begin{equation}
		\mathcal{W}_{\bar{A}G\to A^\leftarrow}(\Omega_{\bar{A}R}\otimes\tilde{\rho}''_{(A^\leftarrow)^cEG})=\Omega_{\minrep{A}R}\otimes\tilde{\rho}_{(\minrep{A})^cE}.
	\end{equation}
	The isometry $\mathcal{W}_{\bar{A}G\to A^\leftarrow}$ is in fact a unitary. To see this, we again use that $\tilde{\rho}_P$ has full support, so that its marginal $\tilde{\rho}_{A^\leftarrow}$ has full support as well. Because $A^\leftarrow$ purifies $\tilde{\rho}_{R(A^\leftarrow)^cE}$ and $\bar{A}G$ is a minimal purifying system of the same state,
	\begin{equation}
		\dim A^\leftarrow=\mathrm{rank}\,\tilde{\rho}_{A^\leftarrow}=\mathrm{rank}\,\tilde{\rho}_{R(A^\leftarrow)^cE}=\dim R\cdot\mathrm{rank}\,\tilde{\rho}_{(A^\leftarrow)^cE}=\dim(\bar{A}G),
	\end{equation}
	where the third equality uses $\tilde{\rho}_{R(A^\leftarrow)^cE}=\mixed{R}\otimes\tilde{\rho}_{(A^\leftarrow)^cE}$. In particular, $\mathcal{W}$ maps $\bar{A}\otimes G$ onto $A^\leftarrow$.
	
	Since $\mathcal{W}_{\bar{A}G\to A^\leftarrow}$ is a unitary, we may, exactly as in Part~I, transport the tensor product structure of $\bar{A}\otimes G$ to $A^\leftarrow$: we define $\bar{A}'$ and $A^\leftarrow_{\mathrm{Rest}}$ as the images of $\bar{A}$ and $G$ under $\mathcal{W}$, so that $A^\leftarrow=\bar{A}'\otimes A^\leftarrow_{\mathrm{Rest}}$ and $\mathcal{H}_P=\bar{A}'\otimes A^\leftarrow_{\mathrm{Rest}}\otimes(A^\leftarrow)^c$, with $\bar{A}'\cong\bar{A}\cong R$. The previous display then reads
	\begin{equation}
		\label{eq:pureminimal2}
		\tilde{\rho}_{PRE}=\Omega_{\bar{A}'R}\otimes\tilde{\rho}''_{A^\leftarrow_{\mathrm{Rest}}(A^\leftarrow)^cE},
	\end{equation}
	whereas \cref{eq:pureminimal} states that $\tilde{\rho}_{PRE}=\Omega_{\minrep{A}R}\otimes\tilde{\rho}_{(\minrep{A})^cE}$. It remains to show that $\bar{A}'$ and $\minrep{A}$ are the same subsystem of $P$, i.e., that the operators acting on $\bar{A}'$ alone are precisely the operators acting on $\minrep{A}$ alone (see \cref{rem:subsystem}). 
	
	Let $\ket{\psi}_{PRE}$ be the state vector of the pure state $\tilde{\rho}_{PRE}$. Recall that for a maximally entangled state $\ket{\Omega}_{XR}=\frac{1}{\sqrt{\dim R}}\sum_i\ket{i}_X\ket{i}_R$ and any $Y\in\mathcal{B}(R)$,
	\begin{equation}
		(\mathrm{id}_X\otimes Y)\ket{\Omega}_{XR}=(Y^{\mathsf{T}}\otimes\mathrm{id}_R)\ket{\Omega}_{XR},
	\end{equation}
	where $Y^{\mathsf{T}}\in\mathcal{B}(X)$ denotes the transpose of $Y$ with respect to the bases $\{\ket{i}_R\}$ and $\{\ket{i}_X\}$. Applying this to \cref{eq:pureminimal} and to \cref{eq:pureminimal2} (in both cases the remaining factor of the pure state is untouched), we obtain, for all $Y\in\mathcal{B}(R)$,
	\begin{equation}
		\label{eq:mirror}
		\big(Y^{\mathsf{T}}\otimes\mathrm{id}_{(\minrep{A})^c}\big)\ket{\psi}_{PRE}=Y\ket{\psi}_{PRE}=\big(Y^{\mathsf{T}'}\otimes\mathrm{id}_{A^\leftarrow_{\mathrm{Rest}}(A^\leftarrow)^c}\big)\ket{\psi}_{PRE},
	\end{equation}
	where $Y^{\mathsf{T}}\in\mathcal{B}(\minrep{A})$ and $Y^{\mathsf{T}'}\in\mathcal{B}(\bar{A}')$ are the transposes with respect to the Schmidt bases of $\Omega_{\minrep{A}R}$ and $\Omega_{\bar{A}'R}$, respectively. We now use once more that $\tilde{\rho}_P$ has full support: if $Z\in\mathcal{B}(P)$ satisfies $Z\ket{\psi}_{PRE}=0$, then $Z\tilde{\rho}_PZ^*=\tr_{RE}\big(Z\ketbra{\psi}{\psi}_{PRE}Z^*\big)=0$, hence $Z\tilde{\rho}_P^{1/2}=0$ and thus $Z=0$. Applied to the difference of the two outer expressions in \cref{eq:mirror}, this yields the operator identity
	\begin{equation}
		Y^{\mathsf{T}}\otimes\mathrm{id}_{(\minrep{A})^c}=Y^{\mathsf{T}'}\otimes\mathrm{id}_{A^\leftarrow_{\mathrm{Rest}}(A^\leftarrow)^c}\qquad\text{for all }Y\in\mathcal{B}(R).
	\end{equation}
	As $Y$ ranges over $\mathcal{B}(R)$, $Y^{\mathsf{T}}$ ranges over all of $\mathcal{B}(\minrep{A})$ and $Y^{\mathsf{T}'}$ over all of $\mathcal{B}(\bar{A}')$. Hence,
	\begin{equation}
		\mathcal{B}(\minrep{A})\otimes\mathrm{id}_{(\minrep{A})^c}=\mathcal{B}(\bar{A}')\otimes\mathrm{id}_{A^\leftarrow_{\mathrm{Rest}}(A^\leftarrow)^c},
	\end{equation}
	i.e., $\bar{A}'=\minrep{A}$ as subsystems of $P$, and therefore $A^\leftarrow=\minrep{A}\otimes A^\leftarrow_{\mathrm{Rest}}$. Since this holds for any representation $A^\leftarrow$ of $A$, $\minrep{A}$ is a minimal representation.
\end{proof}

\begin{rem}
	\Cref{lem:unitaryext} shows that a state controlling $A$ with full support exists only if $A$ admits a unitary representation. By \cref{lem:fullsupport}, every region $A$ that is the input of a non-empty channel specification therefore admits a unitary representation. Consider, for example, an extraction map $\ext{A}$ modelled as a dephasing channel on some register,
	\begin{equation}
		\mathcal{D}(\rho)=\sum_i\bra{i}\rho\ket{i}\ket{i}\!\bra{i}.
	\end{equation}
	In this case, no state controls $A$, since $\Omega_{AR}$ has off-diagonal coherence in the basis $\{\ket{i}\}$ that $\mathcal{D}$ destroys for every input. Consequently, $\mathfrak{C}_{A\to B|F}$ is empty for any such $A$.
	
	This restriction is inherent to the control condition of \cref{def:controlsystem}, combined with the full-rank condition of \cref{def:channelspecI}. The control condition singles out the specific state $\Omega_{AR}$ because it is the one from which the full map on $A$ can be recovered. Producing $\Omega_{AR}$ from a state with full support requires $\ext{A}$ to preserve, rather than discard, the information about $A$, which is exactly the unitarity established in \cref{lem:unitaryext}. This exposes an assumption that is usually left implicit in conventional QIT: calling a region an ``input'' to a channel assumes that it can be prepared in an arbitrary, and in particular coherent, state, which is only meaningful if nothing has already decohered it. A region for which $\ext{A}$ is not unitary is not, in this sense, available as a channel input in the first place. Modelling it as one requires assigning it a dedicated subsystem on which extraction acts coherently (as in \cref{ex:classicalinfo} on classical information), rather than including the loss of information in $\ext{A}$ itself (note that no analogous requirement is placed on $\ext{B}$ in \cref{def:channelspecI}, so the restriction is specific to the role of input). 
\end{rem}

\begin{lem}
	\label{lem:fact2}
	Let $A,B\in \Delta$ be admissible regions and let $F\subseteq\mathcal{T}$ be an untouched region such that the channel specification from $A$ to $B$ contains a unitary map, i.e., $\mathcal{U}_{A\to B}\in\mathfrak{C}_{A\to B|F}$. Then any representation $A^\leftarrow$ of $A$ is also a representation of $B$.
\end{lem}

\begin{proof}
	Since $\mathcal{U}_{A\to B}\in\mathfrak{C}_{A\to B|F}$ by assumption, \cref{lem:fullsupport} implies that there exists a state $\tilde{\rho}_{PR}$, with $R$ isomorphic to $A$, that has full support on $P$, controls $A$, i.e., $\overline{\mathrm{ext}}_A(\tilde{\rho}_{PR})=\Omega_{AR}$, and satisfies $\mathcal{J}^{-1}\big(\overline{\mathrm{ext}}_B(\tilde{\rho}_{PR})\big)=\mathcal{U}_{A\to B}$. We fix such a state (it does not necessarily leave $F$ untouched, but this is not needed in this proof). All manipulations below refer to this one state; in particular, the channel specification may contain further maps besides $\mathcal{U}_{A\to B}$, but these play no role. Applying the isomorphism $\mathcal{J}$ yields 
	\begin{equation}
		\label{eq:unitarycondition1}
		\overline{\mathrm{ext}}_B(\tilde{\rho}_{PR})=\mathcal{J}(\mathcal{U}_{A\to B})=\mathcal{U}_{A\to B}(\Omega_{AR}).
	\end{equation}
	Because $\tilde{\rho}_{PR}$ controls $A$ and $\tilde{\rho}_P$ has full support, \cref{lem:unitaryext} implies that there exist a minimal representation $A_{\mathrm{min}}^\leftarrow$ of $A$ and a unitary map $\mathcal{U}_{A_{\mathrm{min}}^\leftarrow\rightarrow A}$ such that
	\begin{equation}
		\label{eq:extunitary}
		\overline{\mathrm{ext}}_A=\mathcal{U}_{A_{\mathrm{min}}^\leftarrow\rightarrow A}\circ\tr_{(A_{\mathrm{min}}^\leftarrow)^c}.
	\end{equation}
	It thus suffices to show that $A_{\mathrm{min}}^\leftarrow$ is a representation of $B$: By \cref{def:minimalrep}, every representation $A^\leftarrow$ of $A$ contains $A_{\mathrm{min}}^\leftarrow$ as a tensor factor, $A^\leftarrow=A_{\mathrm{min}}^\leftarrow\otimes A^\leftarrow_\mathrm{Rest}$, so \cref{lem:repclosed} then implies that $A^\leftarrow$ is a representation of $B$ as well.
	
	To show this, we decompose $\mathcal{H}_P$ as $\mathcal{H}_P=A_{\mathrm{min}}^\leftarrow\otimes (A_{\mathrm{min}}^\leftarrow)^c$. Inserting \cref{eq:extunitary} into the control condition gives
	\begin{equation}\label{eq:controlunitary}
		\mathcal{U}_{A_{\mathrm{min}}^\leftarrow\rightarrow A}(\tilde{\rho}_{A_{\mathrm{min}}^\leftarrow R})=\Omega_{AR}.
	\end{equation}
	Since $\mathcal{U}_{A_{\mathrm{min}}^\leftarrow\rightarrow A}$ is unitary, $\tilde{\rho}_{A_{\mathrm{min}}^\leftarrow R}=\mathcal{U}^{-1}_{A_{\mathrm{min}}^\leftarrow\rightarrow A}(\Omega_{AR})\eqqcolon\Omega_{A_{\mathrm{min}}^\leftarrow R}$ is a pure (maximally entangled) state. A pure marginal is uncorrelated with the remaining systems, hence
	\begin{equation}
		\label{eq:factorisedcontrolstate}
		\tilde{\rho}_{PR}=\Omega_{A_{\mathrm{min}}^\leftarrow R}\otimes\tilde{\rho}_{(A_{\mathrm{min}}^\leftarrow)^c},
	\end{equation}
	where $\tilde{\rho}_{(A_{\mathrm{min}}^\leftarrow)^c}$ has full rank, being a marginal of the full-support state $\tilde{\rho}_P$. Inserting \cref{eq:controlunitary} and \cref{eq:factorisedcontrolstate} into \cref{eq:unitarycondition1} yields 
	\begin{equation}
		\label{eq:unitarypurestate}
		\overline{\mathrm{ext}}_B(\Omega_{A_{\mathrm{min}}^\leftarrow R}\otimes \tilde{\rho}_{(A_{\mathrm{min}}^\leftarrow)^c})=\mathcal{U}_{A\to B}\circ\mathcal{U}_{A_{\mathrm{min}}^\leftarrow \rightarrow A}(\Omega_{A_{\mathrm{min}}^\leftarrow R}),
	\end{equation}
	which is a pure state on $BR$.

	Let now $S\cong(A_{\mathrm{min}}^\leftarrow)^c$ and let $\tilde{\rho}_{(A_{\mathrm{min}}^\leftarrow)^cS}$ be a purification of $\tilde{\rho}_{(A_{\mathrm{min}}^\leftarrow)^c}$. Because $\tilde{\rho}_{(A_{\mathrm{min}}^\leftarrow)^c}$ has full rank, such a purification exists with $S\cong(A_{\mathrm{min}}^\leftarrow)^c$, and its marginal $\tilde{\rho}_S$ has full rank, too, so that $\tilde{\rho}_S^{-1/2}$ is well defined. Since $\overline{\mathrm{ext}}_B$ acts on $P$ only, the state $\overline{\mathrm{ext}}_B(\Omega_{A_{\mathrm{min}}^\leftarrow R}\otimes \tilde{\rho}_{(A_{\mathrm{min}}^\leftarrow)^cS})$ has the pure state \cref{eq:unitarypurestate} as its marginal on $BR$ and $\tilde{\rho}_S$ as its marginal on $S$. It must therefore be of product form,
	\begin{equation}
		\label{eq:unitarypurestate2}
		\overline{\mathrm{ext}}_B(\Omega_{A_{\mathrm{min}}^\leftarrow R}\otimes \tilde{\rho}_{(A_{\mathrm{min}}^\leftarrow)^cS})=\mathcal{U}_{A\to B}\circ\mathcal{U}_{A_{\mathrm{min}}^\leftarrow \rightarrow A}(\Omega_{A_{\mathrm{min}}^\leftarrow R})\otimes\tilde{\rho}_S.
	\end{equation}
	Let $d_S\coloneqq\dim(S)$ and let $\sum_i\sqrt{\lambda_i}\ket{i}_{(A_{\mathrm{min}}^\leftarrow)^c}\ket{i}_S$ with $\lambda_i>0$ be a Schmidt decomposition of the pure state $\tilde{\rho}_{(A_{\mathrm{min}}^\leftarrow)^cS}$. Then $\tilde{\rho}_S=\sum_i\lambda_i\ketbra{i}{i}_S$, and conjugation with $\tilde{\rho}_S^{-1/2}$ on $S$ removes the Schmidt coefficients:
	\begin{equation}
		\tilde{\rho}_S^{-\frac{1}{2}}\,\tilde{\rho}_{(A_{\mathrm{min}}^\leftarrow)^cS}\,\tilde{\rho}_S^{-\frac{1}{2}}=d_S\,\Omega_{(A_{\mathrm{min}}^\leftarrow)^cS},
		\qquad
		\tilde{\rho}_S^{-\frac{1}{2}}\,\tilde{\rho}_S\,\tilde{\rho}_S^{-\frac{1}{2}}=\mathrm{id}_S=d_S\,\mixed{S},
	\end{equation}
	where $\Omega_{(A_{\mathrm{min}}^\leftarrow)^cS}$ is the maximally entangled state defined with respect to the Schmidt bases. We now conjugate both sides of \cref{eq:unitarypurestate2} with $\tilde{\rho}_S^{-1/2}$ on $S$. This operation commutes with $\overline{\mathrm{ext}}_B$, since the latter acts on $P$ only. Dividing by $d_S$, we obtain 
	\begin{align}
		\overline{\mathrm{ext}}_B(\Omega_{A_{\mathrm{min}}^\leftarrow R}\otimes \Omega_{(A_{\mathrm{min}}^\leftarrow)^cS})&=\mathcal{U}_{A\to B}\circ\mathcal{U}_{A_{\mathrm{min}}^\leftarrow \rightarrow A}(\Omega_{A_{\mathrm{min}}^\leftarrow R})\otimes\mixed{S}\\
		&=\mathcal{U}_{A\to B}\circ\mathcal{U}_{A_{\mathrm{min}}^\leftarrow \rightarrow A}\circ\tr_{(A_{\mathrm{min}}^\leftarrow)^c}(\Omega_{A_{\mathrm{min}}^\leftarrow R}\otimes \Omega_{(A_{\mathrm{min}}^\leftarrow)^cS}),
	\end{align}
	where the second equality uses $\tr_{(A_{\mathrm{min}}^\leftarrow)^c}(\Omega_{(A_{\mathrm{min}}^\leftarrow)^cS})=\mixed{S}$. The state $\Omega_{A_{\mathrm{min}}^\leftarrow R}\otimes \Omega_{(A_{\mathrm{min}}^\leftarrow)^cS}$ is a maximally entangled state between $P=A_{\mathrm{min}}^\leftarrow\otimes(A_{\mathrm{min}}^\leftarrow)^c$ and $RS$. Hence, the two sides of the above equation are the C.-J. operators of the maps $\overline{\mathrm{ext}}_B$ and $\mathcal{U}_{A\to B}\circ\mathcal{U}_{A_{\mathrm{min}}^\leftarrow\to A}\circ\tr_{(A_{\mathrm{min}}^\leftarrow)^c}$, respectively, and since the C.-J. isomorphism is injective, 
	\begin{equation}
		\label{eq:extBunitary}
		\overline{\mathrm{ext}}_B=\mathcal{U}_{A\to B}\circ\mathcal{U}_{A_{\mathrm{min}}^\leftarrow\to A}\circ\tr_{(A_{\mathrm{min}}^\leftarrow)^c}.
	\end{equation}
	This shows that $\trext{B}$ is independent of $(A_{\mathrm{min}}^\leftarrow)^c$. To conclude that $A_{\mathrm{min}}^\leftarrow$ is a representation of $B$, let $D\in\Delta_B$ be arbitrary. By \cref{rem:subregionfactor}, $\trext{D}=\tr_{B\setminus D}\circ\trext{B}$, hence
	\begin{equation*}
		\trext{D}=\left(\tr_{B\setminus D}\circ\mathcal{U}_{A\to B}\circ\mathcal{U}_{A_{\mathrm{min}}^\leftarrow\to A}\right)\circ\tr_{(A_{\mathrm{min}}^\leftarrow)^c}
	\end{equation*}
	is independent of $(A_{\mathrm{min}}^\leftarrow)^c$ as well. Thus, $A_{\mathrm{min}}^\leftarrow$ is a representation of $B$.
\end{proof}

\begin{cor}
	\label{cor:unitaryspec}
	Let $A,B\in\Delta$ and $F\subseteq\mathcal{T}$ be such that $\mathcal{U}_{A\to B}\in\mathfrak{C}_{A\to B|F}$ for a unitary map $\mathcal{U}_{A\to B}$. Then $\mathfrak{C}_{A\to B|F}=\{\mathcal{U}_{A\to B}\}$. Moreover, there exist a minimal representation $A_{\mathrm{min}}^\leftarrow$ of $A$ and a unitary map $\mathcal{U}_{A_{\mathrm{min}}^\leftarrow\to A}$ such that
	\begin{equation}
		\label{eq:corunitaryspec}
		\trext{A}=\mathcal{U}_{A_{\mathrm{min}}^\leftarrow\to A}\circ\tr_{(A_{\mathrm{min}}^\leftarrow)^c}
		\qquad\text{and}\qquad
		\trext{B}=\mathcal{U}_{A\to B}\circ\mathcal{U}_{A_{\mathrm{min}}^\leftarrow\to A}\circ\tr_{(A_{\mathrm{min}}^\leftarrow)^c}.
	\end{equation}
\end{cor}

\begin{proof}
	The existence of $A_{\mathrm{min}}^\leftarrow$ and $\mathcal{U}_{A_{\mathrm{min}}^\leftarrow\to A}$ with the two properties in \cref{eq:corunitaryspec} was established in the proof of \cref{lem:fact2}, see \cref{eq:extunitary} and \cref{eq:extBunitary}. It remains to show that $\mathfrak{C}_{A\to B|F}$ contains no other map. Let $\mathcal{M}_{A\to B}\in\mathfrak{C}_{A\to B|F}$ be arbitrary. By \cref{def:channelspecI}, $\mathcal{M}_{A\to B}=\mathcal{J}^{-1}\big(\trext{B}(\tilde{\rho}'_{PR})\big)$ for some state $\tilde{\rho}'_{PR}$ that controls $A$ (the other conditions in \cref{def:channelspecI} will not be needed in this proof). Inserting the first identity of \cref{eq:corunitaryspec} into the control condition $\trext{A}(\tilde{\rho}'_{PR})=\Omega_{AR}$ gives
	\begin{equation}
		\mathcal{U}_{A_{\mathrm{min}}^\leftarrow\to A}(\tilde{\rho}'_{A_{\mathrm{min}}^\leftarrow R})=\Omega_{AR},
	\end{equation}
	and hence, by the second identity of \cref{eq:corunitaryspec},
	\begin{equation}
		\trext{B}(\tilde{\rho}'_{PR})=\mathcal{U}_{A\to B}\circ\mathcal{U}_{A_{\mathrm{min}}^\leftarrow\to A}(\tilde{\rho}'_{A_{\mathrm{min}}^\leftarrow R})=\mathcal{U}_{A\to B}(\Omega_{AR})=\mathcal{J}(\mathcal{U}_{A\to B}).
	\end{equation}
	Applying $\mathcal{J}^{-1}$ yields $\mathcal{M}_{A\to B}=\mathcal{U}_{A\to B}$.
\end{proof}

\begin{rem}
	\label{rem:unitaryminimal}
	A unitary representation is automatically minimal, and hence unique. Indeed, if $A^\leftarrow$ is a unitary representation of $A$ with unitary map $\mathcal{U}_{A^\leftarrow\to A}$, the state $\mathcal{U}^{-1}_{A^\leftarrow\to A}(\Omega_{AR})\otimes\mixed{(A^\leftarrow)^c}$ controls $A$ and has full support on $P$, so that \cref{lem:unitaryext} yields a minimal representation $\minrep{A}$ that is unitary. Then $A^\leftarrow=\minrep{A}\otimes A^\leftarrow_{\mathrm{Rest}}$, and since $\dim A^\leftarrow=\dim A=\dim\minrep{A}$, the factor $A^\leftarrow_{\mathrm{Rest}}$ is trivial. In particular, in the situation of \cref{cor:unitaryspec}, the regions $A$ and $B$ have the same minimal representation, because $\minrep{A}$ is a unitary representation of $B$ by \cref{eq:corunitaryspec}.
\end{rem}

\begin{lem}
	\label{lem:ITdisjointconstant}
	Let $A,B\in\Delta$ be IT-disjoint and let $F\subseteq\mathcal{T}$. Then every map in $\mathfrak{C}_{A\to B|F}$ is constant, i.e., of the form $\rho_A\mapsto\tr(\rho_A)\,\sigma_B$ for a state $\sigma_B$. In particular, if a channel specification from $A$ to $B$ contains a non-constant map, then $A$ and $B$ are not IT-disjoint and hence not independent, whatever the panorama state.
\end{lem}

\begin{proof}
	Let $\mathcal{M}_{A\to B}\in\mathfrak{C}_{A\to B|F}$. By \cref{lem:fullsupport}, $\mathcal{M}_{A\to B}=\mathcal{J}^{-1}(\trext{B}(\tilde{\rho}_{PR}))$ for a state $\tilde{\rho}_{PR}$ that controls $A$ and has full support on $P$, and by \cref{lem:unitaryext}, $A$ has a minimal representation $\minrep{A}$ that is unitary. As in the proof of \cref{lem:fact2}, see \cref{eq:factorisedcontrolstate}, this implies $\tilde{\rho}_{PR}=\Omega_{\minrep{A}R}\otimes\tilde{\rho}_{(\minrep{A})^c}$. Since $A$ and $B$ are IT-disjoint, there are representations with $\mathcal{H}_P=A^\leftarrow\otimes B^\leftarrow\otimes\mathcal{H}_{\mathrm{Rest}}$, and $A^\leftarrow=\minrep{A}\otimes A^\leftarrow_{\mathrm{Rest}}$ by \cref{def:minimalrep}. Hence $B^\leftarrow$ is a subsystem of $(\minrep{A})^c$, so that $(\minrep{A})^c$ is a representation of $B$ by \cref{lem:repclosed}, i.e., $\trext{B}=\mathcal{N}\circ\tr_{\minrep{A}}$ for a CP map $\mathcal{N}$ from $(\minrep{A})^c$ to $B$. Therefore $\trext{B}(\tilde{\rho}_{PR})=\mathcal{N}(\tilde{\rho}_{(\minrep{A})^c})\otimes\mixed{R}$, which is the C.-J. state of a constant map by \cref{lem:CJconstant}.
\end{proof}

\subsection{Distance measures}

In many applications, distance measures play an important role. One candidate for such a distance measure between two world models is to reduce it to the distance between the respective panorama states. This captures the situation where the knowledge about the world is different, but the world structures (spacetime, Hilbert space, extraction maps) are the same:

\begin{defn}
	\label{def:distworld}
	Let $\paw_1$ and $\paw_2$ be two world models. The distance between them is defined as 
	\begin{equation}
		d(\paw_1,\paw_2)\coloneqq \begin{cases}
			D(\rho_P^{\paw_1},\rho_P^{\paw_2}) & \mathrm{if}\ \  \mathcal{T}^{\paw_1}=\mathcal{T}^{\paw_2},\mathcal{H}_P^{\paw_1}=\mathcal{H}_P^{\paw_2},\{\mathrm{ext}\}^{\paw_1}=\{\mathrm{ext}\}^{\paw_2}\\
			\infty & \mathrm{otherwise}
		\end{cases}
	\end{equation}
	where 
	\begin{equation}
		D(\rho,\sigma)\coloneqq \frac{1}{2}\|\rho-\sigma\|_1
	\end{equation}
	is the trace distance.
\end{defn}

\begin{rem}
	The distance $d$ is an extended metric on the set of worlds, which means that it fulfils all the axioms of a metric except that it is allowed to take the value of $\infty$. The other axioms follow directly from the fact that the trace distance is a metric:
	\begin{itemize}
		\item $d(\cdot,\cdot)\in[0,\infty]$\vspace{-5pt}
		\item It is symmetric: $d(\paw_1,\paw_2)=d(\paw_2,\paw_1)$\vspace{-5pt}
		\item $d(\paw_1,\paw_2)=0$ if and only if $\paw_1=\paw_2$\vspace{-5pt}
		\item The triangle inequality holds: $d(\paw_1,\paw_3)\le d(\paw_1,\paw_2)+d(\paw_2,\paw_3)$
	\end{itemize}
\end{rem}

In many applications, in particular when it comes to composability~\cite{MauRen11}, one requires certain parts of the world to stay exactly the same and only allows differences on specific regions.\footnote{See, for example, the discussion of security criteria in quantum key distribution in \cite{Portmann2022}, in particular Section~III.C.5.} To capture this, we introduce the concept of an $\varepsilon$-ball of worlds with respect to a set of regions $\mathfrak{U}$ that we would like to keep unchanged: 

\begin{defn}
	\label{def:epsilonball}
	Let $\mathbb{W}=(\mathcal{T},\mathcal{H}_P,\rho_P,\{\ext{D}\}_{D\in\Delta})$ be a world model and
	let $\mathfrak{U}\subseteq\Delta$ be a set of admissible regions. We write
	\begin{equation}
		\mathcal{S}_\mathfrak{U}^\mathbb{W}=\left\{(\mathcal{T},\mathcal{H}_P,{\rho}'_P,\{\ext{D}\}_{D\in\Delta})\ :\ 
		\trext{C}({\rho}'_P)=\trext{C}(\rho_P)\ \text{ for all } C\in\mathfrak{U}\right\}
	\end{equation}
	for the set of world models that agree with $\mathbb{W}$ in their spacetime, panorama space and	extraction maps, and whose panorama state yields the same extracted state as $\rho_P$ on every region in $\mathfrak{U}$. The $\varepsilon$-ball around $\mathbb{W}$ with respect to $\mathfrak{U}$
	is then
	\begin{equation}
		\mathcal{B}_\mathfrak{U}^\varepsilon(\mathbb{W})=\left\{{\mathbb{W}'}\in\mathcal{S}_\mathfrak{U}^\mathbb{W}\ :\ d(\mathbb{W},{\mathbb{W}'})\le\varepsilon\right\}.
	\end{equation}
\end{defn}

\begin{rem}
	\label{rem:distance}
	Note that there are many possible choices for a distance measure between world models. The distance measure introduced in \cref{def:distworld} requires that the structure of the world (the spacetime $\mathcal{T}$) and the way information is stored and connected to spacetime (the panorama space $\mathcal{H}_P$ and the extraction maps $\{\mathrm{ext}\}$) are fixed. Consequently, the distance only quantifies differences in the information encoded by the world models, namely in the panorama state $\rho_P$. The distance between world models therefore reduces to a distance between quantum states. The trace distance is particularly suitable for this purpose because of its operational interpretation as a measure of distinguishability: if $D(\rho,\sigma)\le\varepsilon$, then $\rho$ and $\sigma$ cannot be distinguished with advantage greater than $\varepsilon$. This interpretation is especially useful in cryptographic applications; see, for example, \cite{Portmann2022,Ferradini2025}. However, depending on the intended application, one may also consider distance measures that allow variations in other aspects of the world model.
\end{rem}

\subsection{Examples}
\label{sec:exmp}

To understand the abstract constructions presented in the previous sections and the type of problems that can be treated, we discuss a few insightful examples.

\begin{rem}
	It is important to note that, within this framework, it is not necessary to always model the \emph{entire world} when analysing a protocol. Indeed, this will rarely be the case in practice. Typically, one models only those parts that are explicitly relevant to the analysis, as illustrated in several of the examples below. Nevertheless, it remains possible to make statements about the structure of the panorama state over large spacetime regions without explicitly modelling all of their contents. This point will become clearer in our discussion of randomness in \cref{sec:randomness}.
\end{rem}

\begin{figure}[t]
	\centering
	\begin{subfigure}[b]{0.5\textwidth}
		\centering
		\begin{tikzpicture}
			\draw[->,>=stealth,thick] (0,0) to node[below] {\small space} (4.5,0);
			\draw[->,>=stealth,thick] (0,0) to node[above,rotate=90] {\small time} (0,4.5);
			\draw[fill=LightGray,draw=black] (1.2,1) rectangle (2.8,1.75);
			\node at (2,1.375) {\small $y=x\oplus r$};
			\draw[fill=LightGray,draw=black] (1.2,2.5) rectangle (2.8,3.25);
			\node at (2,2.875) {\small $y'=y\oplus r'$};
			\draw[->,>=stealth] (2,0.5) -- (2,0.95);
			\draw[->,>=stealth] (2,1.8) to node[right] {$y$} (2,2.45);
			\draw[->,>=stealth] (2,3.3) -- (2,3.75);
			\node at (2,0.25) {\small $x$};
			\node at (2,4) {\small $y'$};
			\node[color=myorange] (R) at (1,0.25) {\small $r$};
			\begin{knot}
				\strand [thick, myorange, looseness=1.2,->,>=stealth]
				(1,0.4) to[out=up, in=left] (1.25,0.6)
				to[out=right, in=down] (1.5,1.05);
			\end{knot}
			\node[color=myorange] (R) at (1,1.75) {\small $r'$};
			\begin{knot}
				\strand [thick, myorange, looseness=1.2,->,>=stealth]
				(1,1.9)
				to[out=up, in=left] (1.25,2.1)
				to[out=right, in=down] (1.5,2.55);
			\end{knot}
		\end{tikzpicture}
		\caption{\label{fig:subfig-twor} Each channel has access to a different random bit.}
	\end{subfigure}%
	\begin{subfigure}[b]{0.5\textwidth}
		\centering
		\begin{tikzpicture}
			\draw[->,>=stealth,thick] (0,0) to node[below] {\small space} (4.5,0);
			\draw[->,>=stealth,thick] (0,0) to node[above,rotate=90] {\small time} (0,4.5);
			\draw[fill=LightGray,draw=black] (1.2,1) rectangle (2.8,1.75);
			\node at (2,1.375) {\small $y=x\oplus r$};
			\draw[fill=LightGray,draw=black] (1.2,2.5) rectangle (2.8,3.25);
			\node at (2,2.875) {\small $y'=y\oplus r$};
			\draw[->,>=stealth] (2,0.5) -- (2,0.95);
			\draw[->,>=stealth] (2,1.8) to node[right] {$y$} (2,2.45);
			\draw[->,>=stealth] (2,3.3) -- (2,3.75);
			\node at (2,0.25) {\small $x$};
			\node at (2,4) {\small $y'$};
			\node[color=myorange] (R) at (1,0.25) {\small $r$};
			\begin{knot}
				\strand [thick, myorange, looseness=1.2,->,>=stealth]
				(1,0.4) to[out=up, in=left] (1.25,0.6)
				to[out=right, in=down] (1.5,1.05);
			\end{knot}
			\begin{knot}
				\strand [thick, myorange, looseness=1.2,->,>=stealth]
				(1,0.4) to[out=up, in=down] (1,1.7)
				to[out=up, in=left] (1.25,2.1)
				to[out=right, in=down] (1.5,2.55);
			\end{knot}
		\end{tikzpicture}
		\caption{\label{fig:subfig-oner} Both channels use the same random bit $r$.}
	\end{subfigure}%
	\caption{\label{fig:additionrandom}\textbf{Different ways of composing channels.} When composing a channel $\mathcal{C}:x\mapsto x\oplus r$, which adds a random bit, with itself, there are two possibilities: Each instance of the channel uses an independent random bit as depicted in (a). The resulting channel then outputs a random bit. In contrast, if both channels use the same random bit $r$, as depicted in (b), the resulting channel is the identity.}
\end{figure}
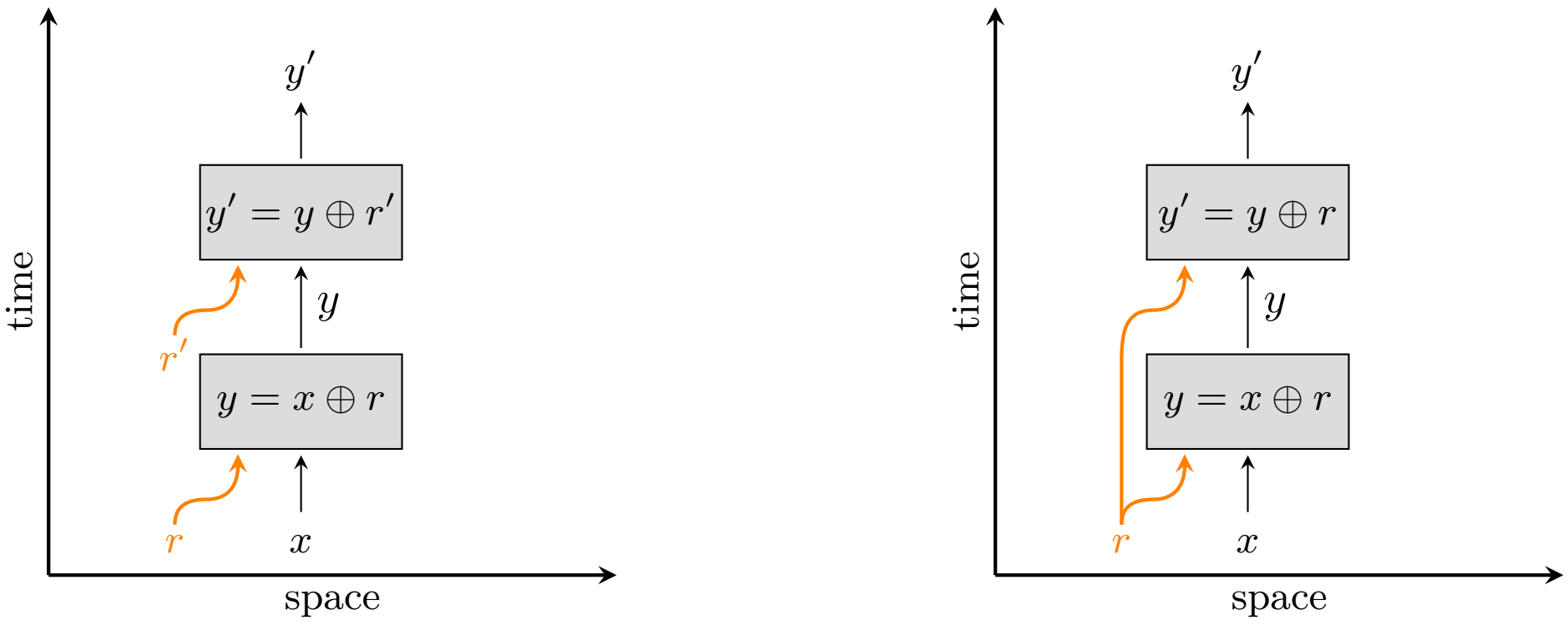

\begin{exmp}
	\label{ex:binaryaddition}
	First, to highlight a subtlety in the composition of channels in the conventional formalism of QIT, consider a classical channel $\mathcal{C}$ that acts on an input $X$ by adding a random bit $r$: 
	\begin{equation}
		\mathcal{C}:x\mapsto y=x\oplus r.
	\end{equation}
	Since $r$ is random, the output bit $y$ must also be random. Since such a channel is located somewhere in spacetime, the randomness that is used also exists in some spacetime region, see \cref{fig:additionrandom}. When composing the channel with itself, there is now an ambiguity in how to realise the random bit. One possibility is that the two instances of the channel use different, independent random bits. The composed channel then outputs a random bit again:
	\begin{equation}
		x\mapsto x\oplus r\mapsto (x\oplus r)\oplus r'.
	\end{equation}
	This is depicted in \cref{fig:subfig-twor}. A different, equally valid possibility is to use the same random bit $r$ for both instances of the channel as illustrated in \cref{fig:subfig-oner}. This leads to the following mapping:
	\begin{equation}
		x\mapsto x\oplus r\mapsto (x\oplus r)\oplus r=x,
	\end{equation}
	i.e., the composed channel is the identity. While the latter possibility is usually not intended when speaking of the composition of channels, it is not excluded by the formalism of ``conventional QIT''. Conventionally, one implicitly assumes that each instance of the channel uses fresh, independent randomness, as in the first construction. Making the spacetime structure explicit forces this assumption to be stated explicitly, rather than left implicit.
	
	This ambiguity is not specific to the random-bit example above. Whenever channels are composed, there is more than one way to realise that composition, and conventional QIT leaves this choice implicit. This is relevant for setups that include causal loops, which are typically constructed by composing channels such that the output of a system is connected back to its own input. If, for instance, the channel $\mathcal{C}$ from above were placed in such a loop, only a single random bit $r$ would be available to realise it, forcing the composition into the form of \cref{fig:subfig-oner}, i.e., the picture that is usually \emph{not} the one intended in conventional QIT. Leaving the choice of composition implicit can thus raise issues in the context of causal loops, since it may not be clear which of the two compositions is actually meant.
\end{exmp}

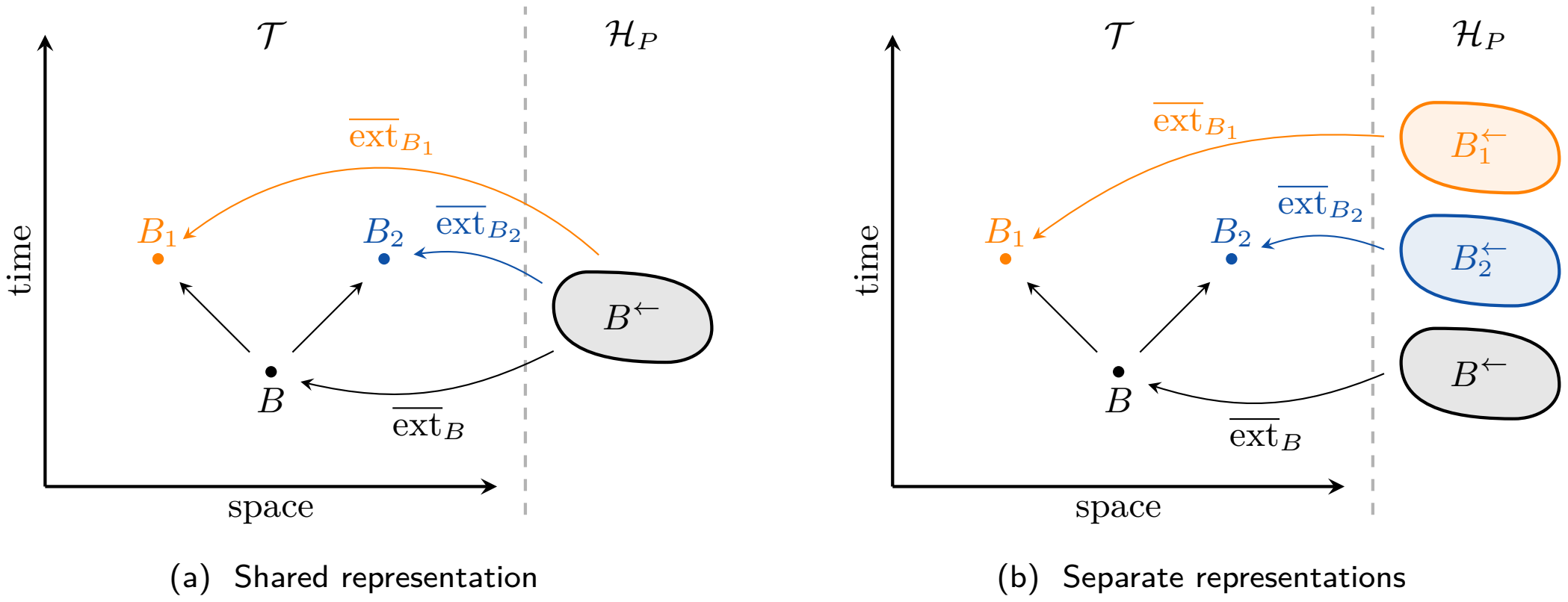
\begin{figure}[t]
	\centering
	\begin{subfigure}[b]{0.5\textwidth}
		\centering
		\begin{tikzpicture}
			\node at (2,4) {\small $\mathcal{T}$};
			\draw[->,>=stealth,thick] (0,0) to node[below] {\small space} (4,0);
			\draw[->,>=stealth,thick] (0,0) to node[above,rotate=90] {\small time} (0,4);
			\node (B) at (2,1) {\textbullet};
			\node at (B)[below] {\small $B$};
			\node[color=myorange] (B1) at (1,2) {\textbullet};
			\node[color=myorange] at (B1)[above] {\small $B_1$};
			\node[color=myblue] (B2) at (3,2) {\textbullet};
			\node[color=myblue] at (B2)[above] {\small $B_2$};
			\draw[->,>=stealth] (B) -- (B1);
			\draw[->,>=stealth] (B) -- (B2);
			\draw[dashed, draw=black!30, thick] (4.25,-0.25) -- (4.25,4.25);
			\begin{scope}[xshift=2cm, yshift=0.5cm]
				\begin{knot}
					\strand [thick, black, fill=black!10, looseness=1] 
					(3.5,0.6)
					to[out=right, in=down] (3.9,0.9)
					to[out=up, in=right] (2.8,1.4)
					to[out=left, in=up] (2.5,1.1)
					to[out=down, in=left] (3.5,0.6);
				\end{knot}
				\node[color=black] at (3.2,1) {\small $B^\leftarrow$};
			\end{scope}
			\draw[->,>=stealth] (4.5,1.2) to [bend left=20] node[below] {\small $\trext{B}$} (B);
			\draw[->,>=stealth,color=myblue] (4.4,1.8) to [bend right=20] node[above,pos=0.5] {\small $\trext{B_2}$} (B2);
			\draw[->,>=stealth,color=myorange] (4.9,2.05) to [bend right=40] node[above] {\small $\trext{B_1}$} (B1);
			\node at (5.2,4) {\small $\mathcal{H}_P$};
		\end{tikzpicture}
		\caption{\label{fig:subfig-inconsistent} Shared representation}
	\end{subfigure}%
	\begin{subfigure}[b]{0.5\textwidth}
		\centering
		\begin{tikzpicture}
			\node at (2,4) {\small $\mathcal{T}$};
			\draw[->,>=stealth,thick] (0,0) to node[below] {\small space} (4,0);
			\draw[->,>=stealth,thick] (0,0) to node[above,rotate=90] {\small time} (0,4);
			\node (B) at (2,1) {\textbullet};
			\node at (B)[below] {\small $B$};
			\node[color=myorange] (B1) at (1,2) {\textbullet};
			\node[color=myorange] at (B1)[above] {\small $B_1$};
			\node[color=myblue] (B2) at (3,2) {\textbullet};
			\node[color=myblue] at (B2)[above] {\small $B_2$};
			\draw[->,>=stealth] (B) -- (B1);
			\draw[->,>=stealth] (B) -- (B2);
			\draw[dashed, draw=black!30, thick] (4.25,-0.25) -- (4.25,4.25);
			\begin{scope}[xshift=2cm, yshift=0cm]
				\begin{knot}
					\strand [thick, black, fill=black!10, looseness=1] 
					(3.5,0.6)
					to[out=right, in=down] (3.9,0.9)
					to[out=up, in=right] (2.8,1.4)
					to[out=left, in=up] (2.5,1.1)
					to[out=down, in=left] (3.5,0.6);
				\end{knot}
				\node[color=black] at (3.2,1) {\small $B^\leftarrow$};
			\end{scope}
			\begin{scope}[xshift=2cm, yshift=2cm]
				\begin{knot}
					\strand [thick, myorange, fill=myorange!10, looseness=1] 
					(3.5,0.6)
					to[out=right, in=down] (3.9,0.9)
					to[out=up, in=right] (2.8,1.4)
					to[out=left, in=up] (2.5,1.1)
					to[out=down, in=left] (3.5,0.6);
				\end{knot}
				\node[color=myorange] at (3.2,1) {\small $B_1^\leftarrow$};
			\end{scope}
			\begin{scope}[xshift=2cm, yshift=1cm]
				\begin{knot}
					\strand [thick, myblue, fill=myblue!10, looseness=1] 
					(3.5,0.6)
					to[out=right, in=down] (3.9,0.9)
					to[out=up, in=right] (2.8,1.4)
					to[out=left, in=up] (2.5,1.1)
					to[out=down, in=left] (3.5,0.6);
				\end{knot}
				\node[color=myblue] at (3.2,1) {\small $B_2^\leftarrow$};
			\end{scope}
			\draw[->,>=stealth] (4.35,1) to [bend left=20] node[below] {\small $\trext{B}$} (B);
			\draw[->,>=stealth,color=myblue] (4.35,2.1) to [bend right=20] node[above,pos=0.5] {\small $\trext{B_2}$} (B2);
			\draw[->,>=stealth,color=myorange] (4.35,3.1) to [bend right=20] node[above] {\small $\trext{B_1}$} (B1);
			\node at (5.2,4) {\small $\mathcal{H}_P$};
		\end{tikzpicture}
		\caption{\label{fig:subfig-correct} Separate representations}
	\end{subfigure}
	\caption{\label{fig:classicalinf}\textbf{Representations of classical information.} The classical bit $B$ is copied and sent to two spacelike separated locations $B_1$ and $B_2$. Choosing the same representation $B^\leftarrow$ for all three bits as in (a) is compatible with the consistency conditions if the bits are read out by copying. However, $B_1$ and $B_2$ are then not IT-disjoint even though they are spacelike separated, and none of the bits can be used as the input of a channel. To use $B_1$ or $B_2$ as the input of a channel, the two bits need separate representations in the panorama space, as depicted in (b) (see \cref{lem:fullsupport,lem:unitaryext,lem:unitarydisjoint}).}
\end{figure}

\begin{exmp}
	\label{ex:classicalinfo}
	Classical information---which is a special case of quantum information---deserves separate attention in this framework. Since classical information can be copied, there is a choice in how to set up its representation(s). Consider a region $B\subseteq\mathcal{T}$ that contains a classical bit, and its corresponding representation $B^\leftarrow$ in $\mathcal{H}_P$ (which could, for instance, be chosen as a copy of the bit). In spacetime, the bit is now copied and sent to two distant locations $B_1$ and $B_2$ that are spacelike separated, see \cref{fig:classicalinf}. 
	
	How do we choose the representations for $B_1$ and $B_2$? 
	A first option is to argue that all the information about $B_1$ and $B_2$ is already contained in $B^\leftarrow$, since they are just copies of $B$, and to let the extraction maps of all three regions read out the same register $B^\leftarrow$, as shown in \cref{fig:subfig-inconsistent}. If the extraction maps copy the bit non-destructively, they commute. However, $B_1$ and $B_2$ are then not IT-disjoint, because $\mathcal{H}_P$ does not factorise into separate representations of the two regions. By \cref{lem:unitarydisjoint}, this is only possible because neither $B_1$ nor $B_2$ has a unitary representation. Indeed, a register that is read out by copying cannot be controlled in the sense of \cref{def:controlsystem}, so no channel specification with $B$, $B_1$ or $B_2$ as input exists (see \cref{lem:unitaryext}). In this model the bits are read-only: no agent can act on them.
	
	A second option is needed if the bits at $B_1$ and $B_2$ may be manipulated, for instance if $B_1$ is the input of a channel. Then $B_1$ must have a unitary representation (\cref{lem:fullsupport,lem:unitaryext}), and \cref{lem:unitarydisjoint} forces $\mathcal{H}_P$ to factorise into a representation of $B_1$ and a representation of $B_2$. The representation $B^\leftarrow$ is therefore copied to $B_1^\leftarrow$ and $B_2^\leftarrow$,\footnote{Here ``copied'' refers to the structure of the panorama state, in which $B^\leftarrow$, $B_1^\leftarrow$ and $B_2^\leftarrow$ carry perfectly correlated values, not to a channel from $B$ to $B_1$. Indeed, if $B^\leftarrow$ is a unitary representation, any state controlling $B$ has the form $\Omega_{B^\leftarrow R}\otimes\sigma_{B_1^\leftarrow B_2^\leftarrow}$, so $\trext{B_1}$ depends on $\sigma$ alone and the channel specification from $B$ to $B_1$ contains only constant maps (\cref{lem:ITdisjointconstant}). If $B$ does not have a unitary representation, the specification is empty.} see \cref{fig:subfig-correct}. Intuitively, this separation is natural: any manipulation of the bit $B_1$ leaves the bit $B_2$ unaffected. The two bits therefore correspond to genuinely distinct entities, a fact that must be encoded in the structure of the panorama space. As in the first option, all three bits can be retrieved simultaneously (as expected for classical information), since the extraction maps can be chosen such that
	\begin{equation}
		\ext{B_2B_1 B}=\ext{B_2}\circ\ext{B_1}\circ\ext{B}
	\end{equation}
	is well-defined.
	
\end{exmp}

\begin{exmp}
	\label{ex:twoqubitunitary}
	Our next simple example is a two-qubit unitary $\mathcal{U}:AB\to A'B'$, acting on the Hilbert space $\mathcal{H}_{AB}=\mathbb{C}^2\otimes\mathbb{C}^2$. (The untouched region is $F=\left((AB)^+\right)^c=\emptyset$ in this example, since all spacetime points lie in the future causal cone of $AB$.) By construction, we have that $A,B,A',B'\in\Delta$ (ensured by \cref{con:0}). Since $A$ and $B$ are spacelike separated, it furthermore holds that $AB\in\Delta$ (and similarly $A'B'\in\Delta$) due to \cref{lem:ABinDelta}.  

	Let us now construct all elements of the world model $\paw=(\mathcal{T},\mathcal{H}_P,\rho_P,\{\ext{D}\}_{D\in\Delta})$ explicitly:
	
	\begin{itemize}
		\item Spacetime $\mathcal{T}$: This is a set $\{A,B,A',B'\}$ with a causal order that guarantees that the inputs of the unitary are before its outputs, i.e., $A\prec A'$, $A\prec B'$, $B\prec A'$, $B\prec B'$.
		\item Panorama space $\mathcal{H}_P$: Since the unitary preserves all information, the panorama space is isomorphic to the input space, i.e., we can choose $\mathcal{H}_P=\mathbb{C}^2\otimes\mathbb{C}^2$.
		\item Panorama state $\rho_P$: The panorama state captures all the information about the input of the unitary. Hence, it can just be chosen as its input state $\rho_P^{\mathrm{in}}$. For example, this could be $\rho_P^{\mathrm{in}}=\ketbra{+}{+}_{A^\leftarrow}\otimes\ketbra{0}{0}_{B^\leftarrow}$. (Note that because of \cref{cor:corofcon5} we can choose $(AB)^\leftarrow=A^\leftarrow\otimes B^\leftarrow$.)
		\item Extraction maps $\{\ext{D}\}_{D\in\Delta}$: We have set up the panorama state in a way that the extraction maps on $A$ and $B$ basically act as an identity; they simply change the system the state lives in:
			\begin{align}
				\trext{A}&=\mathcal{I}_{A^\leftarrow\to A}\circ\tr_{B^\leftarrow},\\
				\trext{B}&=\mathcal{I}_{B^\leftarrow\to B}\circ\tr_{A^\leftarrow}.
			\end{align}
		In addition, we need to decide what the maps do on the $P$-system. They are not allowed to copy the state; instead, one possible choice that is consistent with all requirements is for them to replace the extracted state with the maximally mixed state:
			\begin{align}
				\ext{A}&=\left(\pi_{A^\leftarrow}\otimes\mathcal{I}_{A^\leftarrow\to A}\right)\otimes\mathcal{I}_{B^\leftarrow}\\
				\ext{B}&=\left(\pi_{B^\leftarrow}\otimes\mathcal{I}_{B^\leftarrow\to B}\right)\otimes\mathcal{I}_{A^\leftarrow}.
			\end{align}
		Then, $\ext{A}$ and $\ext{B}$ commute and $\ext{AB}=\ext{A}\circ\ext{B}$.	For the output systems, we model the unitary as a channel specification, i.e., we require that $\mathcal{U}_{AB\to A'B'}\in\mathfrak{C}_{AB\to A'B'|\emptyset}$. By \cref{cor:unitaryspec}, this implies that
		\begin{equation}
			\label{eq:extAB}
			\trext{A'B'}=\mathcal{U}_{AB\to A'B'}\circ\trext{AB}.
		\end{equation}
		Moreover, by \cref{lem:fact2}, every representation of $AB$ is also a representation of $A'B'$. To construct $\ext{A'}$ and $\ext{B'}$ individually, we need to look at a specific example.
	\end{itemize}

	For concreteness, we now choose a specific unitary, namely the $\mathsf{SWAP}$ gate, which exchanges the quantum states of the two qubits: it maps the qubit in system $A$ to $B'$ and the qubit in system $B$ to $A'$. In this case, it is clear that $A'^\leftarrow=B^\leftarrow$ and $B'^\leftarrow=A^\leftarrow$. The corresponding extraction maps of the output systems are then given by
		\begin{align}
			\ext{A'}&=\left(\pi_{B^\leftarrow}\otimes\mathcal{I}_{B^\leftarrow\to A'}\right)\otimes\mathcal{I}_{A^\leftarrow}\\
			\ext{B'}&=\left(\pi_{A^\leftarrow}\otimes\mathcal{I}_{A^\leftarrow\to B'}\right)\otimes\mathcal{I}_{B^\leftarrow}.
		\end{align}
	These maps commute, and 
		\begin{equation}
			\ext{A'B'}=\ext{A'}\circ\ext{B'}=\left(\pi_{B^\leftarrow}\otimes\pi_{A^\leftarrow}\right)\otimes\left(\mathcal{I}_{B^\leftarrow\to A'}\otimes\mathcal{I}_{A^\leftarrow\to B'}\right).
		\end{equation}
	This is consistent with \cref{eq:extAB} since we can write the unitary $\mathcal{U}$ as 
		\begin{equation}
			\mathcal{U}_{AB\to A'B'}=\mathcal{I}_{A\to B'}\otimes\mathcal{I}_{B\to A'}.
		\end{equation}
	
	As expected, not all of the extraction maps commute, which reflects that we should not be allowed to extract the respective states of, for example, $A$ and $B'$ at the same time:
		\begin{alignat}{2}
			\mathcal{E}_1&=\ext{B'}\circ\ext{A}&&=\big[\left(\pi_{A^\leftarrow}\otimes\mathcal{I}_{A^\leftarrow\to B'}\right)\otimes\mathcal{I}_{B^\leftarrow}\big]\circ\big[\left(\pi_{A^\leftarrow}\otimes\mathcal{I}_{A^\leftarrow\to A}\right)\otimes\mathcal{I}_{B^\leftarrow}\big]\\
			& &&= \left(\left(\pi_{A^\leftarrow}\otimes\mathcal{I}_{A^\leftarrow\to B'}\right)\circ\left(\pi_{A^\leftarrow}\otimes\mathcal{I}_{A^\leftarrow\to A}\right)\right)\otimes\mathcal{I}_{B^\leftarrow},\\
			\mathcal{E}_2&=\ext{A}\circ\ext{B'}&&=\left(\left(\pi_{A^\leftarrow}\otimes\mathcal{I}_{A^\leftarrow\to A}\right)\circ\left(\pi_{A^\leftarrow}\otimes\mathcal{I}_{A^\leftarrow\to B'}\right)\right)\otimes\mathcal{I}_{B^\leftarrow}.
		\end{alignat}
	If we take as input state, for example, $\rho^\mathrm{in}_P=\ketbra{+}{+}_{A^\leftarrow}\otimes\ketbra{0}{0}_{B^\leftarrow}$, the extracted states are
		\begin{align}
			\rho_{AB'}^1&=\tr_P\circ\mathcal{E}_1(\rho_P^{\mathrm{in}})=\ketbra{+}{+}_A\otimes\mixed{B'},\\
			\rho_{AB'}^2&=\tr_P\circ\mathcal{E}_2(\rho_P^{\mathrm{in}})=\mixed{A}\otimes\ketbra{+}{+}_{B'},
		\end{align}
	thus $\rho_{AB'}^1\neq\rho_{AB'}^2$; the state can only be extracted once. By contrast, $\ext{A}$ and $\ext{A'}$ act on the different factors $A^\leftarrow$ and $B^\leftarrow$ and therefore commute, so that by \cref{con:1} the region $\{A,A'\}$ is admissible, and likewise $\{B,B'\}$. This is as it should be, since $A'$ carries the qubit that was in $B$. It also shows that admissible regions need not be spacelike, as $A$ lies in the past of $A'$.
\end{exmp}

\begin{exmp}
	\label{ex:constantchannel}
	\cref{def:channelspecI} offers a more general treatment of classes of channels than what is captured in conventional QIT. Consider two IT-disjoint, admissible regions $A,B\in\Delta$. Then, there exist representations $A^\leftarrow, B^\leftarrow$ such that $\mathcal{H}_P=A^\leftarrow\otimes B^\leftarrow \otimes \mathcal{H}_\mathrm{Rest}$. For simplicity, let us assume that $\mathcal{H}_\mathrm{Rest}$ is trivial. 	Suppose further that $A^\leftarrow$ is a unitary representation of $A$ in the sense of \cref{def:unitaryrep}, where for simplicity we take the unitary map to be the identity, i.e., $\trext{A}=\mathcal{I}_{A^\leftarrow\to A}\circ\tr_{(A^\leftarrow)^c}$. If we take the untouched region $F$ to be empty, then in the channel specification \cref{eq:channelspecI} every state
		\begin{equation}
			\tilde{\rho}_{A^\leftarrow B^\leftarrow R}=\Omega_{A^\leftarrow R}\otimes\sigma_{B^\leftarrow}
		\end{equation}
	is allowed, for any state $\sigma_{B^\leftarrow}$ that has full support: since $A^\leftarrow$ is unitary, $\trext{A}(\tilde{\rho}_{PR})=\Omega_{AR}$, so $\tilde{\rho}_{PR}$ controls $A$, and $\tilde{\rho}_P=\overline{\mathrm{id}}_{A^\leftarrow}\otimes\sigma_{B^\leftarrow}$ has full support on $P$, which is a representation of $A\cup B$, because $\sigma_{B^\leftarrow}$ does on $B^\leftarrow$. The extraction map $\trext{B}$ acts only on $B^\leftarrow$ and hence does not affect $R$, so
		\begin{equation}
			\trext{B}(\tilde{\rho}_{PR})=\mathcal{M}_{B^\leftarrow\to B}(\sigma_{B^\leftarrow})\otimes\overline{\mathrm{id}}_R
		\end{equation}
	for some channel $\mathcal{M}_{B^\leftarrow\to B}$. Since $\sigma_{B^\leftarrow}$ is arbitrary, there are several possibilities for this state,  and by \cref{lem:CJconstant} each corresponds to a constant map $A\to B$, namely $\rho_A\mapsto\mathcal{M}_{B^\leftarrow\to B}(\sigma_{B^\leftarrow})$, in accordance with \cref{lem:ITdisjointconstant}. Hence the set $\mathfrak{C}_{A\to B|F}$ can contain multiple elements, namely one for each distinct output state $\mathcal{M}_{B^\leftarrow\to B}(\sigma_{B^\leftarrow})$.
\end{exmp}

\begin{figure}[t]
	\centering
	\begin{subfigure}[t]{0.45\textwidth}
		\centering
		\begin{tikzpicture}
			\draw[color=myblue!50, thick] (0,2.25) -- (2,0.25) -- (4.4,2.65);
			\draw[fill=myblue!10,draw=none] (0,0) -- (0,2.25) -- (2,0.25) -- (4.4,2.65) -- (4.4,0) -- cycle;
			\node[color=myblue] at (3.5,0.75) {\small $F$};
			\draw[->,>=stealth,thick] (0,0) to node[below] {\small space} (4.5,0);
			\draw[->,>=stealth,thick] (0,0) to node[above,rotate=90] {\small time} (0,4.5);
			\draw[fill=LightGray,draw=black] (1.2,1) rectangle (2.8,1.75);
			\node at (2,1.375) {\small $y=x\oplus r$};
			\draw[fill=LightGray,draw=black] (1.2,2.5) rectangle (2.8,3.25);
			\node at (2,2.875) {\small $y'=y\oplus \tilde{r}$};
			\draw[->,>=stealth] (2,0.5) -- (2,0.95);
			\draw[->,>=stealth] (2,1.8) to node[right] {$y$} (2,2.45);
			\draw[->,>=stealth] (2,3.3) -- (2,3.75);
			\node at (2,0.25) {\small $x$};
			\node at (2,4) {\small $y'$};
			\node[color=myorange] (R) at (1,0.25) {\small $r$};
			\node[color=myorange] (Rt) at (0.45,1.35) {\small $\tilde{r}$};
			\begin{knot}
				\strand [thick, myorange, looseness=1.2,->,>=stealth]
				(1,0.4) to[out=up, in=left] (1.25,0.6)
				to[out=right, in=down] (1.5,1.05);
			\end{knot}
			\begin{knot}
				\strand [thick, myorange, looseness=1.2,->,>=stealth]
				(0.85,0.3) to[out=left, in=down] (0.45,1.1);
			\end{knot}
			\begin{knot}
				\strand [thick, myorange, looseness=1.2,->,>=stealth]
				(0.45,1.6) to[out=up, in=left] (0.95,2.1)
				to[out=right, in=down] (1.5,2.45);
			\end{knot}
		\end{tikzpicture}
		\caption{\label{fig:subfig-untouched} Standard choice for the untouched region $F$ for a quantum channel in conventional QIT. Both $r$ and $\tilde{r}$ lie in $F$, so the output of the composed channel, $y'=y\oplus\tilde{r}=x\oplus r\oplus\tilde{r}$, is equal to the input $x$ up to the error probability $\delta$ of the memory.}
	\end{subfigure}%
	\hspace{10pt}
	\begin{subfigure}[t]{0.45\textwidth}
		\centering
		\begin{tikzpicture}
			\draw[->,>=stealth,thick] (0,0) to node[below] {\small space} (4.5,0);
			\draw[->,>=stealth,thick] (0,0) to node[above,rotate=90] {\small time} (0,4.5);
			\draw[fill=LightGray,draw=black] (1.2,1) rectangle (2.8,1.75);
			\node at (2,1.375) {\small $y=x\oplus r$};
			\draw[fill=LightGray,draw=black] (1.2,2.5) rectangle (2.8,3.25);
			\node at (2,2.875) {\small $y'=y\oplus \tilde{r}$};
			\draw[->,>=stealth] (2,0.5) -- (2,0.95);
			\draw[->,>=stealth] (2,1.8) to node[right] {$y$} (2,2.45);
			\draw[->,>=stealth] (2,3.3) -- (2,3.75);
			\node at (2,0.25) {\small $x$};
			\node at (2,4) {\small $y'$};
			\node[color=myorange] (R) at (1,0.25) {\small $r$};
			\node[color=myorange] (Rt) at (0.45,1.35) {\small $\tilde{r}$};
			\begin{knot}
				\strand [thick, myorange, looseness=1.2,->,>=stealth]
				(1,0.4) to[out=up, in=left] (1.25,0.6)
				to[out=right, in=down] (1.5,1.05);
			\end{knot}
			\begin{knot}
				\strand [thick, myorange, looseness=1.2,->,>=stealth]
				(0.85,0.3) to[out=left, in=down] (0.45,1.1);
			\end{knot}
			\begin{knot}
				\strand [thick, myorange, looseness=1.2,->,>=stealth]
				(0.45,1.6) to[out=up, in=left] (0.95,2.1)
				to[out=right, in=down] (1.5,2.45);
			\end{knot}
			\begin{scope}[xshift=4.75cm, yshift=1.75cm]
				\begin{knot}
					\strand [thick, draw=myblue!50, fill=myblue!10, looseness=1]
					(-0.8,-0.1) 
					to [out=left,in=right] (-1.2,-0.5)
					to [out=left,in=up] (-1.4,-0.9)
					to [out=down, in=left] (-0.6,-0.7)
					to [out=right, in=down] (-0.2,-0.3)
					to [out=up, in=right] (-0.8,-0.1);
				\end{knot}
				\node[color=myblue] at (-0.65,-0.4) {\small $F$};
			\end{scope}
		\end{tikzpicture}
		\caption{\label{fig:subfig-touched} Different---equally valid---choice for the untouched region $F$. The relation between $r$ and $\tilde{r}$ is not constrained, so the output of the composed channel, $y'=y\oplus\tilde{r}=x\oplus r\oplus\tilde{r}$, can be a random bit.}
	\end{subfigure}%
	\caption{\label{fig:untouchedregion}\textbf{Different choices for the untouched region $\boldsymbol{F}$.} While the two individual channels that are composed stay the same, the choice of the untouched region influences which composed channels are possible. In (a), the composed channel is close to the identity channel, whereas in (b) it can also output a random bit.}
\end{figure}

\begin{exmp}
	The choice of the untouched region $F$ in \cref{def:channelspecI} influences the behaviour of the channel. This becomes particularly apparent when composing channels. To illustrate this, we again consider the channel from \cref{ex:binaryaddition}, which adds a random bit to the input bit:
		\begin{align}
			\mathcal{C}: X&\to Y\\
			x&\mapsto x\oplus r.
		\end{align}
	
	Suppose we are in the situation of \cref{fig:subfig-oner}, where the channel is composed with itself, but take into account that the random bit has to be stored until the second instance of the channel uses it. The first instance uses $r$, while the second one uses a copy $\tilde{r}$ of $r$ that has been kept in a memory. The composed channel is then $x\mapsto x\oplus r\oplus\tilde{r}$. Since any realistic memory is subject to noise, we assume that $\tilde{r}\neq r$ with a small probability $\delta>0$.\footnote{For a noiseless copy ($\delta=0$), $r\oplus\tilde{r}$ has a definite value in every state that leaves $r$ and $\tilde{r}$ untouched. Since the output depends on $r\oplus\tilde{r}$, no such state satisfies the full-rank condition in \cref{def:channelspecI}, and the specification is empty.} Which maps the channel specification contains now depends on the choice of the untouched region. As discussed in \cref{rem:QITchannel}, the standard choice is the complement of the future causal cone of the input system $X$, i.e., $F=(X^+)^c$. If $r$ and $\tilde{r}$ are both located in this region, their joint state is the one given by the panorama state $\rho_P$, so they differ with probability $\delta$. The specification then contains a single map, which flips the input with probability $\delta$ and is therefore close to the identity channel (see \cref{fig:subfig-untouched}).
	
	However, it is possible to choose $F$ differently, since the definition of a channel does not explicitly forbid modifications in other regions. For example, one could choose $F$ to be a spacetime region that is unrelated to any of the systems involved, as depicted in \cref{fig:subfig-touched}. The relation between $r$ and $\tilde{r}$ is then not constrained, which covers, for example, additional noise that affects the memory. In this case, the specification contains the maps that flip the input with probability $q$ for every $0<q<1$. In particular, for $q=\frac{1}{2}$ the output is a uniformly random bit.
\end{exmp}

\section{Application: Randomness generation}
\label{sec:randomness}

With the structures we have introduced so far, we can construct the first cryptographic primitive within the framework---randomness. In existing treatments of randomness generation, a standard measure of randomness is the (smooth) min-entropy $H_\mathrm{min}(R|E)_\rho$ (or $H^\varepsilon_\mathrm{min}(R|E)_\rho$)~\cite{Renner2005}, which quantifies the probability of guessing $R$ from $E$~\cite{Koenig2009}. It is evaluated for a state $\rho_{RE}$ describing the systems $R$ and $E$ simultaneously, both for randomness from trusted devices (see, for example, \cite{Frauchiger2013}) and for device-independent randomness generation \cite{Colbeck2006,Colbeck2011,Pironio2010,Vazirani2012,Miller2016,Acin2016,Bierhorst2018,ArnonFriedman2019,Liu2021,Kavuri2025}. Such a description requires the region $E$ to be confined to a single time slice $\Sigma$ to ensure the existence of the quantum state (see the green line in \cref{fig:overview-randomness}). 

If the world evolved unitarily, the state on $\Sigma$ would contain all information an adversary has accumulated in the past (everything in region $E$), since information cannot be lost. However, in a world that evolves unitarily, there can never be anything new in an information-theoretic sense---in particular, the generation of a new random bit is impossible. As a simple illustration, imagine Alice flips a coin using a quantum random-number generator. We would like to say that, after the protocol, the outcome is random because Eve cannot predict it. However, if the global evolution of the universe is assumed to be unitary, then the final state is completely determined by the initial state. The bit produced by the generator is therefore not new information on the level of the global state, but rather information that has become accessible to Alice. The relevant question is thus no longer whether the bit exists in the global state, but rather which parts of this information are accessible to Eve. Consequently, the common assumption that ``$E$ contains everything except $R$'' becomes untenable. Before we can speak of Eve's knowledge, we must specify which information is actually available to her. Any cryptographic notion of randomness therefore requires an explicit restriction on the information available to the adversary.

The panorama framework provides a way to make such assumptions explicit by modelling information directly at the level of spacetime regions. In this section, we apply this framework to first provide a definition of randomness, and then show that a simple protocol based on the CNOT gate produces randomness according to this definition.

\begin{table}[t]
	\begin{mdframed}[style=MyFrame]
		{\large \textsf{Protocol: Randomness Generation}}
		\begin{enumerate}
			\item \textbf{State preparation:} A state preparation device prepares the quantum system $QA$ in the state $\ket{\psi}_{QA}=\frac{1}{\sqrt{2}}(\ket{0}_Q+\ket{1}_Q)\otimes\ket{0}_A$.
			\item \textbf{Manipulation:} A CNOT gate $\mathsf{CNOT}:QA\to R'R$ is applied to $Q$ as the control qubit and $A$ as the target qubit, resulting in the state $\ket{\Phi^+}_{R'R}=\frac{1}{\sqrt{2}}(\ket{00}_{R'R}+\ket{11}_{R'R})$.
			\item \textbf{Obtaining randomness:} The system $R'$ is traced out, leaving the system $R$ in the state $\rho_R=\overline{\mathrm{id}}_R$.
		\end{enumerate}
	\end{mdframed}
	\vspace*{-1\baselineskip}
	\caption{\label{tab:randomnessprotocol}\textbf{A simple protocol for randomness generation.}}
\end{table}

\begin{defn}[Randomness]
	\label{def:randomness}
	A system $R\in\Delta$ is called random with respect to a trigger event $T\subseteq\mathcal{T}$ with $R\subseteq T^+$ if it is maximally mixed and independent (according to \cref{def:independent}) of $E\coloneqq\left(T^+\right)^c$, i.e., everything outside the future causal cone of $T$. This means that there exist representations $R^\leftarrow$ and $E^\leftarrow$ of $R$ and $E$, respectively, such that 
	\begin{equation}
		\label{eq:randomness}
		\rho_{R^\leftarrow E^\leftarrow}=\rho_{R^\leftarrow}\otimes\rho_{E^\leftarrow},
	\end{equation}
	and $\rho_{R}=\overline{\mathrm{id}}_{R}$, where $\overline{\mathrm{id}}_{R}$ is the maximally mixed state.
\end{defn}

This definition adapts the notion of true randomness of~\cite[Definition~1]{Frauchiger2013}, which is stated there for classical variables and with an error parameter $\varepsilon$ (cf.\ \cref{def:epsilonrandom}), to our framework.

\begin{defn}[State preparation device]
	\label{def:stateprep} 
	An admissible region $D\in\Delta$ is said to be prepared by a state preparation device if $D$ is IT-disjoint from its strict past causal cone $D^-\setminus D$ and $\trext{D}(\rho_P)=\ketbra{\psi}{\psi}$ for some fixed pure state $\ket{\psi}$.
\end{defn}

\begin{rem}
	\label{rem:stateprep}
	\Cref{def:stateprep} is the only place in the framework where IT-disjointness is postulated rather than derived (for spacelike separated regions, it follows from \cref{lem:unitarydisjoint} if one of them is admissible with a unitary representation). The assumption captures that the device produces information that was not available anywhere in the past of $D$. It is usually made implicitly: in conventional quantum information theory, a prepared system is described by a new tensor factor of the global Hilbert space, in a pure state and hence uncorrelated with all other systems.
	
	This is where the model departs from a world in which every system evolves unitarily from its past: the output of a non-constant channel, in particular of a unitary one, is never IT-disjoint from its input (\cref{lem:ITdisjointconstant}). The assumption cannot be dropped in \cref{thm:protocolrandom} below: if an input of the protocol considered there were obtained by a unitary gate from a system at an earlier point outside $T^+$, the output would not be random with respect to $T$, even if that system is in a pure state. The trigger event thus has to precede the preparation of every system on which the output depends.
\end{rem}

A simple protocol for randomness generation which uses a device that can prepare pure states and a CNOT gate is described in \cref{tab:randomnessprotocol} and visualised in \cref{fig:randomnessgen}. All systems in this protocol ($A$, $Q$, $R$, and $R'$) are qubit systems. The input systems $Q$ and $A$ are located at two spacelike separated spacetime points, so that $QA\in\Xi$ and hence $QA\in\Delta$ by \cref{con:0}. The same holds for the output systems $R'$ and $R$, which lie in the future of $Q$ and $A$. We model the CNOT gate as a channel specification, i.e., we assume that $\mathsf{CNOT}_{QA\to R'R}\in\mathfrak{C}_{QA\to R'R|F}$ for some untouched region $F$ that does not overlap $QA$.\footnote{To see that these assumptions can be satisfied, take $\mathcal{H}_P=Q^\leftarrow\otimes A^\leftarrow$ with $\rho_P=\ketbra{+0}{+0}$, let $\ext{Q}$ and $\ext{A}$ move the respective qubit out and replace it by the maximally mixed state, as in \cref{ex:twoqubitunitary}, and define $\ext{R'}$ and $\ext{R}$ in the same way with respect to the factorisation $Q^\leftarrow A^\leftarrow=I\otimes J$ given by $\ket{i}_I\ket{j}_J\coloneqq\mathsf{CNOT}\ket{i}\ket{j}$, in analogy to \cref{app:cond4}. Then $\ext{R'}$ and $\ext{R}$ commute, whereas $\ext{Q}$ and $\ext{A}$ commute with neither of them, so that \cref{con:3,con:0,con:1} hold, and $\trext{R'R}=\mathsf{CNOT}\circ\mathcal{I}_{Q^\leftarrow A^\leftarrow\to QA}$. The state $\smash{\Omega_{Q^\leftarrow A^\leftarrow\tilde{R}}}$ controls $QA$ and has full support on $P$, which is a representation of $QA\cup R'R$, so that $\mathsf{CNOT}\in\mathfrak{C}_{QA\to R'R|\emptyset}$. Further spacetime points, for example points in the past of $Q$ and $A$ or points that are spacelike separated from the protocol, can be added to this model by giving each of them its own register in $\mathcal{H}_P$.} We can now show that this protocol generates randomness according to the above definition:

\begin{thm}
	\label{thm:protocolrandom}
	Suppose that $QA$ is prepared by a state preparation device (\cref{def:stateprep}), that $R'$ and $R$ lie in the future of $Q$ and $A$, and that $\mathsf{CNOT}_{QA\to R'R}\in\mathfrak{C}_{QA\to R'R|F}$ for some untouched region $F$. Then the protocol in \cref{tab:randomnessprotocol} generates randomness according to \cref{def:randomness} with respect to any trigger event $T\subseteq\mathcal{T}$	satisfying $QA\subseteq T^+$. 
\end{thm}

\begin{rem}
	The condition $QA\subseteq T^+$ is what the proof uses, and it is meaningful for arbitrary regions $Q$ and $A$. The simpler condition $\emptyset\neq T\subseteq Q^-\cap A^-$ implies it because $Q$ and $A$ are single spacetime points here: it guarantees that every $t\in T$ precedes some point of each of $Q$ and $A$, which, since $Q$ and $A$ each consist of a single point, means all of $QA$ lies in $T^+$. For extended input regions the two conditions differ, and $QA\subseteq T^+$ is the one to use. 
\end{rem}

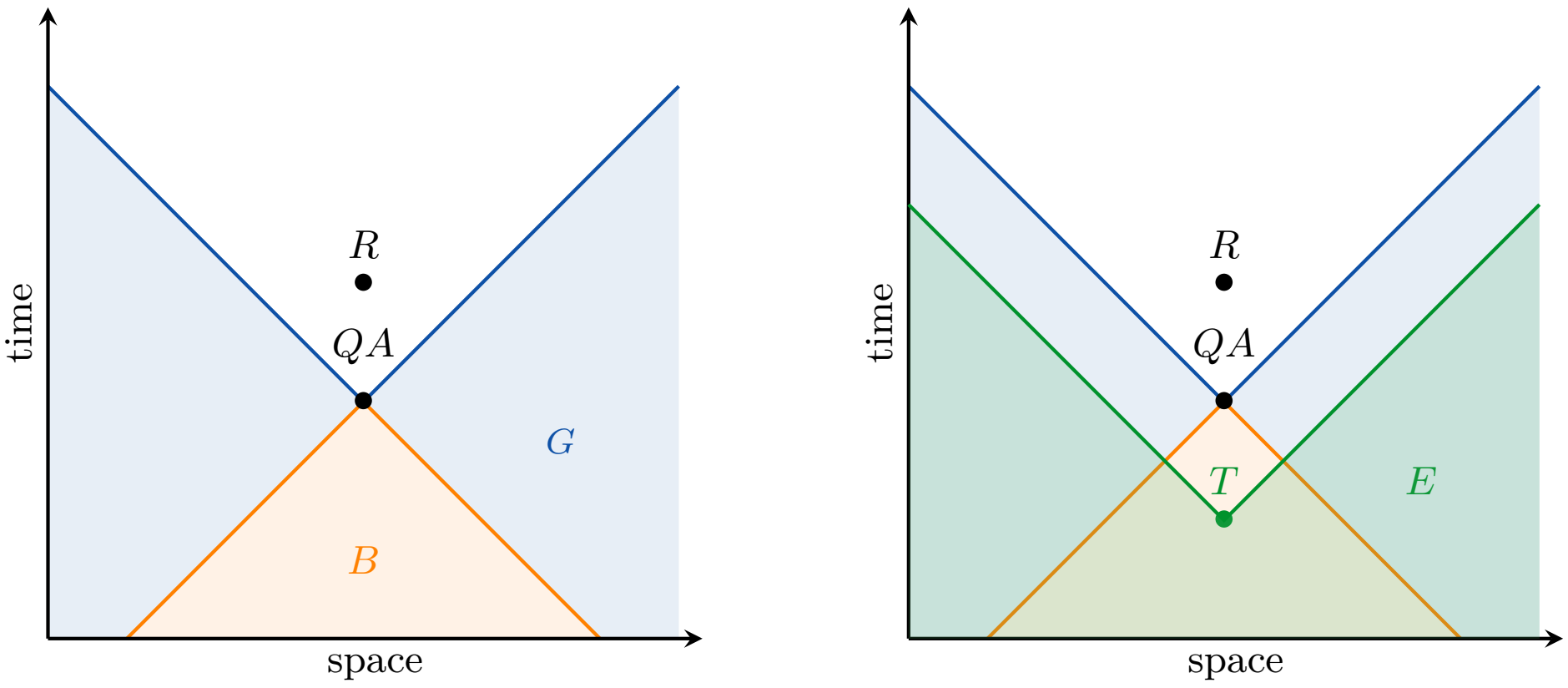
\begin{figure}[t]
	\centering
	\begin{tikzpicture}[scale=1.25]
		\draw[fill=myblue!10,draw=none] (-4.25,0.5) -- (-2.75,2) -- (-4.75,4) -- (-4.75,0.5) -- cycle;
		\draw[fill=myblue!10,draw=none] (-1.25,0.5) -- (-2.75,2) -- (-0.75,4) -- (-0.75,0.5) -- cycle;
		\draw[fill=myorange!10,draw=none] (-4.25,0.5) -- (-2.75,2) -- (-1.25,0.5) -- cycle;
		\node[myblue] at (-1.5,1.75) {\footnotesize $G$};
		\node[myorange] at (-2.75,1) {\small $B$};
		\draw [thick,myorange] (-4.25,0.5) -- (-2.75,2);
		\draw [thick,myblue] (-2.75,2) -- (-0.75,4);
		\draw [thick,myorange] (-1.25,0.5) -- (-2.75,2);
		\draw [thick,myblue] (-2.75,2) -- (-4.75,4);
		\draw[->,>=stealth,thick] (-4.75,0.5) to node[below] {\small space} (-0.6,0.5);
		\draw[->,>=stealth,thick] (-4.75,0.5) to node[above,rotate=90] {\small time} (-4.75,4.5);	
		\node (A) at (-2.75,2) {\color{black}$\bullet$};
		\node at (-2.75,2.35) {\small\color{black} $QA$};
		\node (A) at (-2.75,2.75) {\color{black}$\bullet$};
		\node at (-2.75,3) {\small\color{black} $R$};
	\end{tikzpicture}\hspace{30pt}
	\begin{tikzpicture}[scale=1.25]
		\draw[fill=myblue!10,draw=none] (-4.25,0.5) -- (-2.75,2) -- (-4.75,4) -- (-4.75,0.5) -- cycle;
		\draw[fill=myblue!10,draw=none] (-1.25,0.5) -- (-2.75,2) -- (-0.75,4) -- (-0.75,0.5) -- cycle;
		\draw[fill=myorange!10,draw=none] (-4.25,0.5) -- (-2.75,2) -- (-1.25,0.5) -- cycle;
		\draw [thick,myorange] (-4.25,0.5) -- (-2.75,2);
		\draw [thick,myblue] (-2.75,2) -- (-0.75,4);
		\draw [thick,myorange] (-1.25,0.5) -- (-2.75,2);
		\draw [thick,myblue] (-2.75,2) -- (-4.75,4);
		\draw[->,>=stealth,thick] (-4.75,0.5) to node[below] {\small space} (-0.6,0.5);
		\draw[->,>=stealth,thick] (-4.75,0.5) to node[above,rotate=90] {\small time} (-4.75,4.5);	
		\node (A) at (-2.75,2) {\color{black}$\bullet$};
		\node at (-2.75,2.35) {\small\color{black} $QA$};
		\node[mygreen] (T) at (-2.75,1.25) {$\bullet$};
		\node[mygreen] at (-2.75,1.5) {\small $T$};
		\node[mygreen] at (-1.5,1.5) {\small $E$};
		\draw[fill=mygreen!70, opacity=0.2,draw=none] (-4.75,0.5) -- (-4.75,3.25) -- (-2.75,1.25) -- (-0.75,3.25) -- (-0.75,0.5) -- cycle;
		\draw[thick,mygreen] (-4.75,3.25) -- (-2.75,1.25) -- (-0.75,3.25);
		\node (A) at (-2.75,2.75) {\color{black}$\bullet$};
		\node at (-2.75,3) {\small\color{black} $R$};
	\end{tikzpicture}
	\caption{\label{fig:randomnesslightcones}\textbf{Causal cones.} Left: The regions $B$ and $G$ together form the region outside the future causal cone of $QA$. Right: The trigger event $T$ has to be chosen such that $E=\left(T^+\right)^c$ lies in the region $BG$.}
\end{figure}

\begin{proof}
	The proof consists of two parts, showing \emph{correctness} of the protocol (i.e., that it outputs the desired state) and \emph{secrecy} (i.e., that the output is independent of a potential adversary's knowledge).
	\vspace{10pt}
	
	\textbf{Part I: Correctness.}
	In the world model, $\rho_R=\trext{R}(\rho_P)=\tr_{R'}\circ\trext{R'R}(\rho_P)$ by \cref{rem:subregionfactor}, and since $\mathsf{CNOT}\in\mathfrak{C}_{QA\to R'R|F}$, \cref{cor:unitaryspec} gives $\trext{R'R}=\mathsf{CNOT}\circ\trext{QA}$. Hence $\rho_R$ is obtained by applying the circuit to the prepared state $\rho_{QA}=\trext{QA}(\rho_P)=\ketbra{+0}{+0}$: 
	\begin{align}
		\rho_{R}&=\tr_{R'}\circ\mathsf{CNOT}\left(\frac{1}{2}\left(\ket{0}_Q+\ket{1}_Q\right)\left(\bra{0}_Q+\bra{1}_Q\right)\otimes\ketbra{0}{0}_A\right)\\
		&=\tr_{R'}\left(\frac{1}{2}\left(\ket{00}_{R'R}+\ket{11}_{R'R}\right)\left(\bra{00}_{R'R}+\bra{11}_{R'R}\right)\right)\\
		&=\frac{1}{2}\left(\ketbra{0}{0}_R+\ketbra{1}{1}_R\right)\\
		&=\overline{\mathrm{id}}_R.
	\end{align}

	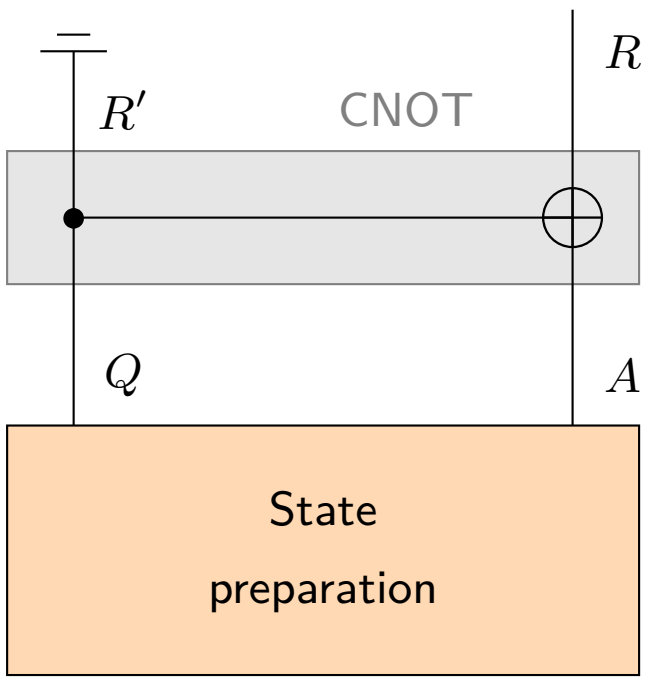
\begin{figure}[t]
		\centering
		\begin{tikzpicture}[scale=1.1]
			\draw[fill=myorange!30, draw=black] (0.6,0) rectangle (4.4,1.5);
			\node at (2.5,1) {\small \textsf{State}};
			\node at (2.5,0.5) {\small \textsf{preparation}};
			\draw[fill=gray!20,draw=gray] (0.6,2.35) rectangle (4.4,3.15);
			\node[color=gray] at (3,3.4) {\small $\mathsf{CNOT}$};
			\draw (1,1.5) -- (1,3.75);
			\draw (4,1.5) -- (4,4);
			\draw (0.8,3.75) -- (1.2,3.75);
			\draw (0.9,3.85) -- (1.1,3.85);
			\draw (1,2.75) -- (4,2.75);
			\node at (1,2.7) {\LARGE \textbullet};
			\node at (4,2.75) {\LARGE $\oplus$};
			\node at (1.3,1.8) {\small \color{black} $Q$};
			\node at (4.3,1.8) {\small \color{black} $A$};
			\node at (1.3,3.4) {\small $R'$};
			\node at (4.3, 3.75) {\small $R$};
		\end{tikzpicture}
		\caption{\label{fig:randomnessgen}\textbf{Randomness generation protocol.} A state preparation device prepares quantum systems $Q$ and $A$ in the states $\frac{1}{\sqrt{2}}(\ket{0}_Q+\ket{1}_Q)$ and $\ket{0}_A$, respectively. Applying a CNOT gate (where $Q$ is the control and $A$ is the target qubit) yields the state $\ket{\Phi^+}_{R'R}=\frac{1}{\sqrt{2}}(\ket{00}_{R'R}+\ket{11}_{R'R})$, and tracing out system $R'$ results in the state $\rho_R=\PTr{R'}{\ketbra{\Phi^+}{\Phi^+}_{R'R}}=\mixed{R}$.}
	\end{figure}
	
	\textbf{Part II: Secrecy.}
	Note that $R\subseteq T^+$, as required in \cref{def:randomness}, because $R$ lies in the future of $QA$ and $QA\subseteq T^+$.
	Second, we have to show that \cref{eq:randomness} holds.
	To this end, we need to find suitable representations of $R$ and of $E=(T^+)^c$ (see \cref{fig:randomnesslightcones}). Denote by $B\coloneqq (QA)^-\setminus QA$ the strict past causal cone of the input systems $QA$ and by $G\coloneqq\mathrm{Cone}(QA)^c$ everything outside the future \emph{and} past causal cones of $QA$. From \cref{def:stateprep} we know that $QA$ and $B$ are IT-disjoint, i.e., there exist representations $(QA)^\leftarrow$ and $B^\leftarrow$ of $QA$ and $B$, respectively, such that 
		\begin{equation}
			\mathcal{H}_P=(QA)^\leftarrow\otimes B^\leftarrow\otimes\mathcal{H}_{\mathrm{Rest}}.
		\end{equation}
	Because $QA$ is the input to a unitary channel, we furthermore know from \cref{lem:fullsupport} that there exists a state $\tilde{\rho}_{P\tilde{R}}$ that controls $QA$ and has full support on $P$. Consequently, \cref{lem:unitaryext} implies that there exists a minimal representation $(QA)_\mathrm{min}^\leftarrow$ of $QA$. By the definition of a minimal representation, $(QA)^\leftarrow=(QA)_\mathrm{min}^\leftarrow\otimes(QA)^\leftarrow_{\mathrm{Rest}}$ as subsystems of $\mathcal{H}_P$, and thus
	\begin{equation}
		\mathcal{H}_P=(QA)_\mathrm{min}^\leftarrow\otimes B^\leftarrow\otimes\mathcal{H}'_{\mathrm{Rest}},
	\end{equation}
	where $\mathcal{H}'_{\mathrm{Rest}}\coloneqq(QA)^\leftarrow_{\mathrm{Rest}}\otimes\mathcal{H}_{\mathrm{Rest}}$.
	 In addition, $G$ is by definition the set of points not causally related to $QA$, so the two regions are spacelike separated, and \cref{thm:excon4} implies that $\ext{QA}$ commutes with $\ext{G_j}$ for every $G_j\in\Delta_G$. Since $(QA)_\mathrm{min}^\leftarrow$ is a unitary representation of $QA$ by \cref{lem:unitaryext}, \cref{lem:unitarydisjoint} shows that $[(QA)_\mathrm{min}^\leftarrow]^c$ is a representation of $G$. It is also a representation of $B$: by the factorisation above, $B^\leftarrow$ is a tensor factor of $[(QA)_\mathrm{min}^\leftarrow]^c$, and representations are closed under enlargement (\cref{lem:repclosed}). Hence, $[(QA)_\mathrm{min}^\leftarrow]^c$ is a representation of both $B$ and $G$, so according to \cref{lem:jointrep} it is also a representation of $BG$. Since the panorama space factorises as
 		\begin{equation}
 			\mathcal{H}_P=(QA)_\mathrm{min}^\leftarrow\otimes[(QA)_\mathrm{min}^\leftarrow]^c,
 		\end{equation}
 	$QA$ and $BG$ are IT-disjoint.
		
	Next, recall that the CNOT gate is modelled as a channel specification $\mathfrak{C}_{QA\to R'R|F}$ with $F\cap QA=\emptyset$.
	Using \cref{lem:fact2} and the fact that $R'R$ are the outputs of a unitary channel with input systems $Q$ and $A$, it follows that $(QA)_\mathrm{min}^\leftarrow$ is also a representation of $R'R$ and hence of $R$.
	By assumption, $QA\subseteq T^+$, and hence $(QA)^+\subseteq T^+$ by transitivity of $\prec$. Taking complements gives
		\begin{equation}
			E=(T^+)^c\subseteq\big((QA)^+\big)^c=B\cup G .
		\end{equation}
	Since $[(QA)_\mathrm{min}^\leftarrow]^c$ is a representation of $BG$, it is by \cref{lem:repshrink} also a representation of $E$.
	
	We thus find that $R$ and $E$ are IT-disjoint with representations $R^\leftarrow\coloneqq({Q}{A})^\leftarrow_\mathrm{min}$ and $E^\leftarrow\coloneqq[(QA)_\mathrm{min}^\leftarrow]^c$.
	Since $\rho_{QA}$ is a two-qubit state with $\rho_{QA}=\ketbra{+}{+}_Q\otimes\ketbra{0}{0}_A$ (i.e., a pure state) and $\overline{\mathrm{ext}}_{QA}$ is unitary on $(QA)_\mathrm{min}^\leftarrow$, the preimage of $\rho_{QA}$ under $\overline{\mathrm{ext}}_{QA}$ must also be a pure two-qubit state on $(QA)_\mathrm{min}^\leftarrow$. 	Since a state with a pure marginal factorises across the corresponding cut, this yields
	\begin{equation}
		\rho_{(QA)_\mathrm{min}^\leftarrow E^\leftarrow}=\rho_{(QA)_\mathrm{min}^\leftarrow}\otimes\rho_{E^\leftarrow},
	\end{equation}
	which proves the statement.
\end{proof}

In practical applications we require a notion of almost perfect randomness. For cryptographic keys, such a notion is well established. In quantum key distribution (QKD), the secrecy of a key $K$ is quantified by how close it is to an ideal key, i.e., one that is uniformly random and independent of everything the adversary holds. Writing $E$ for the adversary's system and $\rho_{KE}$ for the joint state of key and adversary at the end of the protocol, the standard criterion reads (for protocols that do not abort)~\cite[Eq.~(7)]{Portmann2022}
\begin{equation}
	\label{eq:qkdcriterion}
	D(\rho_{KE},\overline{\mathrm{id}}_K\otimes\rho_E)\le\varepsilon .
\end{equation}
The trace distance $D$ bounds the advantage that any observer has in distinguishing the real situation from the ideal one, where the adversary's state $\rho_E$ is left unchanged. This criterion refers to a single joint state, which exists in QKD because key and adversary's system coexist at one time.

To obtain an analogous notion for spacetime regions, which in general do not admit a joint state, we make use of the concept of the $\varepsilon$-ball of worlds introduced in \cref{def:epsilonball}:

\begin{defn}[$\varepsilon$-randomness]
	\label{def:epsilonrandom}
	Let $T\subseteq\mathcal{T}$ be a trigger event and let $E\coloneqq\left(T^+\right)^c$ be the region outside its future causal cone, as in \cref{def:randomness}. A system $R\in\Delta$ in the world model $\mathbb{W}$ is called $\varepsilon$-random with respect to $T$ if there exists a world model $\mathbb{W}'\in\mathcal{B}_\mathfrak{U}^\varepsilon(\mathbb{W})$ with $\mathfrak{U}\coloneqq\Delta_{E}$ such that, in $\mathbb{W}'$, $R$ is random with respect to $T$ in the sense of \cref{def:randomness}. Here, $\Delta_{E}$ denotes the set of admissible regions contained in $E$ (see \cref{def:admissibleset}).
\end{defn}

In this definition, $R$ plays the role of the key $K$, and the region $E$ that of the adversary's system, which is why we denote both by the same letter. The ideal world $\mathbb{W}'$ replaces $R$ by perfect randomness, and, since the adversary's state is left unchanged in the QKD criterion~\cref{eq:qkdcriterion}, the admissible subregions of $E$ have the same states as in $\mathbb{W}$.\footnote{If one drops this requirement, i.e., chooses $\mathfrak{U}=\emptyset$, the ideal world may also modify these states. This corresponds to the alternative criterion $\min_{\sigma_E}D(\rho_{KE},\overline{\mathrm{id}}_K\otimes\sigma_E)\le\varepsilon$, in which the adversary's system may be replaced by an arbitrary state~\cite[Eq.~(17)]{Portmann2022}. In the standard single-time setting, the two criteria are equivalent up to a factor of~2 in $\varepsilon$. However, it is not known whether the parameters $\varepsilon$ of several keys that satisfy the alternative criterion add up when the keys are used together~\cite[Sec.~III.C.5]{Portmann2022}.} Wherever a joint state exists, the QKD criterion is recovered: for every $E'\in\Delta_E$ such that $R\cup E'$ is admissible, \cref{def:epsilonrandom} implies $D(\rho_{RE'},\overline{\mathrm{id}}_R\otimes\rho_{E'})\le\varepsilon$ (by \cref{lem:consistency}, applied to $\mathbb{W}'$, and the monotonicity of the trace distance).

In QKD, the criterion~\cref{eq:qkdcriterion}, together with a correctness condition, implies composable security~\cite[Sec.~III.B]{Portmann2022}, i.e., the security guarantee remains valid when the key is used as an input to other protocols, with the failure probabilities $\varepsilon$ adding up. This requires that the adversary's system comprises everything that is not controlled by the protocol, including other information held by the honest parties, such as other keys. \Cref{def:epsilonrandom} accounts for this in the comparison between the real and the ideal world, which refers to the panorama states as a whole and hence also to the joint state of $R$ with systems that are not part of $E$. Consequently, the state of every admissible region, and hence the output of any protocol in which $R$ is used, differs between the two worlds by at most $\varepsilon$ in trace distance, so that the failure probabilities add up in the same way. This does not mean that $R$ is independent of the systems that are not part of $E$: those in $T^+$, such as $R'$ in the protocol of \cref{tab:randomnessprotocol}, may be correlated with $R$ even in the ideal world.

\section{Discussion and outlook}
\label{sec:outlook}

In this paper, we have developed a framework for associating quantum information with spacetime regions in a general setting. Its central idea is to separate the information content of a physical scenario from its localisation: the former is carried by a single global state, the panorama state $\rho_P$, and the latter is encoded in a family of extraction maps that specify, for each admissible region, which part of that global information is accessible from it. The relation between the two is constrained by a small set of consistency conditions, which ensure that the extraction maps respect the causal structure of the underlying spacetime.

The pay-off of this separation is that questions about spacetime regions become questions about subsystems of one Hilbert space, the panorama space $\mathcal{H}_P$. Every region $A$, including those that admit no quantum-state description of their own (such as a system considered at two different times), possesses a representation $A^\leftarrow$ in the panorama space, and this representation always carries a well-defined quantum state. Correlations, or their absence (independence),
between two regions $A$ and $B$ can therefore be defined at the level of representations (\cref{def:independent}), even where the corresponding joint state $\rho_{AB}$ does not exist. The standard machinery of quantum information theory applies to these representations without modification, while the spacetime structure is retained in the constraints on the extraction maps rather than discarded. \cref{lem:consistency} makes the relation precise in the regime where both descriptions are available: when a joint state does exist, independence of the representations reproduces the usual factorisation $\rho_{AB}=\rho_A\otimes\rho_B$. The causal structure is retained as well: by \cref{thm:nosignalling}, a channel specification cannot transmit information between disjoint regions whose extraction maps commute, in particular between spacelike separated regions.

Randomness generation illustrates what this makes possible. The intuitive requirement, namely that a random value be unpredictable from anything that could have preceded it, refers to the region outside a causal cone, which is precisely the kind of region that admits no quantum state. Conventional formulations sidestep this by restricting the adversary to a single time slice, which, as discussed in \cref{sec:randomness}, can be problematic. The reason is that, in a unitarily evolving world, nothing new is ever created at the level of the global state. Hence, if the adversary is assumed to hold everything outside the system $R$ that contains the randomness, no system can be random to begin with, since its outcome is already fixed by the initial state. Accordingly, some restriction on the adversary's information must be made explicit. Our framework supplies the language for doing so through \cref{def:randomness}. Furthermore, \cref{thm:protocolrandom} shows that a simple protocol based on a state preparation device and a CNOT gate satisfies the resulting definition.

\subsection{Connection to algebraic quantum field theory}
\label{sec:aqft}

We now relate the framework to existing work. Its closest relative is algebraic quantum field theory (AQFT) in the sense of Haag and Kastler~\cite{Haag1964,Haag1996}.  The comparison shows which features of our construction are standard and which are new.

In AQFT, every spacetime region $\mathcal{O}$ is assigned an algebra $\mathfrak{A}(\mathcal{O})$ of observables localised in $\mathcal{O}$. These algebras satisfy isotony, i.e., $\mathcal{O}_1\subseteq\mathcal{O}_2$ implies $\mathfrak{A}(\mathcal{O}_1)\subseteq\mathfrak{A}(\mathcal{O}_2)$, and Einstein causality, i.e., the algebras of spacelike separated regions commute. A state is a positive normalised functional on the global algebra.

Our framework shares this architecture. The panorama state plays the role of the global state. The extraction maps assign to each admissible region the information localised in it. \Cref{con:3,con:1} form the state-side analogue of isotony via \cref{rem:subregionfactor}: information extracted from a subregion can be obtained by processing the information extracted from the larger region. \Cref{thm:excon4} is the analogue of Einstein causality, stating that the extraction maps of spacelike separated regions commute. Its operational content is \cref{thm:nosignalling}: no channel specification can signal from a region to a disjoint one whose extraction map commutes with it.

Neither framework postulates that spacelike separated regions correspond to separate tensor factors. In AQFT, this does not follow from Einstein causality: If the algebra of a region is a type~I factor, as in quantum mechanics, it is a tensor factor of the Hilbert space, with its commutant as the complementary factor. Local algebras in QFT, however, are typically of type~III and therefore not tensor factors~\cite{Buchholz1987,Yngvason2005}. The relevant property is the \emph{split property}~\cite{Buchholz1974,Doplicher1984}, which asserts, for spacelike separated regions $\mathcal{O}_1,\mathcal{O}_2$ at a positive distance, one of which is bounded, the existence of a type I factor $N$ with $\mathfrak{A}(\mathcal{O}_1)\subseteq N\subseteq\mathfrak{A}(\mathcal{O}_2)'$. It holds in many models, but is not implied by the axioms~\cite{Doplicher1984,Buchholz1986}. In gauge theories and gravity, the decomposition into local subsystems faces further obstructions, since physical observables have to be dressed to be gauge or diffeomorphism invariant~\cite{Giddings2015,Donnelly2016,Donnelly2016a,Donnelly2017}. In our framework, the counterpart of the split property is IT-disjointness. It holds as soon as one of the two regions is admissible and has a unitary representation, as shown in \cref{lem:unitarydisjoint}. The information about that region then forms a full matrix algebra, which is a tensor factor of the panorama space, and everything accessible from a disjoint region whose extraction maps commute with that of the first region lies in the complementary factor. In general, however, IT-disjointness can fail: in \cref{ex:classicalinfo} and \cref{app:cond4}, the obstruction is information that is shared classically between the two regions. As in AQFT, the factorisation is thus not an axiom but a property that holds under additional conditions~\cite{Summers1990,Werner1987}.

Beyond this shared architecture, the two frameworks differ in three respects: how a state is represented, how inputs by agents are described, and what the global object describes.
The first and most important difference lies in how a state is represented. In AQFT, a state is specified by the expectation values it assigns to the local observables, i.e., by its correlation functions. The results of~\cite{Hausmann2026} suggest that probability representations in terms of local observables are not topologically robust.\footnote{This non-robustness can be stated as a topological property if the dimension is unbounded. It is already present in finite dimensions, where it appears as a dimension-dependent factor~\cite{Hausmann2026}.} Two states whose correlation functions with respect to local observables are close need not be close in trace distance. The trace distance, however, is the operationally relevant measure of distinguishability. Hence approximate statements derived from correlation functions of local observables, such as the approximate independence of two regions, do not in general translate into statements about the underlying quantum information. For cryptographic tasks such as randomness generation, it is precisely this underlying information that matters. Our framework avoids the problem. It represents the global information by a density operator, the panorama state, and defines independence and closeness (\cref{def:distworld}) directly in terms of it.

The second difference is about inputs by agents. Our framework accommodates them through the channel specifications of \cref{def:channelspecI}. This is essential for incorporating measurements, whose settings, such as the measurement basis, are typically chosen by an agent. Proposals for a measurement theory in AQFT~\cite{Fewster2020,Fewster2023} model a measurement by coupling the system to a probe field, whose initial state is specified as part of the setup. Recent work also addresses the preparation of states by spacelike separated experimenters~\cite{Fewster2026}. In our framework, a channel specification is a set of maps, each of which is defined on all possible inputs. The choice of input made by an agent is thus an argument of these maps, not a parameter of the setup. A statement about a channel specification therefore covers every choice the agent could make, which is what the analysis of protocols requires.

Finally, the two formalisms also differ in what the global object describes. In AQFT, $\mathfrak{A}(\mathcal{O})$ consists of the observables physically localised in $\mathcal{O}$, and, as discussed above, these algebras are typically of type III and admit no density-operator description. The panorama space, by contrast, does not model the physical degrees of freedom of a region. It models the information that is available about them, and a representation $A^\leftarrow$ is a subsystem of that information rather than of the region itself. In any concrete protocol, this information is finite. The finite-dimensional setting of \cref{def:paw} is therefore natural, and the obstructions to a density-operator description that arise for local algebras do not apply.

\subsection{Relation to other approaches to information in spacetime}
\label{sec:otherapproaches}

Several approaches extend quantum information theory to systems at different times, as mentioned in the introduction. We compare them to our framework along four different lines of work.

\paragraph{Joint states over time.}
One approach to extending the formalism of conventional QIT aims at defining a state that describes a system at different times, as is done, for example, in~\cite{Fitzsimons2015} using pseudo-density matrices, in~\cite{Leifer2013} via quantum conditional states, or in~\cite{Cotler2018} using superdensity operators. Horsman et al.~\cite{Horsman2017} study the case in which this state is an operator on the tensor product of the single-time Hilbert spaces, constructed from the initial state and the channels between the times. They identify five natural requirements such a state should fulfil if it is to play a role similar to the conventional joint state in QIT: Hermiticity, preservation of probabilistic mixtures, the correct classical limit, the correct single-time marginals, and associativity of the composition over several time steps. They show that no construction satisfies all five. The construction for pseudo-density matrices~\cite{Fitzsimons2015} satisfies all but associativity, which holds only in restricted cases~\cite{Horsman2017}. As noted in~\cite{Fullwood2022}, the no-go result requires the construction to be defined, and the five requirements to hold, for arbitrary pairs of Hermitian operators. If one only considers the pairs that actually occur, i.e., an initial state together with a channel, all five are satisfied by the symmetrised (Jordan) product of the state and the Jamio\l kowski operator of the channel (the partial transpose of its Choi operator). For a single qubit, this operator coincides with the pseudo-density matrix~\cite{Horsman2017}. Note that positivity is not among the five requirements. In fact, this operator is in general not positive, so it is not a density operator. The construction based on quantum conditional states~\cite{Leifer2013} fails to preserve probabilistic mixtures and is not associative~\cite{Horsman2017}. Superdensity operators~\cite{Cotler2018} are density operators of probe systems with one $d^2$-dimensional space per time, and thus do not fall under the assumption of a single $d$-dimensional Hilbert space per time made in~\cite{Horsman2017}. 

In contrast to these approaches, our framework does \emph{not} aim to define a joint state of the system at several times. The panorama state is an ordinary density operator, and the non-standard aspects are in the extraction maps and the consistency conditions. A spacetime region has a joint quantum-state description only if it is admissible, and the union of two disjoint admissible regions is admissible if and only if their extraction maps commute (\cref{con:1}).

\paragraph{Information measures in (space-)time.}
Another line of work defines information measures for systems at different times, such as the space-time mutual information~\cite{Glorioso2024}, quantum mutual information in time~\cite{Wu2025}, spacetime entropies and mutual information obtained from superdensity operators~\cite{Cotler2018}, and an entropy for pseudo-density matrices~\cite{Fullwood2025,Fullwood2026}. These measures are formulated for a given scenario, i.e., an initial state and a time evolution between selected times, and the spacetime regions they refer to are subsystems at these times. They obtain correlations from how the system responds to probes coupled at these times, or from sequential measurements.

What these measures quantify is not the same as independence in our framework. For example, the space-time mutual information of two regions introduced in~\cite{Glorioso2024} vanishes only if the regions are neither correlated nor able to influence each other. In our framework, independence is a property of the \emph{information} held in two regions, which must be neither correlated nor shared. This is the notion of independence that usually appears in cryptographic applications. Moreover, some of these measures behave differently from their standard counterparts: the space-time mutual information~\cite{Glorioso2024} can be unbounded~\cite{Glorioso2024,Wu2025}, diverging for instance if a region in a pure state is mapped unitarily onto the other~\cite{Glorioso2024}, and the mutual information in time~\cite{Wu2025} is not monotone under local operations. For the entropy of pseudo-density matrices~\cite{Fullwood2026}, subadditivity has so far been proven only for two times and a single-qubit initial state, while a general operational meaning is still lacking. The spacetime entropies and mutual information obtained from superdensity operators~\cite{Cotler2018}, in contrast, are ordinary entropic quantities of a density operator on the probe systems and therefore inherit the standard properties. Their value, however, depends on the choice of the operator algebras that are probed at the selected times. Whether such measures can be expressed through extraction maps and the panorama state is an open question.

\paragraph{Higher-order quantum operations.}

Quantum combs~\cite{Chiribella2009} and process matrices~\cite{Oreshkov2012} are examples of higher-order quantum operations, which describe the correlations between operations performed at different times or in different laboratories. Each time step or laboratory is associated with an incoming and an outgoing Hilbert space, on which an agent can intervene. Neither formalism assigns a density operator to the information held in a spacetime region. Process matrices, in addition, assume neither a definite causal order nor a background spacetime. Our framework instead fixes a causal order and describes the information available in different regions, and operations by agents enter through channel specifications (\cref{def:channelspecI}).

\paragraph{Causal boxes.}
Causal boxes~\cite{Portmann2017} model information-processing systems through their input-output behaviour and are closed under composition: a network of causal boxes is again a causal box. They capture superpositions of causal structures as well as systems whose behaviour depends on time, and they provide a composable security framework for arbitrary quantum protocols, including relativistic ones. In their instantiation with Minkowski space~\cite{Vilasini2019}, messages are assigned a location in spacetime, and the signalling limit given by the speed of light constrains the attacks of dishonest agents. This has been used to analyse relativistic protocols such as coin flipping and bit commitment, leading to both constructions and impossibility results~\cite{Vilasini2019}. Causal boxes thus share with our framework the aim of treating information processing together with spacetime structure and of supporting cryptographic security statements, where the role of the signalling limit is analogous to that of the future causal cone in our definition of randomness (\cref{def:randomness}). 

The two approaches, however, differ in what they describe. A causal box specifies how inputs, i.e., messages at given locations, are mapped to outputs, whereas our framework specifies which part of a global quantum state is available in a spacetime region, and defines independence between the information in different regions. Randomness could also be expressed in the causal-box framework as indistinguishability from an ideal resource that takes no inputs and outputs a uniform bit at a given location~\cite{Vilasini2019}. There, the independence of the output from its environment is built into the specification of the ideal resource and into the model of the real system. In our framework, it is a property of the information held in spacetime regions, which can be checked in a given world model.

\subsection{Open questions}
\label{sec:openquestions}

The framework developed here suggests a number of directions for further work.

\paragraph{Distance measures.}
The distance of \cref{def:distworld} compares world models that share the same spacetime, panorama space, and extraction maps, and therefore quantifies differences in knowledge about the world. This is what the notion of $\varepsilon$-randomness in \cref{def:epsilonrandom} requires, and it inherits the operational interpretation of the trace distance. One condition in \cref{def:epsilonrandom}, however, is not captured by this distance: as part of the independence of $R$ and $E$ in the ideal world $\mathbb{W}'$, the two regions have to be IT-disjoint. In QKD, this holds by construction, since the key and the adversary's system are modelled as different tensor factors of a joint Hilbert space. Here, it is a property of the extraction maps, which $\mathbb{W}'$ shares with $\mathbb{W}$, and therefore has to hold exactly, whatever the value of $\varepsilon$.

As noted in \cref{rem:distance}, other choices of distance measure are possible, and applications in which the causal structure itself is only approximately specified would call for a measure that also allows controlled variation in the extraction maps. A weaker notion of $\varepsilon$-randomness, based on such a measure, is conceivable. It may even be needed to study cryptographic protocols in scenarios where IT-disjointness holds only approximately, for instance in the context of gravity (see \cref{sec:aqft}). Finding such a measure that retains an operational interpretation is an open problem.

\paragraph{Information measures.}
Many applications rely on measures such as entropies or witnesses, for instance in quantum key distribution or entanglement detection. Extending these to general spacetime regions raises several challenges. A variety of generalisations of notions such as mutual information is possible in principle, but they
should reduce to the standard definitions for spacelike separated regions, and one would expect them to satisfy structural properties such as chain rules and data processing inequalities. In the panorama framework, regions extended in time are treated on the same footing as regions extended in space, which makes it non-trivial to preserve these properties in a consistent way. The existing proposals for such measures, discussed in \cref{sec:otherapproaches}, illustrate this difficulty. A conditional entropy with properties of this kind has recently been introduced in~\cite{Ferradini2026}. Our framework adds a further consideration: a region generally admits many representations. Any representation can be enlarged by adjoining further subsystems (\cref{lem:repclosed}), and two representations of the same region need not be comparable at all. A candidate quantity should therefore either be independent of this choice, or be defined relative to the minimal representation (when it exists).

\paragraph{Further applications.}
Randomness generation is one of the simplest tasks in which spacetime structure is essential, which is what makes it a natural first application. Protocols where that
structure plays a richer role~\cite{Kent2012} are a natural next step. A prominent example is position-based cryptography~\cite{Chandran2009}, in particular quantum position verification (QPV)~\cite{Kent2011,Buhrman2014}, where the position of a party in spacetime acts as a security credential. Security proofs for QPV exist (see, for example, \cite{Beigi2011,Tomamichel2013,Buhrman2014,Bluhm2022,Kon2025}), but a general composable security formulation of QPV, in the sense of abstract cryptography~\cite{MauRen11}, is, to our knowledge, still lacking. For other relativistic protocols, composable security has been analysed within the causal boxes framework~\cite{Portmann2017,Vilasini2019}, and for spatiotemporal multi-party computation in~\cite{Guo2026}. \Cref{sec:exmp} indicates one source of the difficulty: compositional ambiguities already arise when combining channels and systems, before any cryptographic content is added. Because spacetime structure is intrinsic to QPV, the panorama framework offers a natural language in which such a formulation could be developed.

QPV also raises a question that goes beyond the present work. Such protocols are insecure against adversaries with unbounded resources~\cite{Buhrman2014,Beigi2011}, so a meaningful security statement must restrict the adversarial model, for instance by bounding computational power~\cite{Unruh2014,Liu2022,Bartusek2026} or pre-shared entanglement~\cite{Buhrman2014,Beigi2011,Tomamichel2013,Bluhm2022}. In our framework, an adversary is identified with a spacetime region and has access to the information contained in its representation. Expressing resource restrictions within this picture, in a way that remains consistent with the spacetime structure, is an important direction for future work.

\section*{Acknowledgements}
We thank Andreas Bluhm, Carla Ferradini, Simon Fuchs, Ueli Maurer, Elias Rothlin, and Leonardo Valente for helpful comments and discussions. RW would like to thank Alexander Stottmeister for discussions about algebraic quantum field theory. The authors acknowledge support from the WEAVE project \emph{Spatio-Temporal Traces of Information} (STRAI). RR acknowledges support from the Swiss National Science Foundation (SNSF), Grant Nos.~2000-1E\_239000, 200021E\_232425, and 20QU-1\_225171, as well as from the ETH Zürich Quantum Center and the Pauli Center of ETH Zürich. RW acknowledges support from the Ministry of Culture and Science of North Rhine-Westphalia via the NRW-Rückkehrprogramm. This work has been supported by QuantERA ToDiQT~\raisebox{-0.2\height}{\includegraphics[height=\baselineskip]{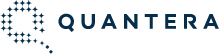}}, by the Austrian Science Fund (FWF) grant numbers 10.55776/KIN1283125 and 10.55776/PIN1152626, and is co-funded by the European Commission~\raisebox{-0.2\height}{\includegraphics[height=\baselineskip]{Flag_of_Europe.png}}.

\section*{AI statement}
The framework, the main results, and most of the definitions, examples and proofs are due to the authors and were developed without the use of AI tools. In preparing the manuscript, the authors used the AI assistants Claude Opus 5.5 and 5.6 and Claude Fable 5.2 (Anthropic). They were used for literature search, for proofreading, for drafting individual passages, for checking definitions, proofs and notation for gaps and inconsistencies, and for suggestions regarding individual definitions, arguments and examples, in particular \cref{def:epsilonrandom}, \cref{cor:unitaryspec}, \cref{lem:ITdisjointconstant}, and the counterexamples in \cref{app:cond4}. All statements, proofs, examples and references, including those listed above, were checked, and where necessary corrected, by the authors. Any remaining errors are the authors' own.

\appendix
\crefalias{section}{appendix}
\crefalias{subsection}{appendix}
\section[Proof of Lemma \ref{lem:cat}]{Proof of \cref{lem:cat}}
\label{app:proof-prelimlemma}

\begin{namedthm*}{\cref{lem:cat}}
	Let $\mathcal{M}_{RS\to R'}$ be a CPTP map such that, for a state $\sigma_S$ with full support on $S$, 
	\begin{equation}
		\label{eq:app-Munitarycond}
		\mathcal{M}_{RS\to R'}(\Omega_{\tilde{R}R}\otimes\sigma_S)=\Omega_{\tilde{R}R'}.
	\end{equation}
	Then there exists a unitary map $\mathcal{U}_{R\to R'}$ such that 
	\begin{equation}
		\mathcal{M}_{RS\to R'}=\mathcal{U}_{R\to R'}\circ\tr_S.
	\end{equation}
\end{namedthm*}

\begin{proof}
	Let $\mathcal{W}_{RS\to R'E}$ be a Stinespring dilation of $\mathcal{M}_{RS\to R'}$, i.e., an isometry such that
	\begin{equation}
		\mathcal{M}_{RS\to R'}=\tr_E\circ\mathcal{W}_{RS\to R'E},
	\end{equation}
	and let $W\coloneqq W_{RS\to R'E}$ be the corresponding operator:
	\begin{equation}
		\mathcal{W}_{RS\to R'E}(\cdot)=W\cdot W^*.
	\end{equation}
	Furthermore, let $\ket{\sigma}_{SS'}$ be a purification of $\sigma_S$, i.e., a state such that $\sigma_S=\tr_{S'}(\ket{\sigma}\bra{\sigma}_{SS'})$. Then, the condition \cref{eq:app-Munitarycond} can be rewritten as
	\begin{equation}
		\tr_{ES'}\Big(W\,\ket{\Omega}_{\tilde{R}R}\ket{\sigma}_{SS'}\bra{\Omega}_{\tilde{R}R}\bra{\sigma}_{SS'}\,W^*\Big)=\ket{\Omega}\bra{\Omega}_{\tilde{R}R'}.
	\end{equation}
	Since $\Omega_{\tilde{R}R'}$ is pure, the above equation implies that $\tilde{R}R'$ is uncorrelated with $ES'$, i.e., 
	\begin{equation}
		W\ket{\Omega}_{\tilde{R}R}\ket{\sigma}_{SS'}=\ket{\Omega}_{\tilde{R}R'}\otimes\ket{\varphi}_{ES'}.
	\end{equation}
	Let $\{\ket{i}\}_i$ be a basis of $R\cong\tilde{R}\cong R'$ so that, up to normalisation, $\ket{\Omega}_{\tilde{R}R}=\sum_i\ket{i}_{\tilde{R}}\ket{i}_{R}$, and similarly for $\ket{\Omega}_{\tilde{R}R'}$. The above equation then reads
	\begin{equation}
		\sum_i\ket{i}_{\tilde{R}} W\ket{i}_R\ket{\sigma}_{SS'}=\sum_i\ket{i}_{\tilde{R}}\ket{i}_{R'}\ket{\varphi}_{ES'}.
	\end{equation}
	Thus, for any $i$ it must hold that
	\begin{equation}
		\label{eq:Wanyi}
		W\ket{i}_{R}\ket{\sigma}_{SS'}=\ket{i}_{R'}\ket{\varphi}_{ES'}.
	\end{equation}
	Let $\ket{\sigma}_{SS'}=\sum_s\sqrt{\lambda_s}\ket{s}_S\ket{s}_{S'}$ be a Schmidt decomposition of $\ket{\sigma}_{SS'}$. Since $\sigma_S$ has full support, $\lambda_s>0$ for all $s$, and $\{\ket{s}_S\}_s$ is an orthonormal basis of $S$. Applying ${}_{S'}\bra{s}$ to both sides of \cref{eq:Wanyi} and using ${}_{S'}\bra{s}\sigma\rangle_{SS'}=\sqrt{\lambda_s}\ket{s}_S$ (note that $W$ acts trivially on $S'$), we obtain
	\begin{equation}
		\label{eq:Wproduct}
		W\ket{i}_R\ket{s}_S=\ket{i}_{R'}\otimes\ket{v_s}_E,\qquad \ket{v_s}_E\coloneqq\lambda_s^{-1/2}\,{}_{S'}\bra{s}\varphi\rangle_{ES'},
	\end{equation}
	for all $i$ and $s$. Since the vectors $\ket{i}_R\ket{s}_S$ form a basis of $R\otimes S$, \cref{eq:Wproduct} determines $W$ completely and shows that it is of product form,
	\begin{equation}
		W=U_{R\to R'}\otimes V_{S\to E},\qquad U\coloneqq\sum_i{}_{R'}\ket{i}\bra{i}_R,\qquad V\coloneqq\sum_s\ket{v_s}_E\bra{s}_S.
	\end{equation}
	Here, $U$ is a unitary, and $V$ is an isometry because $W$ is an isometry: $\mathrm{id}_{RS}=W^*W=U^*U\otimes V^*V=\mathrm{id}_R\otimes V^*V$ implies $V^*V=\mathrm{id}_S$.
	The claim then follows from 
	\begin{align}
		\mathcal{M}_{RS\to R'}\left(X_R\otimes Y_S\right)&=\tr_E\left(W(X_R\otimes Y_S) W^*\right)\\
		&=\tr_E\left(U X_R U^*\otimes VY_SV^*\right)\\
		&=UX_RU^*\,\tr_E\left(VY_SV^*\right)\\
		&=UX_RU^*\,\tr_S(Y_S)\\
		&=\mathcal{U}_{R\to R'}\circ\tr_S(X_R\otimes Y_S).
	\end{align} 
	By linearity of $\mathcal{M}_{RS\to R'}$ this argument extends to arbitrary operators on $RS$.
\end{proof}
\section{On the Choi--Jamio\l kowski isomorphism}
\label{app:CJ}

Let $\Omega_{H\tilde{H}}=\smash{\ketbra{\Omega}{\Omega}_{H\tilde{H}}}$ be a maximally entangled state between a finite-dimensional Hilbert space $H$ and an isomorphic space $\tilde{H}$, which we keep fixed for the following discussion. We fix an orthonormal basis $\smash{\{\ket{i}_H\}_{i \in \{1, \ldots, d\}}}$ of $H$, which then induces an orthonormal basis $\{\ket{i}_{\tilde{H}}\}_{i \in \{1, \ldots, d\}}$ on $\tilde{H}$ such that
\begin{equation}
	\label{eq:Schmidt}
	\ket{\Omega}_{H\tilde{H}}=\frac{1}{\sqrt{d}}\sum_i\ket{i}_H \otimes \ket{i}_{\tilde{H}},
\end{equation}
where $d\coloneqq\dim(H) = \dim(\tilde{H})$. 

\begin{defn}
	\label{def:CJ}
	The Choi--Jamio\l kowski isomorphism~\cite{Jamiolkowski1972,Choi1975} associates to every completely positive map
	\begin{equation}
		\mathcal{M}:\mathcal{B}(H)\to\mathcal{B}(K)
	\end{equation}
	the operator
	\begin{equation}
		\label{eq:CJstate}
		\rho_{K\tilde{H}}\coloneqq (\mathcal{M}\otimes \mathcal{I}_{\tilde{H}})
		(\Omega_{H\tilde{H}}).
	\end{equation}
	Conversely, every positive operator
	\begin{equation}
		\rho_{K\tilde{H}}\in\mathcal{B}(K\otimes \tilde{H})
	\end{equation}
	defines a completely positive map $\mathcal{M}:\mathcal{B}(H)\to\mathcal{B}(K)$	via
	\begin{equation}
		\label{eq:CJmap}
		\mathcal{M}(W_H)=d^2\,\mathrm{tr}_{\tilde{H}}\Big(\mathrm{tr}_H\big(W_H \Omega_{H\tilde{H}}\big)\rho_{K\tilde{H}}\Big).
	\end{equation}
\end{defn}

\begin{rem}
	\label{rem:CJ}
	We will frequently switch between completely positive maps and their corresponding Choi--Jamio\l kowski operators. We denote by
	\begin{equation}
		\mathcal{J}:\operatorname{Hom}\bigl(\mathcal{B}(H),\mathcal{B}(K)\bigr)\to\mathcal{B}(K\otimes \tilde{H})
	\end{equation}
	the map that associates to a completely positive map $\mathcal{M}$ the positive operator $\mathcal{J}(\mathcal{M})$ as defined in \cref{eq:CJstate}.
	Its inverse map is denoted by $\mathcal{J}^{-1}$ such that for a positive operator $\rho$, the corresponding map is denoted $\mathcal{J}^{-1}(\rho)(\,\cdot\,)$ as defined in \cref{eq:CJmap}.
\end{rem}

\begin{lem}
	\label{lem:CJtensorform}
	For a quantum state $\rho_{C\tilde{A}}\otimes\mixed{\tilde{B}}$, the corresponding map according to the C.-J. isomorphism, defined with respect to $\Omega_{A\tilde{A}}\otimes\Omega_{B\tilde{B}}$, is of the form
		\begin{equation}
			\mathcal{M}_{AB\to C}=\mathcal{M}'_{A\to C}\circ\tr_B.
		\end{equation}
\end{lem}

\begin{proof}
	Inserting the state $\rho_{C\tilde{A}}\otimes\mixed{\tilde{B}}$ into \cref{eq:CJmap} yields
		\begin{align}
			\mathcal{M}(W_{AB})&=d_A^2 d_B^2\,\mathrm{tr}_{\tilde{A}\tilde{B}}\Big(\mathrm{tr}_{AB}\big(W_{AB} (\Omega_{A\tilde{A}}\otimes\Omega_{B\tilde{B}})\big)(\rho_{C\tilde{A}}\otimes\mixed{\tilde{B}})\Big)\\
			&=d_A d_B\,\mathrm{tr}_{A\tilde{A}B\tilde{B}}\Big(\sum_{ijkl} W_{AB}\,\ket{ii}\bra{jj}_{A\tilde{A}}\ket{kk}\bra{ll}_{B\tilde{B}}\, (\rho_{C\tilde{A}}\otimes\mixed{\tilde{B}})\Big)\\
			&=d_A\,\mathrm{tr}_{A\tilde{A}B}\Big(\sum_{ij} W_{AB}\,\ket{ii}\bra{jj}_{A\tilde{A}}\ \mathrm{tr}_{\tilde{B}}\big(\sum_{kl}\ket{kk}\bra{ll}_{B\tilde{B}}\mathrm{id}_{\tilde{B}}\big)\, \rho_{C\tilde{A}}\Big)\\
			&=d_A\,\mathrm{tr}_{A\tilde{A}B}\Big(\sum_{ij} W_{AB}\,\ket{ii}\bra{jj}_{A\tilde{A}}\ \sum_{kl}\ket{k}\bra{l}_{B}\underbrace{\bra{l}k\rangle_{\tilde{B}}}_{=\delta_{kl}}\, \rho_{C\tilde{A}}\Big)\\
			&=d_A\,\mathrm{tr}_{A\tilde{A}B}\Big(\sum_{ij} W_{AB}\,\ket{ii}\bra{jj}_{A\tilde{A}}\ \underbrace{\sum_{k}\ket{k}\bra{k}_{B}}_{=\mathrm{id}_{B}}\, \rho_{C\tilde{A}}\Big)\\
			&=d^2_A\,\mathrm{tr}_{\tilde{A}}\Big(\mathrm{tr}_{A}\big(\mathrm{tr}_B(W_{AB})\Omega_{A\tilde{A}}\big)\rho_{C\tilde{A}}\Big)\\
			&=\mathcal{M}'_{A\to C}\circ\mathrm{tr}_B(W_{AB})
		\end{align}
	for all inputs $W_{AB}$,
	where $\mathcal{M}'_{A\to C}$ is the map that corresponds to the C.-J. state $\rho_{C\tilde{A}}$.
\end{proof}

\begin{cor}
	\label{lem:CJconstant}
	For a quantum state $\rho_C\otimes\overline{\mathrm{id}}_{\tilde{A}}$, the corresponding map according to the C.-J.\ isomorphism is the constant map
	\begin{equation}
		\mathcal{M}_{A\to C}(W_A)=\mathrm{tr}(W_A)\,\rho_C,
	\end{equation}
	i.e., $\mathcal{M}_{A\to C}(\rho_A)=\rho_C$ for every state $\rho_A$.
\end{cor}

\begin{proof}
	This is the special case of \cref{lem:CJtensorform} in which the roles of $A$ and $B$ are exchanged and the system in the role of $A$ is taken to be trivial: the state $\rho_C\otimes\overline{\mathrm{id}}_{\tilde{A}}$ is of the form $\rho_{C\tilde{X}}\otimes\overline{\mathrm{id}}_{\tilde{A}}$ with $X$ trivial, so \cref{lem:CJtensorform} gives
	\begin{equation}
		\mathcal{M}_{A\to C}=\mathcal{M}'_{X\to C}\circ\tr_A
	\end{equation}
	where $\mathcal{M}'_{X\to C}$ is the CP map out of the trivial system $X\cong\mathbb{C}$ whose C.-J. operator is $\rho_C$ (see the proof of \cref{lem:CJtensorform}). Since $X$ is trivial, \cref{eq:CJstate} reduces to $\mathcal{M}'_{X\to C}(1)=\rho_C$, so that $\mathcal{M}'_{X\to C}(x)=x\,\rho_C$ for all $x\in\mathbb{C}$ by linearity. Hence
	\begin{equation}
		\mathcal{M}_{A\to C}(W_A)=\mathcal{M}'_{X\to C}\big(\mathrm{tr}(W_A)\big)=\mathrm{tr}(W_A)\,\rho_C.
	\end{equation}
\end{proof}

\section{IT-disjointness is not implied by the consistency conditions}
\label{app:cond4}

\Cref{thm:excon4} only guarantees that the extraction maps of spacelike separated regions commute. By \cref{lem:unitarydisjoint}, this implies that the regions are IT-disjoint whenever one of them is admissible and has a unitary representation. Here, we show that this condition cannot be dropped by showing that IT-disjointness of spacelike separated regions does not follow from the consistency conditions in general, and it does not even follow if IT-disjointness of \emph{all pairs of admissible subregions} is assumed in addition. For both constructions we will need the following lemma:

\begin{lem}
	\label{lem:counterexample}
	Let $\mathcal{H}_P=X\otimes X^c$ and let $\mathcal{N}:\mathcal{B}(\mathcal{H}_P)\to\mathcal{B}(\mathcal{H}_R)$ be a CP map that is independent of $X^c$, i.e., there exists a CP map $\mathcal{M}:\mathcal{B}(X)\to\mathcal{B}(\mathcal{H}_R)$ such that $\mathcal{N}=\mathcal{M}\circ\tr_{X^c}$. Let $\mathcal{N}^\dagger:\mathcal{B}(\mathcal{H}_R)\to\mathcal{B}(\mathcal{H}_P)$ denote its dual in the Heisenberg picture, defined by $\tr(Y\mathcal{N}(\rho))=\tr(\mathcal{N}^\dagger(Y)\rho)$. Then
	\begin{equation}
		\mathcal{N}^\dagger(Y)=\mathcal{M}^\dagger(Y)\otimes\mathrm{id}_{X^c}\in\mathcal{B}(X)\otimes\mathrm{id}_{X^c}\hspace{10pt}\forall Y\in\mathcal{B}(\mathcal{H}_R),
	\end{equation}
	i.e., the image of $\mathcal{N}^\dagger$ is contained in $\mathcal{B}(X)\otimes\mathrm{id}_{X^c}$.
\end{lem}

\begin{proof}
	The dual of a composition is the composition of the duals in reverse order, i.e., 	
	\begin{equation}
		\mathcal{N}^\dagger = \left(\mathcal{M}\circ\tr_{X^c}\right)^\dagger=\tr_{X^c}^\dagger\circ\mathcal{M}^\dagger.
	\end{equation}
	Moreover, $\tr(Z\tr_{X^c}(\rho))=\tr\big((Z\otimes\mathrm{id}_{X^c})\rho\big)$ for all $Z\in\mathcal{B}(X)$, which shows that 
	\begin{equation}
		\tr_{X^c}^\dagger(Z)=Z\otimes\mathrm{id}_{X^c}.
	\end{equation}
	This gives the required form of $\mathcal{N}^\dagger$:
	\begin{equation}
		\mathcal{N}^\dagger(Y)=\mathcal{M}^\dagger(Y)\otimes\mathrm{id}_{X^c}\hspace{10pt}\forall Y\in\mathcal{B}(\mathcal{H}_R).
	\end{equation}
\end{proof}

\subsection{Commutation alone}
\label{sec:counterex1}

First, we show that \cref{thm:excon4} alone does not imply IT-disjointness of spacelike separated regions.

\begin{claim}
	\label{claim:counterexample1}
	Suppose \cref{con:0,con:1,con:3} hold. Then, if two spacetime regions $A,B\subseteq\mathcal{T}$ are spacelike separated, they are IT-disjoint.
\end{claim}

Here, we will show that this claim is \textbf{false} by constructing a counterexample.

\paragraph{Construction of the example.} Consider two spacelike separated regions that both read the same classical bit.

\begin{itemize}
	\item The \textbf{spacetime} is $\mathcal{T}=\{a,b\}$, where $a$ and $b$ are incomparable. All subsets of $\mathcal{T}$ are spacelike, 
	\begin{equation}
		\Xi=\mathcal{P}(\mathcal{T})=\{\emptyset,\{a\},\{b\},\{a,b\}\}.
	\end{equation}
	We set $A=\{a\}$ and $B=\{b\}$.
	\item The \textbf{panorama space} is a single qubit, $\mathcal{H}_P=\mathbb{C}^2\eqqcolon Q$, with panorama state $\rho_P=\ketbra{+}{+}_Q$. (The state plays no role in the verification of the consistency conditions.)
	\item The \textbf{extraction maps}: Let $\Pi_z\coloneqq\ketbra{z}{z}_Q$ for $z\in\{0,1\}$ and, for $x\in\{a,b\}$,
	\begin{equation}
		\ext{x}(\rho)\coloneqq\sum_{z\in\{0,1\}}\ketbra{z}{z}_x\otimes\Pi_z\,\rho\,\Pi_z .
	\end{equation}
	Thus, $\ext{x}$ measures $Z$ on $Q$, writes the outcome into the register $x$, and leaves the post-measurement state in $\mathcal{H}_P$. The Kraus operators are $K_z\coloneqq \ket{z}_x\otimes\Pi_z$, so that 
	\begin{equation}
		\ext{x}(\rho)=\sum_z K_z\rho K_z^*.
	\end{equation} 
	Because
	\begin{equation}
		\sum_z K_z^*K_z=\sum_z\bra{z}z\rangle_x \Pi_z^*\Pi_z=\sum_z\Pi_z=\mathrm{id}_P,
	\end{equation}
	$\ext{x}$ is CPTP. Unitality follows directly from
	\begin{equation}
		\tr_x\circ\ext{x}(\mathrm{id}_P)=\tr_x\left(\sum_z K_z\mathrm{id}_P K_z^*\right)=\tr_x\left(\sum_z \ketbra{z}{z}_x\otimes\Pi_z\right)=\sum_z\Pi_z=\mathrm{id}_P.
	\end{equation}
	\item The \textbf{admissible regions} are 
	\begin{equation}
		\Delta=\{\emptyset,\{a\},\{b\},\{a,b\}\}
	\end{equation} 
	with $\ext{\emptyset}=\mathcal{I}_P$ and $\ext{ab}=\ext{b}\circ\ext{a}$.
\end{itemize}

\paragraph{Verification of consistency conditions.}
\begin{itemize}
	\item[CC1:] $\Delta=\mathcal{P}(\mathcal{T})$ contains all subsets of its elements. $\checkmark$
	\item[CC2:] The sets of admissible and spacelike regions coincide: $\Xi=\Delta$. $\checkmark$
	\item[CC3:] The only pair of non-empty, disjoint admissible regions is $(\{a\},\{b\})$, and their union is admissible. It remains to show that $\ext{a}$ and $\ext{b}$ commute. Using $\Pi_{z'}\Pi_z=\delta_{zz'}\Pi_z$, we find that
	\begin{equation}
		\ext{b}\circ\ext{a}(\rho)=\sum_{z,z'}\ketbra{z}{z}_a\otimes\ketbra{z'}{z'}_b\otimes\Pi_{z'}\Pi_z\rho\,\Pi_z\Pi_{z'}=\sum_z\ketbra{z}{z}_a\otimes\ketbra{z}{z}_b\otimes\Pi_z\rho\,\Pi_z ,
	\end{equation}
	which is symmetric under exchanging $a$ and $b$. Hence $\ext{a}\circ\ext{b}=\ext{b}\circ\ext{a}$. The pairs involving $\emptyset$ commute trivially. The second part of the condition holds because $\mathcal{T}$ is finite. $\checkmark$
\end{itemize}

\paragraph{Proof that $\mathbf{A}$ and $\mathbf{B}$ are not IT-disjoint.}
The barred map and its dual are
\begin{equation}
	\trext{x}(\rho)=\sum_z\tr(\Pi_z\rho)\ketbra{z}{z}_x ,\qquad
	\trext{x}^\dagger(Y)=\sum_z\bra{z}Y\ket{z}\,\Pi_z .
\end{equation}
The image of the dual is $\mathrm{span}\{\Pi_0,\Pi_1\}=\mathrm{span}\{\mathrm{id}_Q,Z_Q\}$, since $\trext{x}^\dagger(\ketbra{z}{z}_x)=\Pi_z$ (so both $\Pi_0$ and $\Pi_1$ are attained), every value is a linear combination of $\Pi_0$ and $\Pi_1$, and $\Pi_0+\Pi_1=\mathrm{id}_Q$, $\Pi_0-\Pi_1=Z_Q$.

Let $X^\leftarrow$ be any representation of $\{x\}$, $x\in\{a,b\}$. Since $\Delta_{\{x\}}=\{\emptyset,\{x\}\}$, the map $\trext{x}$ is independent of $(X^\leftarrow)^c$, and \cref{lem:counterexample} shows that $\mathcal{B}(X^\leftarrow)\otimes\mathrm{id}_{(X^\leftarrow)^c}$ contains the image of $\trext{x}^\dagger$, in particular $Z_Q$. Since $Z_Q$ is not a multiple of the identity, $X^\leftarrow$ cannot be trivial (otherwise $\mathcal{B}(X^\leftarrow)\otimes\mathrm{id}_{(X^\leftarrow)^c}=\mathbb{C}\,\mathrm{id}_Q$), i.e., $\dim X^\leftarrow\ge2$. Because $\mathcal{H}_P=X^\leftarrow\otimes (X^\leftarrow)^c$, the dimension of $X^\leftarrow$ divides $\dim\mathcal{H}_P=2$, hence $\dim X^\leftarrow=2$ and $X^\leftarrow=\mathcal{H}_P$.

If $A$ and $B$ were IT-disjoint, there would be representations $A^\leftarrow$ and $B^\leftarrow$ with $\mathcal{H}_P=A^\leftarrow\otimes B^\leftarrow\otimes\mathcal{H}_{\mathrm{Rest}}$, and therefore
\begin{equation}
	2=\dim\mathcal{H}_P=\dim A^\leftarrow\cdot\dim B^\leftarrow\cdot\dim\mathcal{H}_{\mathrm{Rest}}\ge2\cdot2=4,
\end{equation}
a contradiction. Hence $A$ and $B$ are spacelike separated but not IT-disjoint, although \cref{con:0,con:1,con:3} hold.

The reason is that both regions read the same degree of freedom of the panorama space. For the panorama state $\rho_P=\ketbra{+}{+}_Q$, extracting both gives $\tfrac12\sum_z\ketbra{zz}{zz}_{ab}$, i.e., $a$ and $b$ hold perfectly correlated copies of the same bit. As discussed in \cref{ex:classicalinfo}, this is a legitimate world model, but a restricted one: neither region has a unitary representation, so \cref{lem:unitarydisjoint} does not apply, and neither region can serve as the input of a channel specification (\cref{lem:fullsupport,lem:unitaryext}).

\begin{rem}
	Note that \cref{thm:RW} does not help to derive IT-disjointness from commutation. Applied to the pair $(\{a\},\{b\})$ of the example above, with $I$ and $J$ trivial and $K=\mathcal{H}_P$, all its hypotheses hold, and it yields the classical copying map $\mathcal{D}(\rho)=\sum_z\tr(\Pi_z\rho)\ketbra{zz}{zz}$ as doubling map. This is consistent with $a$ and $b$ reading the same bit. The reason is that hypothesis (iii) of \cref{thm:RW} states that $I\otimes K$ is a representation of $A_i$ and $K\otimes J$ is a representation of $B_j$. The theorem thus takes the overlap $K$ of two representations as an input and describes the joint extraction in terms of it. Since $\mathcal{H}_P$ itself is always a representation, the choice $K=\mathcal{H}_P$ is always available, so the theorem can never \emph{force} $K$ to be trivial. IT-disjointness is precisely the statement that $K$ can be \emph{chosen} trivial. \Cref{lem:unitarydisjoint} does not go through \cref{thm:RW}. Instead, it uses that a unitary representation is read out losslessly, which implies that, by the monogamy of entanglement, no information about it remains in the panorama space after the extraction, and the extraction map of a disjoint region that commutes with the readout therefore cannot depend on it.
\end{rem}

\subsection{Adding IT-disjointness of admissible subregions}

One could imagine that IT-disjointness of spacelike separated regions follows if, in addition to \cref{con:0,con:1,con:3}, IT-disjointness is required for all pairs of admissible subregions:

\setcounter{cons}{3}
\begin{cons}{con:new}
	If two spacetime regions $A,B\subseteq\mathcal{T}$ are spacelike separated, then for all pairs of admissible regions $A_i\in \Delta_A$, $B_j\in \Delta_B$, $A_i$ and $B_j$ are IT-disjoint.
\end{cons}

\begin{claim}
	\label{claim:counterexample}
	Suppose \cref{con:0,con:1,con:3} and \cref{con:new} hold. Then, if two spacetime regions $A,B\subseteq\mathcal{T}$ are spacelike separated, they are IT-disjoint.
\end{claim}

Again, we show that this claim is false via a counterexample. Since this claim makes a stronger assumption than \cref{claim:counterexample1}, the following counterexample also refutes \cref{claim:counterexample1}. The example in \cref{sec:counterex1} is the simplest model in which commutation alone fails, and it violates \cref{con:new}, since $(\{a\},\{b\})$ is not IT-disjoint.

\paragraph{Construction of the example.} 
We now construct the world model for the counterexample:
\begin{itemize}
	\item The \textbf{spacetime} is given by the set $\mathcal{T}=\{a_1,a_2,b\}$ with the partial order generated by $a_1\prec a_2$. In particular, $b$ is incomparable to both $a_1$ and $a_2$. The set of spacelike regions is
	\begin{equation}
		\label{eq:counterex_spacelike}
		\Xi=\{\emptyset,\{a_1\},\{a_2\},\{b\},\{a_1,b\},\{a_2,b\}\}.
	\end{equation}
	We set $A=\{a_1,a_2\}$ and $B=\{b\}$.
	\item The \textbf{panorama space} is a two-qubit space $\mathcal{H}_P=\mathbb{C}^2\otimes \mathbb{C}^2\eqqcolon S\otimes Q$. We choose the \textbf{panorama state} to be $\rho_P=\ket{0}\bra{0}_S\otimes\ket{0}\bra{0}_Q$.
	
	We will need another factorisation of $\mathcal{H}_P$ in this example in addition to the one above. The second one is denoted $\mathcal{H}_P=U\otimes Q'$ and is defined by the product basis
	\begin{equation}
		\ket{i}_U\otimes\ket{j}_{Q'}\coloneqq\mathsf{CZ}\ket{i}_S\ket{j}_Q=(-1)^{ij}\ket{i}_S\ket{j}_Q,\hspace{10pt}i,j\in\{0,1\},
	\end{equation}
	where $\mathsf{CZ}=\ketbra{0}{0}_S\otimes\mathrm{id}_Q+\ketbra{1}{1}_S\otimes Z_Q$ is the controlled-$Z$ gate. Since $\mathsf{CZ}$ is unitary, these four vectors form an ONB of $\mathcal{H}_P$, so that it defines a tensor product structure with two qubits.
	
	The operators on $S\otimes Q$ are $X_S,Z_S,X_Q,Z_Q$. The operators on $U\otimes Q'$ are obtained from these via conjugation with $\mathsf{CZ}$:
	\begin{align}
		\mathcal{B}(U)\otimes\mathrm{id}_{Q'}&=\mathsf{CZ}\big(\mathcal{B}(S)\otimes\mathrm{id}_Q\big)\mathsf{CZ}=\langle X_S Z_Q,Z_S\rangle\\
		\mathrm{id}_U\otimes\mathcal{B}(Q')&=\mathsf{CZ}\big(\mathrm{id}_S\otimes\mathcal{B}(Q)\big)\mathsf{CZ}=\langle Z_Q,X_Q Z_S\rangle.
	\end{align} 
	The subsystems $Q$ and $Q'$ are different (for example, $X_Q\notin\mathrm{id}_U\otimes\mathcal{B}(Q')$), but they share the operator $Z_Q$.
	\item To define the \textbf{extraction maps}, let us first define the operators $\Pi_z\coloneqq\mathrm{id}_S\otimes\ketbra{z}{z}_Q$ and $\Pi'_z\coloneqq\ketbra{z}{z}_{Q'}$. Since $\mathsf{CZ}$ is diagonal in the computational basis, it commutes with $\Pi_z$, so that $\mathrm{id}_U\otimes \Pi_z'=\mathsf{CZ}\,\Pi_z\,\mathsf{CZ}=\Pi_z$. We then define the extraction maps as follows:
	\begin{alignat}{2}
		\ext{a_1}&=\left(\mathcal{I}_{S\to{a_1}}\otimes\pi_S\right)\otimes\mathcal{I}_Q\hspace{30pt}&&(\text{in the factorisation }\mathcal{H}_P=S\otimes Q),\\
		\ext{a_2}&=\left(\mathcal{I}_{U\to{a_2}}\otimes\pi_U\right)\otimes\mathcal{I}_{Q'}&&(\text{in the factorisation }\mathcal{H}_P=U\otimes Q'),\\
		\ext{b}(\rho)&=\sum_{z\in\{0,1\}}\ketbra{z}{z}_b\otimes\Pi_z\rho\Pi_z.
	\end{alignat}
	Thus, $\ext{a_1}$ moves the qubit in $S$ to the register $a_1$ and replaces $S$ by the maximally mixed state, $\ext{a_2}$ moves the qubit in $U$ to the register $a_2$ and replaces $U$ with the maximally mixed state, and $\ext{b}$ performs a $Z$-measurement on $Q$, writes the outcome into the register $b$, and leaves the post-measurement state $\Pi_z\rho\Pi_z$ in $\mathcal{H}_P$. 
	
	We have to make sure these maps are CPTP and unital.
	\begin{itemize}
		\item $\ext{a_1}$ is CPTP because it is a combination of $\mathcal{I}$ and $\pi$, which are themselves CPTP maps. Unitality follows from 
		\begin{equation}
			\tr_{a_1}\circ\ext{a_1}(\mathrm{id}_P)=\tr_{a_1}(\mathrm{id}_{a_1}\otimes\overline{\mathrm{id}}_S\otimes\mathrm{id}_Q)=2\overline{\mathrm{id}}_S\otimes\mathrm{id}_Q=\mathrm{id}_P.
		\end{equation}
		\item By the same line of argument, we can show that $\ext{a_2}$ is CPTP and unital: CPTP follows from $\mathcal{I}$ and $\pi$ being CPTP, and unitality can be shown with the same calculation as above on the factorisation $\mathcal{H}_P=U\otimes Q'$:
		\begin{equation}
			\tr_{a_2}\circ\ext{a_2}(\mathrm{id}_P)=\tr_{a_2}(\mathrm{id}_{a_2}\otimes\overline{\mathrm{id}}_U\otimes\mathrm{id}_{Q'})=2\overline{\mathrm{id}}_U\otimes\mathrm{id}_{Q'}=\mathrm{id}_P.
		\end{equation}
		\item To show the same for $\ext{b}$, we use its Kraus representation. The Kraus operators are $K_z\coloneqq \ket{z}_b\otimes\Pi_z$, so that 
		\begin{equation}
			\ext{b}(\rho)=\sum_z K_z\rho K_z^*.
		\end{equation} 
		Because
		\begin{equation}
			\sum_z K_z^*K_z=\sum_z\bra{z}z\rangle_b \Pi_z^*\Pi_z=\sum_z\Pi_z=\mathrm{id}_P,
		\end{equation}
		$\ext{b}$ is CPTP. Unitality follows directly from
		\begin{equation}
			\tr_b\circ\ext{b}(\mathrm{id}_P)=\tr_b\left(\sum_z K_z\mathrm{id}_P K_z^*\right)=\tr_b\left(\sum_z \ketbra{z}{z}_b\otimes\Pi_z\right)=\sum_z\Pi_z=\mathrm{id}_P.
		\end{equation}
	\end{itemize}
	\item The \textbf{admissible regions} are given by the set 
	\begin{equation}
		\label{eq:counterex_admissible}
		\Delta=\{\emptyset,\{a_1\},\{a_2\},\{b\},\{a_1,b\},\{a_2,b\}\},
	\end{equation}
	with $\ext{\emptyset}=\mathcal{I}_P$ and $\ext{a_ib}=\ext{b}\circ\ext{a_i}$. Note that $A=\{a_1,a_2\}\notin\Delta$ and $\{a_1,a_2,b\}\notin\Delta$.
\end{itemize}

\paragraph{Verification of consistency conditions.}  
Next, we need to show that \cref{con:0,con:1,con:3} and \cref{con:new} are fulfilled:

\begin{itemize}
	\item[CC1:] There are two extended regions in $\Delta$ where we need to check that all their subregions are also in $\Delta$.
	\begin{enumerate}
		\item For $\{a_1,b\}\in\Delta$, we have $a_1\in\Delta$ and $b\in\Delta$. $\checkmark$
		\item For $\{a_2,b\}\in\Delta$, we have $a_2\in\Delta$ and $b\in\Delta$. $\checkmark$
	\end{enumerate}
	\item[CC2:] This condition follows directly from the fact that the set of spacelike regions $\Xi$ in \cref{eq:counterex_spacelike} is the same as the set of admissible regions $\Delta$ in \cref{eq:counterex_admissible}. $\checkmark$
	\item[CC3:] Now we need to check that for extended admissible regions, the extraction maps commute, and that if the extraction maps do not commute, the region is not admissible. The second part of the condition again holds because $\mathcal{T}$ is finite. There are four cases we need to check:
	\begin{enumerate}
		\item $\{a_1,b\}\in\Delta$: Their extraction maps $\ext{a_1}$ and $\ext{b}$ commute because they act on different tensor factors of $\mathcal{H}_P=S\otimes Q$. $\checkmark$
		\item $\{a_2,b\}\in\Delta$: Their extraction maps $\ext{a_2}$ and $\ext{b}$ commute because they act on different tensor factors of $\mathcal{H}_P=U\otimes Q'$. $\checkmark$
		\item $\{a_1,a_2\}\notin\Delta$: Their extraction maps $\ext{a_1}$ and $\ext{a_2}$ do \emph{not} commute, which becomes evident when applying them to the panorama state $\rho_P=\ketbra{0}{0}_S\otimes\ketbra{0}{0}_Q$. First, note that since $\ket{i}_S\ket{0}_Q=\ket{i}_U\ket{0}_{Q'}$, the panorama state has the same form in the other factorisation: $\rho_P=\ketbra{0}{0}_U\otimes\ketbra{0}{0}_{Q'}$. Moreover, $\overline{\mathrm{id}}_S\otimes\ketbra{0}{0}_Q=\overline{\mathrm{id}}_U\otimes\ketbra{0}{0}_{Q'}$, which is what is needed to apply $\ext{a_2}$ after $\ext{a_1}$ (and $\ext{a_1}$ after $\ext{a_2}$). Applying first $\ext{a_1}$ and then $\ext{a_2}$ yields
		\begin{equation}
			\ext{a_2}\circ \ext{a_1}(\rho_P)=\ketbra{0}{0}_{a_1}\otimes\overline{\mathrm{id}}_{a_2}\otimes\overline{\mathrm{id}}_S\otimes\ketbra{0}{0}_Q.
		\end{equation}
		In contrast, applying first $\ext{a_2}$ and then $\ext{a_1}$ yields
		\begin{equation}
			\ext{a_1}\circ \ext{a_2}(\rho_P)=\overline{\mathrm{id}}_{a_1}\otimes\ketbra{0}{0}_{a_2}\otimes\overline{\mathrm{id}}_S\otimes\ketbra{0}{0}_Q.
		\end{equation}
		These states differ on the registers $a_1$ and $a_2$, so the extraction maps do not commute, as required. $\checkmark$
		\item $\{a_1,a_2,b\}\notin\Delta$: With a similar calculation as above, one can show that $\ext{a_1}$ does not commute with $\ext{a_2b}$ and $\ext{a_2}$ does not commute with $\ext{a_1b}$. In all the states above $Q$ is in state $\ket{0}$, so $\ext{b}$ only writes $0$ into $b$ and leaves the rest unchanged. $\checkmark$
	\end{enumerate}
	\item[CC4:] The spacelike separated pairs of non-empty regions are $(\{a_1\},\{b\})$, $(\{a_2\},\{b\})$ and $(A,B)$.
	\begin{enumerate}
		\item $(\{a_1\},\{b\})$: There are no subregions (except the empty set, which is IT-disjoint from every region). IT-disjointness is shown by choosing representations $a_1^\leftarrow=S$ and $b^\leftarrow=Q$. $\trext{a_1}=\mathcal{I}_{S\to a_1}\circ\tr_Q$ is independent of $Q$, and $\trext{b}(\rho)=\sum_z\tr(\Pi_z\rho)\ketbra{z}{z}_b$ is independent of $S$, since $\tr(\Pi_z\rho)=\bra{z}\tr_S(\rho)\ket{z}_Q$. $\checkmark$
		\item $(\{a_2\},\{b\})$: There are no subregions (except the empty set). IT-disjointness is shown by choosing representations $a_2^\leftarrow=U$ and $b^\leftarrow=Q'$. $\trext{a_2}=\mathcal{I}_{U\to a_2}\circ\tr_{Q'}$ is independent of $Q'$, and since $\Pi_z=\mathrm{id}_U\otimes\Pi'_z$ we have $\tr(\Pi_z\rho)=\bra{z}\tr_U(\rho)\ket{z}_{Q'}$, so $\trext{b}$ is independent of $U$. $\checkmark$
		\item $(A,B)$: The sets of admissible regions are $\Delta_A=\{\emptyset,\{a_1\},\{a_2\}\}$ and $\Delta_B=\{\emptyset,\{b\}\}$. All pairs $i,j$ with $i\in\Delta_A$, $j\in\Delta_B$ are IT-disjoint by the arguments above. $\checkmark$
	\end{enumerate}
\end{itemize}

\paragraph{Proof that $\mathbf{A}$ and $\mathbf{B}$ cannot be IT-disjoint.} 

Finally, we can show that \cref{claim:counterexample} is false, i.e., $A$ and $B$ are \emph{not} IT-disjoint. This is where we make use of \cref{lem:counterexample}. For this purpose, we first compute the dual maps of the extraction maps:
\begin{alignat}{2}
	\trext{a_1}^\dagger(Y)&=Y_S\otimes\mathrm{id}_Q\hspace{40pt}&&\text{image: }\mathcal{B}(S)\otimes\mathrm{id}_Q=\langle X_S,Z_S\rangle\\
	\trext{a_2}^\dagger(Y)&=Y_U\otimes\mathrm{id}_{Q'}&&\text{image: }\mathcal{B}(U)\otimes\mathrm{id}_{Q'}=\langle X_SZ_Q,Z_S\rangle\\
	\trext{b}^\dagger (Y)&=\sum_z\bra{z}Y\ket{z}_b\Pi_z&&\text{image: }\mathrm{span}\{\Pi_0,\Pi_1\}=\mathrm{span}\{\mathrm{id}_P,Z_Q\}.
\end{alignat}
For $\trext{b}^\dagger$, we have $\trext{b}^\dagger(\ketbra{z}{z}_b)=\Pi_z$ for $z\in\{0,1\}$, and by the formula every value $\trext{b}^\dagger(Y)=\sum_z\bra{z}Y\ket{z}\,\Pi_z$ is a linear combination of $\Pi_0$ and $\Pi_1$. Hence the image is $\mathrm{span}\{\Pi_0,\Pi_1\}$, which equals $\mathrm{span}\{\mathrm{id},Z_Q\}$ since $\Pi_0+\Pi_1=\mathrm{id}_P$ and $\Pi_0-\Pi_1=Z_Q$.

Let $A^\leftarrow$ be any representation of $A$. Recall that $\Delta_A=\{\emptyset,\{a_1\},\{a_2\}\}$, which implies that $\trext{\emptyset}$, $\trext{a_1}$ and $\trext{a_2}$ are all independent of $(A^\leftarrow)^c$. \Cref{lem:counterexample} then says that $\trext{a_1}^\dagger$ and $\trext{a_2}^\dagger$ take values in $\mathcal{B}(A^\leftarrow)\otimes\mathrm{id}_{(A^\leftarrow)^c}$. Hence, $\mathcal{B}(A^\leftarrow)\otimes\mathrm{id}_{(A^\leftarrow)^c}$ must contain $X_S,Z_S,X_SZ_Q$ and, because it is an algebra and as such closed under multiplication, also $X_S\cdot X_SZ_Q=Z_Q$ (and all products of $X_S,Z_S,Z_Q$). In particular, it contains the algebra generated by $X_S,Z_S,Z_Q$, which is $\mathcal{B}(S)\otimes\mathrm{span}\{\mathrm{id},Z_Q\}$, which has dimension 
\begin{equation}
	\dim\big(\mathcal{B}(S)\otimes\mathrm{span}\{\mathrm{id},Z_Q\}\big)=4\cdot 2=8.
\end{equation}
Hence $\dim\big(\mathcal{B}(A^\leftarrow)\otimes\mathrm{id}_{(A^\leftarrow)^c}\big)\ge 8$. Because of the relation $\dim\mathcal{B}(X)=(\dim X)^2$, we get that $\dim A^\leftarrow\ge 3$ (since the dimension has to be an integer). Because $\mathcal{H}_P=A^\leftarrow\otimes (A^\leftarrow)^c$, the dimension of $A^\leftarrow$ divides $\dim\mathcal{H}_P$, and we obtain $\dim A^\leftarrow=4$, hence $A^\leftarrow=\mathcal{H}_P$.

Now let $B^\leftarrow$ be any representation of $B$, which implies that $\trext{b}$ is independent of $(B^\leftarrow)^c$. By \cref{lem:counterexample}, $\mathcal{B}(B^\leftarrow) \otimes \mathrm{id}_{(B^\leftarrow)^c}$ contains the image of $\trext{b}^\dagger$, which is $\mathrm{span}\{\mathrm{id},Z_Q\}$. Since $Z_Q$ has two distinct eigenvalues $\pm 1$, it is not a multiple of the identity, and $\mathrm{id}$ and $Z_Q$ span a subspace of dimension $2$. Hence,
\begin{equation}
	(\dim B^\leftarrow)^2=\dim\big(\mathcal{B}(B^\leftarrow)\otimes\mathrm{id}_{(B^\leftarrow)^c}\big)\ge 2,
\end{equation}
and therefore $\dim B^\leftarrow\ge 2$. 

If $A$ and $B$ were IT-disjoint, there would be representations $A^\leftarrow$ and $B^\leftarrow$ such that $\mathcal{H}_P=A^\leftarrow\otimes B^\leftarrow\otimes\mathcal{H}_{\mathrm{Rest}}$, which requires
\begin{equation}
	\dim A^\leftarrow \cdot \dim B^\leftarrow\le\dim\mathcal{H}_P=4.
\end{equation}
But since we have shown above that for any representations $A^\leftarrow$, $B^\leftarrow$ we have
\begin{equation}
	\dim A^\leftarrow\cdot\dim B^\leftarrow\ge 4\cdot 2=8,
\end{equation}
we arrive at a contradiction. Therefore, $A$ and $B$ cannot be IT-disjoint, even though they are spacelike separated spacetime regions.

This shows that even if all admissible subregions $A_i\in\Delta_A$ and $B_j\in\Delta_B$ are IT-disjoint, the regions $A$ and $B$ themselves do not have to be IT-disjoint. 
Consequently, IT-disjointness of spacelike separated regions does not follow from \cref{con:0,con:1,con:3}, and not even if IT-disjointness of all pairs of admissible subregions is assumed in addition (\cref{con:new}). This is consistent with \cref{lem:unitarydisjoint}, whose hypothesis is not met for the pair $(A,B)$: the region $A$ is not admissible, and $B$ has no unitary representation. For the pairs $(\{a_1\},\{b\})$ and $(\{a_2\},\{b\})$ the lemma does apply, and it yields exactly the representations $S$, $Q$ and $U$, $Q'$ used above. IT-disjointness of spacelike separated regions thus has to be established case by case, which is what \cref{lem:unitarydisjoint} provides for the situations relevant in this paper.

\bibliographystyle{halpha}
\bibliography{ComposabilityBib}

\end{document}